\documentclass[aip,preprint]{revtex4-1}

\usepackage{graphicx}
\usepackage{appendix}
\usepackage{mciteplus}
\usepackage{makecell}
\usepackage{multirow}
\usepackage{amsfonts}
\usepackage{amsmath,amssymb,amsthm}
\usepackage{verbatim}
\usepackage{enumerate}
\usepackage[T1]{fontenc}
\usepackage{bm}
\usepackage{siunitx}
\usepackage{standalone,tikz}
\usetikzlibrary{arrows.meta,decorations.markings,decorations.pathmorphing}

\usepackage[utf8]{inputenc}
\usepackage{xr-hyper}
\usepackage{hyperref}
\hypersetup{breaklinks=true,colorlinks=true,linkcolor=blue,citecolor=blue,filecolor=magenta,urlcolor=blue}
\usepackage{siunitx}
\usepackage{orcidlink}

\newcommand{\im}{\mathrm{i}}
\newcommand{\Hur}{\mathcal{H}}
\newcommand{\Lerch}{\mathcal{L}}

\renewcommand{\Re}{\operatorname{Re}}
\renewcommand{\Im}{\operatorname{Im}}
\DeclareMathOperator*{\Res}{Res}

\definecolor{myred}{rgb}{0.5, 0, 0.13}
\definecolor{mygreen}{rgb}{0.13, 0.55, 0.13}
\definecolor{myblue}{rgb}{0, 0, 1.0}
\definecolor{mycor}{rgb}{1, 0.6, 0}
\definecolor{mycom}{rgb}{1, 0.4, 0}

\usepackage{comment}

\begin{document}


\title{Bessel-Function Expansions and Terras decomposition of the Inhomogeneous Epstein Zeta Function with Applications to Lattice Theory}

\author{Andres Robles-Navarro\,\orcidlink{0000-0001-9586-1003}}\email{andres.robles.n@gmail.com}
\affiliation{Centre for Theoretical Chemistry and Physics, The New Zealand Institute for Advanced Study (NZIAS), Massey University Albany, Private Bag 102904, Auckland 0745, New Zealand}
\author{Peter Schwerdtfeger\,\orcidlink{0000-0003-4845-686X}}\email{peter.schwerdtfeger@gmail.com}
\affiliation{Centre for Theoretical Chemistry and Physics, The New Zealand Institute for Advanced Study (NZIAS), Massey University Albany, Private Bag 102904, Auckland 0745, New Zealand}


\date{\today}

\begin{abstract}

We generalize Terras' decomposition method to the inhomogeneous Epstein zeta function associated with an arbitrary symmetric positive-definite quadratic form. This yields a recursive representation in terms of lower-dimensional Epstein zeta functions and rapidly convergent Bessel-function sums. We discuss the mathematical properties of these functions in some detail, together with their numerical evaluation and associated computational aspects. As applications to lattice theory, we develop a general framework for evaluating lattice sums arising from inverse-power potentials on arbitrary periodic lattices and calculate the Madelung constants of selected ionic crystal structures. Finally, we demonstrate that the same formalism can be extended to a large class of interaction potentials, including the Buckingham, Yukawa and power-exponential potentials. Our work lays the mathematical and computational foundations for future developments in the accurate and efficient treatment of interatomic and intermolecular interactions in extended systems, including molecular dynamics and Monte Carlo simulations without spatial truncation of the interaction potentials.
\end{abstract}


\maketitle 


\section{Introduction}
\label{sec:intro}
The Epstein zeta function\cite{Epstein-1903} is a generalization of the Riemann zeta function\cite{riemann1859} to higher dimensions. In 1903, Paul Epstein demonstrated that his zeta function satsfies functional relations analogous to those connecting the Riemann zeta function with the Jacobi theta functions, thereby providing the foundation for its analytic continuation.\cite{Epstein-1903} More than a decade earlier, however, Adolf Hurwitz had already established, in unpublished work, the essential analytic properties of this function in 1889.\cite{Oswald2016} In 1923, Emersleben showed that many lattice sums arising in crystallography and electrostatics, including the conditionally convergent sum associated with the Madelung constant,\cite{madelung1918,Emersleben-1950} can be expressed as special cases of the Epstein zeta function.\cite{emersleben-1923} This connection was subsequently explored in considerable detail by Lennard-Jones and Ingham in their pioneering work on crystal lattice energies for cubic lattices.\cite{Jones-1925} Since then, the Epstein zeta function and its extensions have found numerous applications in a wide range of fields, including number theory, cryptography, crystallography, condensed matter physics, the evaluation of long-range interactions in periodic systems, statistical mechanics, Casimir physics, quantum field theory, and string theory.\cite{Jones-1925,Elizalde1994,Elizalde2000,buchheit2025epsteinzeta,fukshansky2026} A review of the Epstein and related spectral zeta functions with their applications in physics is given by Elizalde.\cite{elizalde1995} For a detailed historical account, see Oswald and Steuding.\cite{Oswald2016}

Several different conventions for the $n$-dimensional Epstein zeta function are used in the literature. We begin with the notation introduced by Crandall for the Epstein zeta function,\cite{crandall1998fast}
\begin{equation}\label{Epstein}
	\mathcal{Z}_{n}(s;A,v,w) = {\sum_{m\in\mathbb{Z}^{n}}}'\frac{e^{2\pi\im w\cdot Am}}{|Am+v|^{s}}
\end{equation}
where $s\in\mathbb{C}$, $v,w\in\mathbb{R}^{n}$ are real $n$-dimensional vectors, and $A$ is a real nonsingular $n\times n$ matrix with $\det(A)>0$. This series is defined in the absolute convergent half-plane $\Re(s)>n$ and the prime in Equation \eqref{Epstein} indicates that terms with vanishing denominators are omitted.

Here we adopt a notation closer to Epstein's original formulation, with the denominator expressed in terms of the associated quadratic form. By introducing $G=A^{\top}A$, $x=A^{-1}v$, and $y=A^{\top}w$ we get
\begin{equation}\label{Epstein2}
	\mathcal{Z}_{n}(s;G,x,y) = {\sum_{m\in\mathbb{Z}^{n}}}'\frac{e^{2\pi\im m\cdot y}}{[(m+x)^{\top}G(m+x)]^{s/2}} \equiv {\sum_{m\in\mathbb{Z}^{n}}}'\frac{e^{2\pi\im m\cdot y}}{Q_{m}(x)^{s/2}}
\end{equation}
with
\begin{equation}\label{eq:quadform}
	Q_{m}(x) = (m+x)^{\top}G(m+x) = m^{\top}Gm + 2m^{\top}Gx + x^{\top}Gx
\end{equation}
consisting of the quadratic form in $m$, plus a linear term and a constant term. The prime indicates that terms with $Q_{m}(x)=0$ are omitted as well. When needed, the excluded indices will be stated explicitly. In lattice-theoretic terms, $G$ is the symmetric and positive-definite Gram matrix of the lattice basis and contains $n(n+1)/2$ independent entries. The function $\mathcal{Z}_{n}(s;G,0,0)$ is the \textit{ordinary or classical Epstein zeta function}, as used in papers by Terras\cite{terras-1973}, Montgomoery\cite{Montgomery1988minimal}, Elizalde\cite{elizalde1995}, and Ribeiro and Yakubovich\cite{Ribeiro2024}, up to normalization conventions. The vector $x$ is called a shift vector in lattice theory, and $\mathcal{Z}_{n}(s;G,x,0)$ is the \textit{shifted Epstein zeta function}\cite{Betermin2026variational} when the lattice translation is nontrivial, that is, $x\notin\mathbb{Z}^{n}$. The complex exponential introduces a phase modulation of the lattice sum when $y\notin\mathbb{Z}^{n}$, with the vector $y$ playing the role of a phase shift or twist in the complex plane. Accordingly, some authors refer to $\mathcal{Z}_{n}(s;G,0,y)$ as the \textit{twisted Epstein zeta function},\cite{Sono2011second,Ren2023} however, here we may refer to this case as the \textit{phase-shifted Epstein zeta function}.

Both notations \eqref{Epstein} and \eqref{Epstein2} make explicit the invariance property of the Epstein zeta function under any rotation $R\in SO(n)$, that is
\begin{equation}
	\mathcal{Z}_{n}(s;RA,Rv,Rw) = \mathcal{Z}_{n}(s;A,v,w)
\end{equation}
Since
\begin{equation}
	G' = (RA)^{\top}(RA) = A^{\top}R^{\top}RA = A^{\top}A = G
\end{equation}
the Gram matrix is also invariant under this transformation. Consequently, $A$ can be transformed by an orthogonal rotation into a triangular matrix containing the same number of independent coefficients as $G$. Also note that for the special case $x,y\in\mathbb{Z}^{n}$, the phase factor becomes unity, and an integer translation of the summation index removes the shift $x$, yielding the ordinary Epstein zeta function. In the following, we use the preferred notation introduced in Equation \eqref{Epstein2}.

The Epstein zeta function can be regarded as a generalized Dirichlet series in $s$ when the terms are grouped according to increasing positive values of $Q_{m}(x)$. Moreover, the Riemann zeta function is recovered as a special case, $\mathcal{Z}_{1}(s;1,0,0)=2\zeta(s)$. Epstein established and proved several fundamental properties of his zeta function,\cite{Epstein-1903} which we briefly summarize here as they play a central role in lattice theory (see Section \ref{sec:LT}):
\begin{enumerate}
	\item The Epstein zeta function is absolutely convergent for $\Re(s)>n$.\cite{Epstein-1903,Emersleben-1950} To prove this, Epstein used Eisenstein's earlier results on elliptic double products.\cite{hensel2021} For a more compact proof, see, for example, Buchheit et al.\cite{Buchheit2026a}
	
	\item For $s=0$, the Epstein zeta function vanishes unless $x\in\mathbb{Z}^{n}$, in which case we have
	\begin{equation}\label{eq:Epsteins=0}
		\mathcal{Z}_{n}(s=0; G,x,y) = -e^{-2\pi\im x\cdot y}
	\end{equation}
	The proof uses the Crandall-Buchheit representation and is shown in Appendix \ref{app:PolesLaurent}.
	
	\item The Epstein zeta function is entire in $s$ except for $y\in\mathbb{Z}^{n}$ when it has a simple pole at $s=n$. Around the pole we have the Laurent series
	\begin{equation}\label{Laurent}
		\mathcal{Z}_{n}(s;G,x,y) = \frac{c_{-1}}{(s-n)} + c_{0} + \sum_{k\in\mathbb{N}}c_{k}(s-n)^{k}
	\end{equation}
	noting that $s\in\mathbb{C}$, $n\in\mathbb{N}$ and the residue is
	\begin{equation}\label{eq:residuemu0}
		c_{-1} = \frac{2\pi^{n/2}}{\sqrt{\Gamma(\frac{n}{2})\det{G}}}
	\end{equation}
	where $\Gamma(x)$ is the Euler gamma function. A well known example where the Epstein zeta function is entire and has no pole is the alternating conditionally convergent series for the $n$-dimensional Madelung constant\cite{Burrows2022} for which we have $y=\tfrac{1}{2}\mathbf{1}_{n}$ with $\mathbf{1}_{n}=(1,1,\dots,1)^{\top}$. For the next coefficient $c_{0}$ in this series, see Appendix \ref{app:PolesLaurent}.
	
	\item Let the vector components of $x$ and $y$ be either zero or $1/2$. The Epstein zeta function vanishes for any value of $s$ when $4x\cdot y=1\,(\operatorname{mod} 2)$. The proof is given in Appendix \ref{Epsteinzero}.
	
	\item The following reflection and translational symmetries hold:
	\begin{equation}\label{eq:trans}
		\mathcal{Z}_{n}(s;G,x,y) = \mathcal{Z}_{n}(s;G,-x,-y) = {\sum_{m\in\mathbb{Z}^{n}}}'\frac{e^{-2\pi\im m\cdot y}}{\left[(m-x)^{\top}G(m-x)\right]^{s/2}}
	\end{equation}
	\begin{equation}
		\mathcal{Z}_{n}(s;G,-x,y) = \mathcal{Z}_{n}(s;G,x,-y)
	\end{equation}
	\begin{equation}\label{eq:period}
		\mathcal{Z}_{n}(s;G,x+u,y+v) = e^{-2\pi\im u\cdot y}\mathcal{Z}_{n}(s;G,x,y)
	\end{equation}
	where $u,v\in\mathbb{Z}^{n}$. These identities initially hold in the half-plane of absolute convergence of $\mathcal{Z}_{n}$, $\Re(s)>n$, but the uniqueness of its meromorphic continuation guarantees that they hold throughout the complex $s$-plane as meromorphic identities. Because of these symmetries, we can restrict the parameters $x,y$ to the fundamental domain $x,y\in[0,1)^{n}$. In lattice theory, the components of $x$ are known as the fractional coordinates.
	
	\item The relation to the Jacobi theta function for a quadratic form is given by the Mellin transform\cite{Epstein-1903,emersleben-1923,Crandall-1987}
	\begin{equation}\label{Jacobi}
		\mathcal{Z}_{n}(s;G,x,y) = \frac{\pi^{s/2}}{\Gamma(\frac{s}{2})}\int_{0}^{\infty}t^{\tfrac{s}{2}-1}\{\Theta_{n}(t;G,x,y)-\delta_{x\in\mathbb{Z}^{n}}e^{-2\pi\im x\cdot y}\}\mathrm{d}t
	\end{equation}
	with the theta series
	\begin{equation}\label{eq:theta}
		\Theta_{n}(t;G,x,y) = \sum_{m\in\mathbb{Z}^{n}}e^{2\pi\im m\cdot y - \pi tQ_{m}(x)}
	\end{equation}
	for $t>0$. Here, $\delta_{x\in\mathbb{Z}^{n}}$ is an indicator function that is $1$ if $x\in\mathbb{Z}^{n}$ and zero otherwise. Unlike the defining series of the Epstein zeta function, the theta series includes all lattice points $m\in\mathbb{Z}^{n}$. For $x\in\mathbb{Z}^{n}$, the lattice point $m=-x$ produces a vanishing quadratic form and contributes the constant phase factor $e^{-2\pi\im x\cdot y}$. The subtraction term in Equation \eqref{Jacobi} removes precisely this contribution, ensuring consistency with the primed summation convention of the Epstein zeta function. For $x\notin\mathbb{Z}^{n}$, no such term occurs and the subtraction vanishes. Epstein, in his original work\cite{Epstein-1903}, assumed $x\notin\mathbb{Z}^{n}$ and therefore did not require this correction. He also pointed out that part of the Mellin integral can be expressed in terms of modified Bessel functions.
	
	\item The Epstein zeta function can be meromorphically continued to the entire complex $s$-plane. Epstein established the following functional equation relating the values at $s$ and $n-s$:
	\begin{equation}\label{Epsteinanalytcont}
		\pi^{-s/2}\Gamma(\tfrac{s}{2})\mathcal{Z}_{n}(s;G,x,y) = \frac{\pi\strut^{-\tfrac{n-s}{2}}\Gamma(\tfrac{n-s}{2})}{\sqrt{\det{G}}}e^{-2\pi\im x\cdot y}\mathcal{Z}_{n}(n-s;G^{-1},y,-x)
	\end{equation}
	The proof follows from the Mellin representation \eqref{Jacobi} and the Jacobi inversion formula for the theta function \eqref{eq:theta} obtained through Poisson summation; see, for example, Emersleben.\cite{emersleben-1923} The functional equation implies the trivial zeros $\mathcal{Z}_{n}(-2j;G,x,y)=0$ for every $j\in\mathbb{N}$ and all real shift and twist vectors. Indeed, the exponent $n+2j$ lies in the half-plane of absolute convergence, so the reciprocal (or dual) zeta function cannot cancel the zero of $1/\Gamma(\frac{s}{2})$. The value at $s=0$ is given separately in Equation \eqref{eq:Epsteins=0}. Equation \eqref{Epsteinanalytcont} is particularly useful for $\Re(s)<0$, since the transformation $s\mapsto n-s$ maps this region into the domain of absolute convergence of the reciprocal Epstein zeta function.
	
	\item Because of the scaling law
	\begin{equation}\label{eq:scaling}
		\mathcal{Z}_{n}(s;\lambda^{-1}G, x, y) = \lambda\strut^{\tfrac{s}{2}}\mathcal{Z}_{n}(s;G,x,y)
	\end{equation}
	for $\lambda>0$, we may restrict the $G$-matrix to $\det G=1$, i.e. $\lambda=(\det{G})^{1/n}$. Thus, for fixed $s,x,y$ the function is homogeneous of degree $-s/2$ in $G$ and hence we call the broad family of Epstein zeta functions $\mathcal{Z}_{n}(s;G,x,y)$ as \textit{homogeneous}.
\end{enumerate}

The distribution of zeros of Epstein zeta functions has been investigated extensively since the pioneering work of Potter and Titchmarsh\cite{Potter1935} and Davenport and Heilbronn.\cite{Davenport1936,Davenport1936b} The analogue of the Riemann hypothesis fails in general for Epstein zeta functions, since the associated positive-definite quadratic forms may possess infinitely many nontrivial zeros away from the critical line $\Re(s)=n/2$. Subsequent investigations, including those of Stark\cite{Stark_1967}, have addressed the distribution and density of zeros, their occurrence on the critical line, and the existence of zero-free regions. More recent work by Str\"ombergsson and S\"odergren\cite{Strombergsson2018}, as well as studies of hypercubic lattices in arbitrary dimensions\cite{Travenec2022}, has further elucidated the occurrence and distribution of off-critical zeros. Recent contributions by Ribeiro and Yakubovich\cite{Ribeiro2024} have extended the mathematical understanding of zeros of Epstein zeta functions and related zeta functions. Most rigorous results, however, concern only the ordinary Epstein zeta functions, particularly those associated with positive-definite binary quadratic forms, whereas the distribution of zeros of homogeneous (shifted and twisted) Epstein zeta functions in $n$ dimensions remains considerably less well understood.

The Epstein zeta function can also be regarded as a multidimensional generalization of the Hurwitz zeta function.\cite{hurwitz1882,apostol1998} In one dimension it satisfies
\begin{equation}
	\mathcal{Z}_{1}(s;1,x,0) = h(s,x) + h(s,1-x)
\end{equation}
for $0<x<1$ where
\begin{equation}
	h(s,x) = \sum_{m\in\mathbb{N}_{0}}(m+x)^{-s}
\end{equation}
is the Hurwitz zeta function for $x>0$ and $\Re(s)>1$ ($\mathbb{N}_{0}=\mathbb{N}\cup\{0\}$).\cite{hurwitz1882} Instead, if we restrict the summation to $m\in\mathbb{N}_{0}^{n}$ to obtain of what we call the truncated Epstein zeta function,
\begin{equation}
	\Hur_{n}(s;G,x,y) = {\sum_{m\in\mathbb{N}_{0}^{n}}}'\frac{e^{2\pi\im m\cdot y}}{\left[(m+x)^{\top}G(m+x)\right]^{s/2}}
\end{equation}
we satisfy the condition $\Hur_{1}(s;1,x,0)=h(s,x)$ and $x\in(0,1]$ and the one for the Riemann zeta, $\Hur_{1}(s;1,1,0)=\zeta(s)$. The zeta function $\Hur_{n}$ also contains the Lerch zeta function\cite{lerch1887} by $\Hur_{1}(s;1,x,y)=\Lerch(s;x,y)$.

A natural extension of the Epstein zeta function is obtained by adding a scalar inhomogeneity term $\mu^{2}$ to the quadratic form $Q_{m}(0)$. Elizalde extended the ordinary Epstein zeta function by using a denominator of the form $m^{\top}Gm+b^{\top}m+q$,\cite{elizalde1998} which can be written, in our notation, as
\begin{equation}
	Q_{m}(x) + \mu^{2} = (m+x)^{\top}G(m+x) + \mu^{2} = m^{\top}Gm + 2m^{\top}Gx + x^{\top}Gx + q
\end{equation}
with $b=2Gx$, and $q=x^{\top}Gx+\mu^{2}$. Hence, for $\mu\geq 0$, the \textit{inhomogeneous Epstein zeta function} can be written as
\begin{equation}\label{genEpstein}
	\mathcal{Z}_{n}(s;G,x,y;\mu) = {\sum_{m\in\mathbb{Z}^{n}}}'\frac{e^{2\pi\im m\cdot y}}{[(m+x)^{\top}G(m+x)+\mu^{2}]^{s/2}}
\end{equation}
which is initially defined for $\Re(s)>n$ but extended by meromorphic continuation. The prime omits only the singular terms, which for $\mu=0$ is $m=-x$ and none for $\mu>0$. In the most general case, $\mu$ can be complex, which allows extra singular terms, but this also needs the selection of a branch, thus here we are only treating the case in which $\mu\in\mathbb{R}$. This inhomogeneity parameter may be interpreted as an absolute shift in lattice theory, as well as a spectral shift when using spectral zeta functions. A restriction on the summation to $m\in\mathbb{N}_{0}^{n}$ is called the Epstein-Hurwitz zeta function. Both versions have been discussed in detail by Elizalde.\cite{Elizalde1994,elizalde1998,Elizalde2000}

The accurate and efficient numerical evaluation of the $n$-dimensional Epstein zeta function remains a challenging problem. Analytical results are available only for a limited number of specific $G$-matrices and dimensions $n$.\cite{Zucker-1974,borwein-2013} Nevertheless, several rapidly convergent expansions have been developed for particular Epstein zeta functions of importance in lattice theory, including those associated with the Madelung constant.\cite{Zucker-1974,borwein1985,borwein1998convergence,Crandall1999,Burrows2022}
In particular, in 1925 Lennard-Jones and Ingham derived rapidly convergent expansions in terms of modified Bessel functions relevant to the evaluation of the Lennard-Jones interaction potential for some cubic lattices.\cite{Jones-1925} They were already able to compute lattice sums accurately to five decimal places. Kane and Goeppert-Mayer subsequently extended the lattice sum to a special case of a bi-lattice (hexagonal close packing) with a non-zero shift vector;\cite{Kane-1940} however, a rapidly convergent Bessel-function expansion for this specific case became available only 80 years later.\cite{burrows-2020,Cooper2023} Selberg and Chowla in 1949 provided fast converging Bessel function expansions for Epstein zeta functions of dimension two and zero shift vector.\cite{Chowla-Selberg-1949,Chowla1967}

A significant advance was made later by Terras,\cite{terras-1973} who in 1973 derived a dimensional reduction formula for the classical Epstein zeta function (the special case $x=y=0$), thus generalizing the original two-dimensional Chowla–Selberg formula.\cite{Chowla-Selberg-1949,Chowla1967} Her representation expresses the function in terms of lower-dimensional Epstein zeta functions together with rapidly convergent series involving modified Bessel functions. The locally uniform convergence of the Bessel series, together with the meromorphic continuation of the lower-dimensional terms, yields the meromorphic continuation of the Epstein zeta function. Using this representation, we can evaluate three-dimensional lattice sums in well under a second on a modern single processor. Terras' method has since been applied extensively by our group to lattice-sum problems, including studies on phase transitions.\cite{burrows-2020,burrows2021b,Robles-Navarro2026} We return to this decomposition method for the inhomogeneous Epstein zeta function in the section \ref{sec:Terras}.

A major advance in the general numerical evaluation of the Epstein zeta function \eqref{Epstein} was made by Crandall in 1998,\cite{crandall1998fast} who expressed the zeta function as rapidly convergent sums involving incomplete gamma functions. His derivation followed Epstein's representation in terms of the Jacobi theta function, Eq.~\eqref{Jacobi}, together with Riemann's splitting of the defining integral into the intervals $[0,1]$ and $(1,\infty)$. The contribution from the second interval can be evaluated directly in terms of the upper incomplete gamma function,
\begin{equation}\label{eq:Gamma_UpperIncomplete}
\Gamma(a,z)=\int_z^\infty t^{a-1}e^{-t}~\mathrm{d}t.
\end{equation}
The first interval is transformed using the Jacobi theta transformation formula on Eq. \eqref{eq:theta} such that
\begin{equation}\label{eq:Theta_InversionFormula}
	\begin{aligned}
		\Theta_{n}(t;G,x,y) &= \frac{e^{-2\pi\im x\cdot y}}{t^{n/2}\sqrt{\det{G}}}\sum_{k\in\mathbb{Z}^{n}}e^{2\pi\im k\cdot x - \tfrac{\pi}{t}Q_{k}^{*}(y)} = \frac{e^{-2\pi\im x\cdot y}}{t^{n/2}\sqrt{\det{G}}}\Theta_{n}\left(t^{-1};G^{-1},-y,x\right)
	\end{aligned}
\end{equation}
where
\begin{equation}\label{eq:quadraticforms}
Q_k^*(y)=(k-y)^\top G^{-1}(k-y).
\end{equation}
is the reciprocal (or dual) quadratic form of $Q_{m}(x)$, defined in Eq. \eqref{eq:quadform}. Changing the integration variable to $u=t^{-1}$ gives a second incomplete-gamma sum. The resulting rapidly convergent representation is
\begin{align}\label{CrandallG}
\pi^{-s/2}\Gamma(\tfrac{s}{2})&\mathcal{Z}_{n}(s;G,x,y) = \delta_{y\in\mathbb{Z}^{n}}\frac{2}{(s-n)\sqrt{\det{G}}} - \delta_{x\in\mathbb{Z}^{n}}\frac{2e^{-2\pi\im x\cdot y}}{s} \nonumber\\
		&\quad + {\sum_{m\in\mathbb{Z}^{n}}}'e^{2\pi\im m\cdot y}\frac{\Gamma(\tfrac{s}{2},\pi Q_{m}(x))}{[\pi Q_{m}(x)]^{s/2}} + \frac{e^{-2\pi\im x\cdot y}}{\sqrt{\det{G}}}{\sum_{k\in\mathbb{Z}^{n}}}'e^{2\pi\im k\cdot x}\frac{\Gamma\left(\tfrac{n-s}{2},\pi Q_{k}^{*}(y)\right)}{[\pi Q_{k}^{*}(y)]^{(n-s)/2}}
\end{align}
This representation provides the meromorphic continuation in $s$, with a possible simple pole at $s=n$ when $y\in\mathbb{Z}^{n}$. The apparent singularity at $s=0$ is removable after multiplication by $1/\Gamma(\frac{s}{2})$.

Crandall recommends the scaling relation \eqref{eq:scaling} and the periodicity relations \eqref{eq:period} for efficient and numerically stable evaluation.\cite{crandall1998fast}
The scaling can be chosen such that $\det(G/\gamma^2)=1$, where $\gamma=(\det G)^{1/(2n)}$. This normalization leaves the fractional shift and phase vectors unchanged. Using the periodicity relations, we introduce
$x'=x\,(\text{mod }1)$ and $y'=y\,(\text{mod }1)$, with components in $[0,1)$, and obtain
\begin{equation}\label{CrandallPeriodG}
\mathcal Z_n(s;G,x,y) = e^{-2\pi i y\cdot(x-x')} \mathcal Z_n(s;G,x',y').
\end{equation}
The main computational limitation is the $\mathcal O(N^n)$ growth in the number of lattice points when $N$ points are retained
along each integer lattice direction. Nevertheless, the incomplete gamma functions provide rapidly convergent lattice sums, with Gaussian decay of the summands at large lattice distances. Further details of the algorithm and truncation criteria are given by Crandall.\cite{crandall1998fast} An implementation of Crandall's method for evaluating Epstein zeta functions is available in FLINT (Fast Library for Number Theory).\cite{FLINT2026}

More recently, Buchheit, Busse, and Gutendorf developed a general numerical framework for Epstein zeta functions building on Crandall's approach.\cite{Buchheit2026} Their method separates explicit singular contributions from a regularized analytic
part and provides joint holomorphic continuation in the relevant parameters. The representation is formulated in terms of upper and lower Crandall functions. Applying Poisson summation to the contribution involving the lower Crandall function transforms
it into reciprocal space, yielding two rapidly convergent lattice sums with rigorous truncation-error estimates. For further details, we refer the reader to the comprehensive derivation and numerical algorithm presented in Ref.~\onlinecite{Buchheit2026a}. Related developments extend Epstein-zeta methods to many-body inverse-power interactions.\cite{burrows2025a,Buchheit2026} An efficient open-source implementation, EpsteinLib, is also available on GitHub.\cite{BuchheitLibrary}

Elizalde used Poisson summation to derive a Bessel-function expansion for the special case of the inhomogeneous Epstein zeta function with $y=0$, $\mathcal{Z}_{n}(s;G,x,0;\mu)$, and separately investigated a version with restricted summation range.\cite{Elizalde1994,elizalde1998,Elizalde2000} For $\Re(\mu)>0$, the corresponding expression is

\begin{equation}\label{Elizalde}
\begin{aligned}
    \mathcal{Z}_{n}(s;G,x,0;\mu) &= \frac{\pi^{n/2}\mu^{n-s}}{\sqrt{\det{G}}}\frac{\Gamma\left(\tfrac{s-n}{2}\right)}{\Gamma(\frac{s}{2})} 
    + \frac{2\pi^{s/2}\mu^{(n-s)/2}}{\Gamma(\frac{s}{2})\sqrt{\det{G}}} \\
    & \times  {\sum_{m\in\mathbb{Z}^{n}\backslash\{0\}}}\left[Q_{m}^{*}(0)\right]^{(s-n)/4}
     \cos(2\pi m\cdot x) K_{\tfrac{s-n}{2}}\left(2\pi\mu\sqrt{Q_{m}^{*}(0)}\right)
\end{aligned}
\end{equation}
where $K_{\nu}(z)$ is the modified Bessel function of the second kind (Macdonald function), which, for large positive arguments, has an asymptotic behaviour given by
\begin{equation}\label{Besselasympt}
K_\nu(z)\sim\sqrt{\frac{\pi}{2z}}e^{-z}
\end{equation}
thus explaining the rapid convergence of the corresponding Bessel-function expansions, as $|m|\to\infty$, and its usefulness in the treatment of Epstein zeta functions. Elizalde points out that Eq. \eqref{Elizalde} can also be valid for $\mu^{2}<0$, however, the exponential convergence strictly holds only for $\Re(\mu)>0$ with consistent branches for the complex powers.\cite{elizalde1998} If each lattice sum is truncated to $[-N_{\text{max}},N_{\text{max}}]^{n}$, the number of terms scales as $\mathcal{O}(N_{\text{max}}^{n})$. For $\mu\to 0$, the above Bessel representation requires separate treatment, since individual terms may become singular even when the analytically continued Epstein zeta function has a finite limit.

Having reviewed previous developments in the numerical evaluation of Epstein zeta functions, we now derive Bessel-function
expansions for the inhomogeneous Epstein zeta function. In particular, we extend Elizalde's derivation to any phase vector $y$ and Terras' dimensional decomposition to arbitrary fractional shift $x$ and phase vector $y$, together with a real scalar inhomogeneity parameter $\mu$. The resulting representation expresses the Epstein zeta function in terms of lower-dimensional Epstein zeta functions and rapidly convergent series involving modified Bessel functions. This provides an alternative and computationally efficient approach to the methods already developed by Crandall,\cite{crandall1998fast} Elizalde,\cite{Elizalde2000} or Buchheit and collaborators.\cite{Buchheit2026a} We illustrate the formalism through several applications to physically important lattice sums, including the Madelung constant\cite{madelung1918}, the Lennard-Jones potential\cite{Jones-1925} and the Yukawa potential.\cite{Yukawa1935} For a comprehensive review of lattice sums, we refer the reader to Borwein et al.\cite{borwein-2013}

\section{The inhomogeneous Epstein zeta function}\label{sec:InhomEpstein}
In the following, and for the whole paper, we consider the inhomogeneous Epstein zeta function $\mathcal{Z}_{n}(s;G,x,y;\mu)$, defined in Equation \eqref{genEpstein}, with $s\in\mathbb{C}$, $x,y\in\mathbb{R}^{n}$, $G$ a real symmetric positive-definite $n\times n$ matrix and $\mu>0$. We discuss its properties and derive Bessel-function expansions, including an extension of Terras' original decomposition method. The homogeneous case $\mu=0$ is treated separately for reasons to be discussed below.

To accommodate lattice sums in which self-interactions are excluded, we also introduce the \textit{punctured inhomogeneous} Epstein zeta function,
\begin{equation}\label{genEpstein3}
	\widetilde{\mathcal{Z}}_{n}(s;G,x,y;\mu) = \sum_{\substack{m\in\mathbb{Z}^{n} \\ m+x\neq 0}} \frac{e^{2\pi\im m\cdot y}}{\left[(m+x)^{\top}G(m+x) + \mu^{2}\right]^{s/2}}
\end{equation}
initially for $\Re(s)>n$ and elsewhere by meromorphic continuation as well. The full and punctured zeta functions satisfy
\begin{equation}\label{genEpstein2}
	\mathcal{Z}_{n}(s;G,x,y;\mu) = \widetilde{\mathcal{Z}}_{n}(s;G,x,y;\mu) + \delta_{x\in\mathbb{Z}^{n}}e^{-2\pi\im x\cdot y}\mu^{-s}
\end{equation}
For fixed $\mu>0$, the additional term is entire in $s$, so the two functions have the same poles and residues, but generally different regular Laurent coefficients. For $\mu=0$, we adopt the convention
\begin{equation}
	\mathcal{Z}_{n}(s;G,x,y;0) = \widetilde{\mathcal{Z}}_{n}(s;G,x,y;0) \equiv \mathcal{Z}_{n}(s;G,x,y)
\end{equation}
where the last expression is the homogeneous Epstein zeta function defined in Equation \eqref{Epstein2}. Thus, when $x\in\mathbb{Z}^{n}$, the homogeneous function is defined by setting $\mu=0$ in the punctured zeta, rather than by taking the unmodified $\mu\to 0$ limit of the full sum. This limit and the behaviour of the Laurent coefficients are discussed below. Throughout, $\mathcal{Z}_{n}$ denotes the full sum for $\mu>0$, whereas $\widetilde{\mathcal{Z}}_{n}$ denotes the sum with the exceptional point $m=-x$ excluded whenever it exists.

\subsection{Properties}

The inhomogeneous Epstein zeta function has the following important properties.
\begin{enumerate}
    \item \textit{Absolute convergence:} The defining series converges absolutely for $\Re(s)>n$. Since $|e^{2\pi\im m\cdot y}|=1$, absolute convergence follows from the positive definiteness of $G$. The smallest eigenvalue of $G$, $\lambda_{\text{min}}>0$, guarantees that
	\begin{equation}
		\lambda_{\text{min}}|m+x|^{2} \leq (m+x)^{\top}G(m+x)
	\end{equation} 
	For sufficiently large $|m|$, the absolute value of each summand is $\mathcal{O}(|m|^{-\Re(s)})$. The number of lattice points in a shell of radius $r$ grows as $\mathcal{O}(r^{n-1})$. Therefore, by comparison with the series $\sum_{r=1}^{\infty}r^{n-1-\Re(s)}$, the defining series converges absolutely for $\Re(s)>n$. Although the restriction $\mu>0$ ensures that the denominator never vanishes, the proof also holds for $\mu=0$, provided that $x\notin\mathbb{Z}^{n}$ or that the singular term is omitted when $x\in\mathbb{Z}^{n}$.

    \item \textit{Poles:} For $\mu>0$, the inhomogeneous Epstein zeta function admits a meromorphic continuation to the entire complex $s$-plane. For $y\notin\mathbb{Z}^{n}$, the function is entire. When $y\in\mathbb{Z}^{n}$, possible simple poles occur at $s_{j}=n-2j$, $j\in\mathbb{N}_{0}$, with residues
	\begin{equation}\label{residue}
		\Res_{s=s_{j}}\mathcal{Z}_{n}(s;G,x,y;\mu) = \frac{2\pi^{n/2}(-\mu^{2})^{j}}{j!\Gamma\left(\tfrac{n}{2}-j\right)\sqrt{\det{G}}}
	\end{equation}
	For even $n$, the poles terminate at $s=2$, since $1/\Gamma\left(\tfrac{n}{2}-j\right)$ vanishes for nonpositive integer arguments. For odd dimensions, the sequence of simple poles continues indefinitely towards negative odd integers. In particular, the leading pole at $s=n$ has residue
	\begin{equation}
		c_{-1} = \frac{2\pi^{n/2}}{\Gamma\left(\tfrac{n}{2}\right)\sqrt{\det{G}}}
	\end{equation}
	independently of $x$ and $\mu$, in agreement with the residue of the homogeneous Epstein zeta function,\cite{Epstein-1903,Elizalde1994} see Equation \eqref{eq:residuemu0}. For $\mu=0$, all additional poles disappear, leaving only the possible simple pole at $s=n$. The Laurent coefficients, including the $\mu$-dependent constant term, are discussed in Appendix \ref{app:PolesLaurent}. For $\mu>0$, the full and punctured zeta functions have identical pole structures since they differ only by an entire function of $s$.

    \item \textit{Meromorphic continuation:} The inhomogeneous Epstein zeta function with $\mu>0$ does not generally satisfy a simple reflection functional equation analogous to that of the homogeneous Epstein zeta function.\cite{Epstein-1903} Instead, its meromorphic continuation can be obtained from suitable expansions involving standard special functions, such as the modified Bessel functions arising from Mellin-transform techniques, as illustrated by Equation \eqref{Elizalde}.\cite{Elizalde2000} Related explicit formulae for the analytic continuation of Hurwitz and Lerch zeta functions have also been derived.\cite{Fraczek2017}
    
    More specifically, the modified Bessel-function series in Equation \eqref{Elizalde} converges exponentially and locally uniformly with respect to $s$ for $\mu>0$. The reciprocal gamma factor $1/\Gamma(\frac{s}{2})$ is entire, while the gamma factor $\Gamma\left(\tfrac{s-n}{2}\right)$ produces the possible poles described above. For the homogeneous Epstein zeta function, the Mellin transform combined with Poisson summation provides the meromorphic continuation, while the functional equation \eqref{Epsteinanalytcont} gives a representation in terms of an absolutely convergent dual series when $\Re(s)<0$. The Bessel-function expansion of the inhomogeneous Epstein zeta function, derived in the next sections, requires separate treatment of the case $y\in\mathbb{Z}^{n}$, where the exceptional reciprocal-lattice term accounts for all poles.

    \item \textit{Trivial zeros:} The distribution of zeros for $\mu>0$ differs substantially from that of the homogeneous Epstein zeta function. For the full lattice sum and $j\in\mathbb{N}_{0}$, we obtain
	\begin{equation}\label{eq:trivialzerosmu}
		\mathcal{Z}_{n}(-2j;G,x,y;\mu) = 
		\begin{cases}
			0 &n\text{ odd}, \\
			\delta_{y\in\mathbb{Z}^{n}}\frac{(-\pi)^{n/2}\mu^{n+2j}}{\sqrt{\det{G}}}\frac{j!}{\left(\tfrac{n}{2}+j\right)!}, &n\text{ even}
		\end{cases}
	\end{equation}
	Thus, for odd dimensions, the full inhomogeneous Epstein zeta function vanishes at all nonpositive even integers. For $y\notin\mathbb{Z}^{n}$, these zeros occur in all dimensions. For even dimensions with $y\in\mathbb{Z}^{n}$, the corresponding values are generally nonzero.
	
	If $x\notin\mathbb{Z}^{n}$, puncturing leaves the zeta function unchanged. If $x\in\mathbb{Z}^{n}$, every nonpositive even integer that is a zero of the full function ceases to be a zero of the punctured function due to the additional term
	\begin{equation}
		\tilde{\mathcal{Z}}_{n}(-2j;G,x,y;\mu) = \mathcal{Z}_{n}(-2j;G,x,y;\mu) - \delta_{x\in\mathbb{Z}^{n}}e^{-2\pi\im x\cdot y}\mu^{2j}
	\end{equation}
	Consequently, the trivial zeros of the full lattice sum are not necessarily preserved under puncturing. The zeros are discussed in more detail in Appendix \ref{app:zeros}.

    \item \textit{Special case $s=0$:} For $\mu>0$ and setting $j=0$ in Equation \eqref{eq:trivialzerosmu}, the inhomogeneous Epstein zeta function satisfies
	\begin{equation}
		\mathcal{Z}_{n}(0;G,x,y;\mu) = \delta_{n\in 2\mathbb{N}}\delta_{y\in\mathbb{Z}^{n}}\frac{\pi^{n/2}(-\mu^{2})^{n/2}}{(n/2)!\sqrt{\det{G}}}
	\end{equation}
	For the punctured Epstein zeta function, we obtain
	\begin{equation}
		\tilde{\mathcal{Z}}_{n}(0;G,x,y;\mu) = \mathcal{Z}_{n}(0;G,x,y;\mu) - \delta_{x\in\mathbb{Z}^{n}}e^{-2\pi\im x\cdot y}
	\end{equation}
	In particular, for $\mu=0$, this reduces to
	\begin{equation}
		\mathcal{Z}_{n}(0;G,x,y) = \widetilde{\mathcal{Z}}_{n}(0;G,x,y;0) = -\delta_{x\in\mathbb{Z}^{n}}e^{-2\pi\im x\cdot y}
	\end{equation}
	in agreement with Equation \eqref{eq:Epsteins=0}. These expressions are understood through meromorphic continuation in $s$ and cannot be obtained by direct substitution into the defining series.

    \item \textit{Symmetries:} The inhomogeneous Epstein zeta function possesses several useful reflection and translational symmetries analogous to those of the homogeneous Epstein zeta function. These relations hold in the half-plane of absolute convergence and, by uniqueness of analytic continuation, throughout the meromorphic continuation in $s$. The translational symmetries allow the shift and phase vectors to be reduced to the fundamental domain $x,y\in[0,1)^{n}$ as well.
	\begin{enumerate}
		\item \textit{Translational symmetry:} For $u,v\in\mathbb{Z}^{n}$,
		\begin{equation}
			\mathcal{Z}_{n}(s;G,x+u,y+v;\mu) = e^{-2\pi\im y\cdot u}\mathcal{Z}_{n}(s;G,x,y;\mu)
		\end{equation}
		Thus, the function is periodic in the phase vector $y$ with respect to the integer lattice and quasiperiodic in $x$. When $y\in\mathbb{Z}^{n}$, the function is also periodic in $x$. 
		
		\item \textit{Reflection symmetry:} Substituting $m\mapsto -m$ gives
		\begin{equation}
			\mathcal{Z}_{n}(s;G,-x,-y;\mu) = \mathcal{Z}_{n}(s;G,x,y;\mu)
		\end{equation}
		
		\item \textit{Permutation symmetry:} For any permutation matrix $P$, the inhomogeneous Epstein zeta function satisfies
		\begin{equation}
			\mathcal{Z}_{n}(s; P^{\top}GP, P^{\top}x, P^{\top}y; \mu) = \mathcal{Z}_{n}(s;G,x,y;\mu)
		\end{equation}
		
		\item \textit{Complex conjugation:} For real $x,y,G,\mu$, complex conjugation gives
		\begin{equation}
			\mathcal{Z}_{n}(s;G,x,-y;\mu) = \overline{\mathcal{Z}_{n}(\bar{s};G,x,y;\mu)}
		\end{equation}
		This identity is understood by analytic continuation wherever required. In particular, for $y\in\mathbb{Z}^{n}$, the function is real on the real $s$-axis away from its poles, and nonreal zeros occur in complex-conjugate pairs.
	\end{enumerate}
\end{enumerate}

\subsection{Full Poisson Bessel Function Expansion of the Inhomogeneous Epstein Zeta Function}\label{sec:FullPoisson}
The expansion of the inhomogeneous Epstein zeta function in terms of modified Bessel functions $K_\nu(z)$ relies on its relation to the associated theta series and the application of Poisson summation. For the inhomogeneous Epstein zeta function, we introduce the modified theta series
\begin{equation}\label{eq:ShiftedTheta}
    \Theta_{n}(t;G,x,y;\mu) = \sum_{m\in\mathbb{Z}^{n}}e^{2\pi i m\cdot y - \pi t (Q_{m}(x)+\mu^{2})} = e^{-\pi t\mu^{2}}\Theta_{n}(t;G,x,y)
\end{equation}
for $t>0$, with $\Theta_{n}$ defined in Equation \eqref{eq:theta}, and the quadratic form $Q_{m}(x)$ and its dual $Q^*_k(y)$ defined in Eqs. \eqref{eq:quadform} and \eqref{eq:quadraticforms}, respectively. The application of Poisson summation to the theta series \eqref{eq:ShiftedTheta} gives the modified Jacobi inversion formula
\begin{equation}\label{eq:JacobiInversion}
    \Theta_{n}(t;G,x,y;\mu) = \frac{e^{-2\pi i x\cdot y-\pi\mu^{2}t}}{t^{n/2}\sqrt{\det{G}}}\sum_{k\in\mathbb{Z}^{n}}e^{2\pi i k\cdot x - \tfrac{\pi}{t}Q^*_{k}(y)} = \frac{e^{-2\pi i x\cdot y-\pi\mu^{2}t}}{t^{n/2}\sqrt{\det{G}}}\Theta_{n}\left(t^{-1};G^{-1},-y,x\right)
\end{equation}
Unlike the homogeneous case, the additional factor $e^{-\pi\mu^2t}$ is unaffected by Poisson summation, so the usual argument yielding the homogeneous reflection formula does not apply unchanged. 

Substituting Eq.~\eqref{eq:JacobiInversion} into the Mellin representation yields
\begin{equation}\label{eq:ShiftedZeta_Mellin}
    \mathcal{Z}_{n}(s;G,x,y;\mu) = \frac{\pi^{s/2}}{\Gamma(\tfrac{s}{2})\sqrt{\det{G}}}\sum_{k\in\mathbb{Z}^{n}}e^{2\pi i (k-y)\cdot x}\int_{0}^{\infty}t^{\tfrac{(s-n)}{2}-1}e^{-\pi\mu^{2}t-\tfrac{\pi}{t}Q^*_{k}(y)}\mathrm{d}t
\end{equation}
initially valid for $\Re(s)>n$. Since $G^{-1}$ is also positive definite, $Q_k^*(y)\geq0$, with equality if and only if $k=y$, which occurs only when $y\in\mathbb{Z}^{n}$. For $Q_k^*(y)>0$ and $\mu>0$, we employ the integral representation in terms of Bessel functions,
\begin{equation}\label{eq:BesselFunction_IntegralRep}
    \int_{0}^{\infty}t^{\nu-1}e^{-\beta t-\gamma/t}\mathrm{d}t = 2\left(\frac{\gamma}{\beta}\right)^{\nu/2}K_{\nu}\left(2\sqrt{\beta\gamma}\right)
\end{equation}
valid for $\beta,\gamma>0$. When $y\in\mathbb{Z}^{n}$, the term $k=y$, corresponding to $Q_{y}^{*}(y)=0$, must be treated separately. Since its phase factor equals unity, its contribution is
\begin{equation}
    \frac{\pi^{s/2}}{\Gamma(\tfrac{s}{2})\sqrt{\det{G}}}\int_{0}^{\infty}t^{\tfrac{(s-n)}{2}-1}e^{-\pi\mu^{2}t}\mathrm{d}t = \frac{\pi^{n/2}\Gamma\left(\tfrac{s-n}{2}\right)}{\Gamma(\tfrac{s}{2})\sqrt{\det{G}}}\mu^{n-s}
\end{equation}
where the integral can be recognized from the Mellin transform
\begin{equation}\label{eq:Gamma_MellinTransformation}
    X^{-p}=\frac{1}{\Gamma(p)}\int_{0}^{\infty}t^{p-1}e^{-Xt}\mathrm{d}t
\end{equation}
for $X>0$ and $\Re(p)>0$. The resulting gamma-function expression provides the meromorphic continuation of this contribution. Combining both contributions, we obtain, for $\mu>0$,

\begin{equation}\label{eq:FullPoissonZ}
    \begin{aligned}
        \mathcal{Z}_{n}(s;G,x,y;&\mu) = \delta_{y\in\mathbb{Z}^{n}}\frac{\pi^{n/2}\Gamma\left(\tfrac{s-n}{2}\right)}{\Gamma(\frac{s}{2})\sqrt{\det{G}}}\mu^{n-s} \\
        & + \frac{2\pi^{s/2}}{\Gamma(\frac{s}{2})\sqrt{\det{G}}}\sum_{\substack{k\in\mathbb{Z}^{n} \\ k\neq y}}e^{2\pi\im(k-y)\cdot x}\left(\frac{\sqrt{Q_{k}^{*}(y)}}{\mu}\right)^{\tfrac{s-n}{2}}K_{\tfrac{s-n}{2}}\left(2\pi\mu\sqrt{Q_{k}^{*}(y)}\right)
    \end{aligned}
\end{equation}
Recovering Elizalde's result for $y=0$.\cite{elizalde1998} This representation provides the meromorphic continuation of the inhomogeneous Epstein zeta function to the entire complex $s$-plane. For fixed $z>0$, the modified Bessel function $K_\nu(z)$ is entire in its order $\nu$ and satisfies the asymptotic relation \eqref{Besselasympt} uniformly for $\nu$ in compact subsets of the complex plane. Since $G^{-1}$ is positive definite, $Q_k^*(y)$ grows quadratically with $|k|$, the terms in the Bessel-function series decay exponentially as $|k|\to\infty$, apart from polynomial factors whose growth is uniformly bounded when $s$ ranges over compact subsets of $\mathbb C$. The series therefore converges absolutely and locally uniformly in $s$, and represents an entire function of $s$. Hence, all possible poles originate exclusively from the $k=y$ term through the gamma-function ratio $\Gamma\left(\tfrac{s-n}{2}\right)/\Gamma(\tfrac{s}{2})$. For $y\notin\mathbb Z^n$, this contribution is absent and the inhomogeneous Epstein zeta function is entire. For $y\in\mathbb Z^n$, the possible simple poles occur at $s=n-2j$, $j\in\mathbb N_0$, subject to cancellations from the reciprocal gamma function, see Appendix \ref{app:PolesLaurent}.

For the homogeneous Epstein zeta function, we consider the limit $\mu\to0$ of Eq.~\eqref{genEpstein}. When $x\in\mathbb Z^n$, the lattice point $m=-x$ contributes $e^{-2\pi i x\cdot y}\mu^{-s}$ to the full inhomogeneous Epstein zeta function. For $\operatorname{Re}(s)>0$, this contribution diverges as $\mu\to0$. Since the homogeneous Epstein zeta function excludes this term, we must subtract it before taking the limit. Thus, for $\operatorname{Re}(s)>n$,
\begin{equation}
\lim_{\mu\to0} \left[ \mathcal Z_n(s;G,x,y;\mu) - \delta_{x\in\mathbb Z^n} e^{-2\pi i x\cdot y}\mu^{-s} \right]
= \mathcal Z_n(s;G,x,y).
\end{equation}
No subtraction is necessary when $x\notin\mathbb Z^n$. As $\mu$ decreases, the Bessel-function expansion in reciprocal space becomes progressively less efficient since the argument tends to small values for increasingly many lattice points. Consequently, the exponential asymptotic decay of the modified Bessel functions becomes effective only at increasingly large reciprocal-lattice distances.

To recover the functional equation of the Epstein zeta function, we consider the limit $\mu\to0$ of Eq.~\eqref{eq:ShiftedZeta_Mellin}, treating the exceptional reciprocal mode $k=y$ separately when $y\in\mathbb{Z}^{n}$. The following limit is taken for fixed $s$ with $\Re(s)<0$, away from the poles of the inhomogeneous function. For each $k\neq y$, the dual quadratic form is strictly positive and the individual integral already has a finite $\mu\to 0$ limit for $\Re(s)<n$. We obtain
\begin{equation}
    \begin{aligned}
        \lim_{\mu\to 0}\mathcal{Z}_{n}(s;G,x,y;\mu) &= \frac{\pi^{s/2}}{\Gamma(\frac{s}{2})\sqrt{\det{G}}}\sum_{\substack{k\in\mathbb{Z}^{n} \\ k\neq y}}e^{2\pi\im(k-y)\cdot x}\int_{0}^{\infty}t^{\tfrac{s-n}{2}-1}e^{-\tfrac{\pi}{t}Q_{k}^{*}(y)}\mathrm{d}t \\
        &= \frac{\pi^{s-\tfrac{n}{2}}\Gamma\left(\tfrac{n-s}{2}\right)}{\Gamma(\frac{s}{2})\sqrt{\det{G}}}\sum_{\substack{k\in\mathbb{Z}^{n} \\ k\neq y}}\frac{e^{2\pi\im(k-y)\cdot x}}{[Q_{k}^{*}(y)]^{\tfrac{n-s}{2}}}
    \end{aligned}
\end{equation}
The reciprocal-lattice series converges absolutely when $n-\Re(s)>n$, or, equivalently, $\Re(s)<0$. In this region, the bound $e^{-\pi\mu^{2}t}\leq 1$ ensures uniform convergence of the reciprocal-lattice series with respect to $\mu\geq 0$, allowing the interchange of the limit and summation when $k\neq y$. The identification of this limit with the homogeneous Epstein zeta function follows from the small-$\mu$ expansion of the punctured zeta function derived in Section \ref{sec:Smallmu_Taylor}. For fixed $s$ with $\Re(s)<0$, away from the poles of the inhomogeneous function, that expansion gives
$\widetilde{\mathcal{Z}}_{n}(s;G,x,y;\mu)\to \mathcal{Z}_{n}(s;G,x,y)$ as $\mu\to 0$. Since the coincident-point contribution also vanishes in this half-plane, the full function has the same limit. Consequently, we obtain
\begin{equation}\label{eq:ShiftedZeta_MuLimitToZero}
    \mathcal{Z}_{n}(s;G,x,y;0) = \frac{\pi^{s-\tfrac{n}{2}}\Gamma\left(\tfrac{n-s}{2}\right)e^{-2\pi\im y\cdot x}}{\Gamma(\frac{s}{2})\sqrt{\det{G}}}\mathcal{Z}_{n}\left(n-s; G^{-1},y,-x\right)
\end{equation}
which is the functional equation of the homogeneous Epstein zeta function, Eq. \eqref{Epsteinanalytcont}. When $y\in\mathbb{Z}^{n}$, the term $k=y$, treated separately, contributes
\begin{equation}
    \frac{\pi^{n/2}\Gamma\left(\tfrac{s-n}{2}\right)}{\Gamma(\frac{s}{2})\sqrt{\det{G}}}\mu^{n-s}
\end{equation}
which vanishes as $\mu\to 0$ for $\Re(s)<n$, away from the poles of the ratio of gamma functions. 

The essential difference between the cases $\mu>0$ and $\mu=0$ is that the former admits an exponentially convergent reciprocal-lattice representation involving modified Bessel functions $K_{\nu}$, whereas the direct limit $\mu\to0$ of this representation produces a reciprocal-lattice power series converging absolutely only for $\Re(s)<0$. This limitation can be overcome by Terras' decomposition, which separates the lattice into lower-dimensional contributions and retains rapidly convergent Bessel-function expansions even for $\mu=0$, as shown in the next section.

\subsection{Terras decomposition of the Inhomogeneous Epstein Zeta Function}\label{sec:Terras}
In the full-dimensional Poisson summation, the Bessel-function arguments are proportional to $\mu\sqrt{Q_{k}^{*}(y)}$ and therefore vanish for fixed reciprocal-lattice vectors as $\mu\to 0$. Consequently, the exponential decay becomes effective only at increasingly large reciprocal-lattice distances and the expansion at the limit $\mu\to 0$ reduces to an algebraically convergent reciprocal-lattice power series.

Terras' decomposition avoids this difficulty by partitioning the quadratic form into lower-dimensional blocks and applying Poisson summation only to a subset of the lattice coordinates. The resulting Bessel-function arguments involve products of direct- and reciprocal-lattice quadratic forms, rather than the inhomogeneity parameter $\mu$ alone. These arguments remain positive, after separating the exceptional $k=y$ and $m=-x$ contributions, even when $\mu=0$, thereby preserving exponential convergence.

The method also reduces the dimensionality of the individual lattice sums, although additional lower-dimensional Epstein zeta functions and contributions from the exceptional terms $k=y$ and $m=-x$ must be evaluated separately. Its numerical efficiency depends on the chosen lattice decomposition and the geometry of the quadratic form. We first consider the case $\mu>0$, before examining the limiting case $\mu=0$ in detail.

\paragraph{Case 1: $\mu>0$.} Following Terras’ decomposition method, we express the $n$-dimensional inhomogeneous Epstein zeta function, Eq. \eqref{genEpstein2}, in terms of lower-dimensional inhomogeneous Epstein zeta functions and additional rapidly convergent Bessel-function series.

Let us decompose the dimension as $n=r+d$, with $r,d\in\mathbb{N}$ and $r,d<n$. The lattice and shift vectors can then be partitioned accordingly
\begin{equation}
m = \begin{pmatrix} a \\ b \end{pmatrix},
\qquad
x = \begin{pmatrix} \alpha \\ \beta \end{pmatrix},
\qquad
y = \begin{pmatrix} \theta \\ \phi \end{pmatrix},
\end{equation}
where $a\in\mathbb{Z}^{r}$, $b\in\mathbb{Z}^{d}$, $\alpha,\theta\in\mathbb{R}^{r}$, and $\beta,\phi\in\mathbb{R}^{d}$. The matrix $G$ can likewise be partitioned into blocks
\begin{equation}
    G = \begin{pmatrix} A & C \\ C^{\top} & D \end{pmatrix},
\end{equation}
where $A\in\mathbb{R}^{r\times r}$, $D\in\mathbb{R}^{d\times d}$, and $C\in\mathbb{R}^{r\times d}$. Since $G$ is symmetric and positive definite, both $A$ and $D$ are symmetric and positive definite. Let $u=a+\alpha$ and $v=b+\beta$. The quadratic form \eqref{eq:quadform} can then be written as
\begin{equation}
    Q_m(x)= u^{\top}Au+2u^{\top}Cv+v^{\top}Dv \equiv Q(u,v).
\end{equation}
To facilitate the application of Poisson summation, we introduce the shifted vector $v+Lu$ for fixed $u$ and a matrix $L$, such that the mixed term of the quadratic form on $v$ is just $v$ displaced by a constant vector, which can be easily handled by Poisson summation as turning the shift $Lu$ into a phase in the exponential term. The matrix $L$ is obtained from expanding $(v+Lu)^{\top}D(v+Lu)$ and then matching the mixed term with $2u^{\top}Cv$ above, such that
\begin{equation}
    L=2(D+D^{\top})^{-1}C^{\top}=D^{-1}C^{\top}
\end{equation}
where the second equality results from $D$ being symmetric. Consequently, the quadratic form becomes
\begin{equation}\label{eq:QG}
\begin{aligned}
    Q(u,v)&=u^{\top}Au+(v+Lu)^{\top}D(v+Lu)-u^{\top}CD^{-1}C^{\top}u \\ 
    &=u^{\top}T_Du+(v+Lu)^{\top}D(v+Lu) \equiv T_D[u]+D[v+Lu],
\end{aligned}
\end{equation}
where $T_{D}=A-CD^{-1}C^{\top}$ is the Schur complement\cite{Zhang2006schur} of the block $D$ in $G$, which is also symmetric and positive definite. Here, we use the shorthand $D[z]=z^{\top}Dz$ and $T_D[z]=z^{\top}T_Dz$. One of the properties of the Schur complement that will be useful later is
\begin{equation}\label{detident}
\det G=\det D \det T_D
\end{equation}
The Terras decomposition allows us to partition the $n$-dimensional lattice into two subspaces of dimensions $r$ and $d=n-r$. There are $n-1$ possible choices for the dimensional partition, corresponding to $r=1,\ldots,n-1$. For example, in three dimensions, one may choose either $r=1,d=2$ or $r=2,d=1$. The particular partition can be selected according to which representation is most convenient for the numerical evaluation of the zeta function.

For fixed $a$, let us define $t_{a}=\beta+L(a+\alpha)$ and $\rho_{a}=\sqrt{T_{D}[a+\alpha]+\mu^{2}}$. The inhomogeneous Epstein zeta function can then be rewritten as
\begin{equation}
	\mathcal{Z}_{n}(s;G,x,y;\mu) = \sum_{a\in\mathbb{Z}^{r}}e^{2\pi\im a\cdot \theta} S_{a}
\end{equation}
where
\begin{equation}
	S_{a} = \sum_{b\in\mathbb{Z}^{d}}e^{2\pi\im b\cdot \phi}f_{a}[b+t_{a}]
\end{equation}
with $f_{a}[z]=(D[z]+\rho_{a}^{2})^{-s/2}$. For $\Re(s)>d$, the function $f_{a}$ is smooth and absolutely integrable, with sufficient decay for the application of the Poisson summation formula. Then, using Poisson summation\cite{Stein2011fourier}
\begin{equation}
	\sum_{b\in\mathbb{Z}^{d}}g(b) = \sum_{k\in\mathbb{Z}^{d}}\hat{g}(k)
\end{equation}
where $\hat{g}$ denotes the Fourier transform of $g$, defined by
\begin{equation}
	\hat{g}(k) = \int_{\mathbb{R}^{d}}g(z)e^{-2\pi\im k\cdot z}\mathrm{d}z
\end{equation}
Here, we have the function $g(z)=e^{2\pi\im z\cdot \phi}f_{a}[z+t_{a}]$ for a continuous variable $z$, then
\begin{equation}
	\hat{g}(k) = \int_{\mathbb{R}^{d}}f_{a}[z+t_{a}]e^{-2\pi\im(k-\phi)\cdot z}\mathrm{d}z = e^{2\pi\im(k-\phi)\cdot t_{a}}\hat{f}_{a}[k-\phi]
\end{equation}
Hence,
\begin{equation}
	S_{a} = \sum_{k\in\mathbb{Z}^{d}}e^{2\pi\im(k-\phi)\cdot t_{a}}\hat{f}_{a}[k-\phi]
\end{equation}
where
\begin{equation}
	\hat{f}_{a}[\lambda] = \int_{\mathbb{R}^{d}}\frac{e^{-2\pi\im \lambda\cdot z}}{(D[z] + \rho_{a}^{2})^{s/2}}\mathrm{d}z
\end{equation}
with $\lambda = k-\phi$. To evaluate this Fourier transform, we use the Mellin transformation of the gamma function in Equation \eqref{eq:Gamma_MellinTransformation}, such that
\begin{equation}
	\begin{aligned}
		\hat{f}_{a}[\lambda] &= \frac{1}{\Gamma(\frac{s}{2})}\int_{\mathbb{R}^{d}}e^{-2\pi\im\lambda\cdot z}\int_{0}^{\infty}t^{\tfrac{s}{2}-1}e^{-t(D[z]+\rho_{a}^{2})}\mathrm{d}t\mathrm{d}z \\
		&= \frac{1}{\Gamma(\frac{s}{2})}\int_{0}^{\infty}t^{\tfrac{s}{2}-1}e^{-t\rho_{a}^{2}}\left[\int_{\mathbb{R}^{d}}e^{-2\pi\im\lambda\cdot z}e^{-tD[z]}\mathrm{d}z\right]\mathrm{d}t
	\end{aligned}
\end{equation}
The interchange of the integrals is justified by Fubini's theorem in the initial domain $\Re(s)>d$, since the corresponding absolute integral is finite. Let $I$ denote the $d$-dimensional integral above. This can be evaluated as a Gaussian integral by introducing the substitution $w=\sqrt{t}D^{1/2}z$. Thus $\mathrm{d}w=t^{d/2}\sqrt{\det{D}}~\mathrm{d}z$, and $\lambda\cdot z=(D^{-1/2}\lambda)^{\top}w/\sqrt{t}$. Defining $\eta=D^{-1/2}\lambda/\sqrt{t}$, we obtain
\begin{equation}
	I = \frac{1}{t^{d/2}\sqrt{\det{D}}}\int_{\mathbb{R}^{d}}e^{-(|w|^{2}+2\pi\im\eta\cdot w)}\mathrm{d}w = \frac{\pi^{d/2}}{t^{d/2}\sqrt{\det{D}}}e^{-\tfrac{\pi^{2}}{t}D^{-1}[\lambda]}
\end{equation}
Therefore,
\begin{equation}
	\hat{f}_{a}[\lambda] = \frac{\pi^{d/2}}{\Gamma(\frac{s}{2})\sqrt{\det{D}}}\int_{0}^{\infty}t^{\tfrac{s-d}{2}-1}e^{-t\rho_{a}^{2}-\tfrac{\pi^{2}}{t}D^{-1}[\lambda]}~\mathrm{d}t
\end{equation}
We distinguish two cases according to whether $\lambda$ vanishes. For $\lambda=0$, the integral converges at the lower integration limit if $\Re(s)>d$. Since $k\in\mathbb{Z}^{d}$, this case occurs only when $\phi\in\mathbb{Z}^{d}$. Then, we obtain
\begin{equation}\label{eq:Terras_ExcepCase_Zeta}
	\hat{f}_{a}[0] = \frac{\pi^{d/2}}{\Gamma(\frac{s}{2})\sqrt{\det{D}}}\int_{0}^{\infty}t^{\tfrac{s-d}{2}-1}e^{-t\rho_{a}^{2}}\mathrm{d}t = \frac{\pi^{d/2}\Gamma\left(\tfrac{s-d}{2}\right)}{\Gamma(\frac{s}{2})\sqrt{\det{D}}}\frac{1}{\rho_{a}^{s-d}}
\end{equation}
After summing over $r$, this exceptional contribution produces a lower-dimensional inhomogeneous Epstein zeta function $\mathcal{Z}_{r}(s-d;T_{D},\alpha,\theta;\mu)$, with $r<n$. For $\lambda\neq 0$, the additional exponential factor involving $D^{-1}[\lambda]/t$ ensures convergence as $t\to 0$ for all complex $s$. We can use the Bessel function integral representation in Equation \eqref{eq:BesselFunction_IntegralRep} such that
\begin{equation}
	\hat{f}_{a}[\lambda] = \frac{2\pi^{s/2}}{\Gamma(\frac{s}{2})\sqrt{\det{D}}}\left(\frac{D^{-1}[\lambda]}{\rho_{a}^{2}}\right)^{\tfrac{s-d}{4}}K_{\tfrac{s-d}{2}}\left(2\pi\rho_{a}\sqrt{D^{-1}[\lambda]}\right)
\end{equation}
Substituting these results back into the inhomogeneous Epstein zeta function gives
\begin{align}
	\mathcal{Z}_{n}&(s;G,x,y;\mu) = \delta_{\phi\in\mathbb{Z}^{d}}\frac{\pi^{d/2}\Gamma\left(\tfrac{s-d}{2}\right)}{\Gamma(\tfrac{s}{2})\sqrt{\det{D}}}\mathcal{Z}_{r}(s-d;T_{D},\alpha,\theta;\mu) \\
	&\, + \frac{2\pi^{s/2}}{\Gamma(\tfrac{s}{2})\sqrt{\det{D}}}\sum_{a\in\mathbb{Z}^{r}}\sum_{\substack{k\in\mathbb{Z}^{d} \\ k\neq\phi}}e^{2\pi\im[a\cdot\theta + (k-\phi)\cdot t_{a}]} \left(\frac{D^{-1}[k-\phi]}{\rho_{a}^{2}}\right)^{\tfrac{s-d}{4}}K_{\tfrac{s-d}{2}}\left(2\pi\rho_{a}\sqrt{D^{-1}[k-\phi]}\right) \nonumber
\end{align}
The lower-dimensional $\mathcal{Z}_{r}(s-d;T_{D},\alpha,\theta;\mu)$ can be further reduced by applying Poisson summation in $r$ dimensions, obtaining
\begin{align}
	\mathcal{Z}_{r}&(s-d;T_{D},\alpha,\theta;\mu) = \delta_{\theta\in\mathbb{Z}^{r}}\frac{\pi^{r/2}\Gamma\left(\tfrac{s-n}{2}\right)}{\Gamma\left(\tfrac{s-d}{2}\right)\sqrt{\det{T_{D}}}}\mu^{n-s} \\
	&\quad+ \frac{2\pi^{\tfrac{s-d}{2}}}{\Gamma\left(\tfrac{s-d}{2}\right)\sqrt{\det{T_{D}}}}\sum_{\substack{k\in\mathbb{Z}^{r} \\ k\neq\theta}}e^{2\pi\im(k-\theta)\cdot\alpha}\left(\frac{T_{D}^{-1}[k-\theta]}{\mu^{2}}\right)^{\tfrac{s-n}{4}}K_{\tfrac{s-n}{2}}\left(2\pi\mu\sqrt{T_{D}^{-1}[k-\theta]}\right) \nonumber
\end{align}
Therefore, the $n$-dimensional inhomogeneous Epstein zeta function becomes
\begin{align}\label{eq:InhomogZeta_PartialPoisson}
	\mathcal{Z}_{n}&(s;G,x,y;\mu) = \delta_{y\in\mathbb{Z}^{n}}\frac{\pi^{n/2}\Gamma\left(\tfrac{s-n}{2}\right)}{\Gamma(\tfrac{s}{2})\sqrt{\det{G}}}\mu^{n-s} \\
	&\quad + \delta_{\phi\in\mathbb{Z}^{d}}\frac{2\pi^{s/2}}{\Gamma(\tfrac{s}{2})\sqrt{\det{G}}}\sum_{\substack{k\in\mathbb{Z}^{r} \\ k\neq\theta}} e^{2\pi\im(k-\theta)\cdot \alpha}\left(\frac{T_{D}^{-1}[k-\theta]}{\mu^{2}}\right)^{\tfrac{s-n}{4}}K_{\tfrac{s-n}{2}}\left(2\pi\mu\sqrt{T_{D}^{-1}[k-\theta]}\right) \nonumber\\
	&\quad + \frac{2\pi^{s/2}}{\Gamma(\tfrac{s}{2})\sqrt{\det{D}}}\sum_{a\in\mathbb{Z}^{r}}\sum_{\substack{k\in\mathbb{Z}^{d} \\ k\neq\phi}}e^{2\pi\im[a\cdot \theta + (k-\phi)\cdot t_{a}]}\left(\frac{D^{-1}[k-\phi]}{\rho_{a}^{2}}\right)^{\tfrac{s-d}{4}}K_{\tfrac{s-d}{2}}\left(2\pi\rho_{a}\sqrt{D^{-1}[k-\phi]}\right) \nonumber
\end{align}
Similar to Equation \eqref{eq:FullPoissonZ}, the Bessel-function series are entire in $s$, while the gamma-function contribution contains the possible poles. This representation therefore provides the meromorphic continuation of the zeta function to the whole complex $s$-plane.

\paragraph{Case 2: $\mu=0$.} In this case, the possible singularity in the denominator is not removed by $\mu$. If $\alpha\notin\mathbb{Z}^{r}$, then $a+\alpha\neq 0$ for every $a\in\mathbb{Z}^{r}$ and consequently $T_{D}[a+\alpha]>0$. The preceding decomposition can therefore still be applied, taking care of using the appropriate $\rho_{a}$. However, if $\alpha\in\mathbb{Z}^{r}$, there exists an $a_{0}=-\alpha$ for which $\rho_{a_{0}}=0$. In this case, the argument of the modified Bessel function vanishes and the corresponding contribution must be also treated separately.

Let us therefore consider this exceptional case before applying Poisson summation. For $a=-\alpha$, we have $u=0$, $t_{-\alpha}=\beta$, and the quadratic form \eqref{eq:QG} becomes $Q_G(0,v)=D[v]$. Then, the corresponding contribution is just $\mathcal{Z}_{d}(s;D,\beta,\phi)$, with the singular term being excluded as well. For the remaining terms, $a+\alpha\neq 0$ and the previous procedure can be applied for $\rho_{a}=\sqrt{T_{D}[a+\alpha]}$. The exceptional case similar to Equation \eqref{eq:Terras_ExcepCase_Zeta} here contributes an $r$-dimensional homogeneous Epstein zeta function, $\mathcal{Z}_{r}(s-d;T_{D},\alpha,\theta)$. Combining all exceptional contributions with the remaining lattice points gives
\begin{align}\label{genEpstein2mu0}
\nonumber
\mathcal{Z}&_n(s;G,x,y) = \delta_{\alpha\in\mathbb{Z}^{r}}
e^{-2\pi i \alpha\cdot\theta} ~\mathcal{Z}_d(s;D,\beta,\phi)
+\delta_{\phi\in\mathbb{Z}^{d}} \frac{\pi^{d/2}\Gamma(\frac{s-d}{2})} 
{\Gamma(\frac{s}{2})\sqrt{\det D}}~\mathcal{Z}_r(s-d;T_D,\alpha,\theta)\\
&+\frac{2\pi^\frac{s}{2}}{\Gamma(\frac{s}{2})\sqrt{\det D}} \sum_{\substack{a\in\mathbb{Z}^{r}\\ a+\alpha\ne0}}
\sum_{\substack{k\in\mathbb{Z}^{d}\\ k-\phi\ne0}}
e^{2\pi i [a\cdot\theta+ (k-\phi)\cdot t_a]} \left( \frac{D^{-1}[k-\phi]}{T_D[a+\alpha]} \right)^{\frac{s-d}{4}}\\
\nonumber
&\quad\times K_{\frac{s-d}{2}} \left( 2\pi\sqrt{T_D[a+\alpha]D^{-1}[k-\phi]} \right).
\end{align}
Similar to the previous case, Eq. \eqref{genEpstein2mu0} provides the meromorphic continuation to the entire complex $s$-plane.

Finally, we compare to Terras' original decomposition of the Epstein zeta function\cite{terras-1973} where $x,y=0$ was used, which implies $\alpha,\beta=0$, $\phi,\theta=0$ and $t_a=La$. This special case of Eq. \eqref{genEpstein2mu0} results in
\begin{equation}\label{genEpstein2mu0b}
    \begin{aligned}
        \mathcal{Z}_n&(s;G,0,0) = \mathcal{Z}_d(s;D,0,0) +\frac{\pi^{d/2}\Gamma(\frac{s-d}{2})}{\Gamma(\frac{s}{2})\sqrt{\det D}}~\mathcal{Z}_r(s-d;T_D,0,0) \\
        &+\frac{2\pi^\frac{s}{2}}{\Gamma(\frac{s}{2})\sqrt{\det D}} \sum_{\substack{a\in\mathbb{Z}^{r}\backslash\{0\} \\ k\in\mathbb{Z}^{d}\backslash \{0\}}} e^{2\pi i k\cdot La} \left( \frac{D^{-1}[k]}{T_D[a]} \right)^{\frac{s-d}{4}} K_{\frac{s-d}{2}} \left( 2\pi\sqrt{T_D[a]D^{-1}[k]} \right)
    \end{aligned}
\end{equation}
This is identical to Eq. (2.3) in Terras' original 1973 article\cite{terras-1973} except for a factor of $\tfrac{1}{2}$ appearing in Terras' definition of the ordinary Epstein zeta function and her definition for the exponent $\rho=\tfrac{s}{2}$.

\subsection{The Crandall-Buchheit Approach}\label{CrandallBuchheit}
A different approach to evaluating the inhomogeneous Epstein zeta function is provided by the Crandall-Buchheit method,\cite{Buchheit2026c} which employs incomplete gamma functions. The decomposition of inverse-power lattice sums into rapidly convergent direct- and reciprocal-lattice contributions is a generalization of the classical Ewald method\cite{Ewald1921}. In particular, Crandall's representation of the Epstein zeta function employs incomplete gamma functions arising from a splitting of the Mellin integral, followed by Poisson summation.\cite{crandall1998fast} This formulation provides an exact Ewald-type decomposition for general inverse-power interactions $r^{-s}$, with analytic continuation in the exponent $s$.

Let us introduce a Riemann splitting parameter $\lambda>0$, that play the role of a length scale in a lattice, and divide the theta function representation of $\mathcal{Z}_{n}$ into parametrized upper and lower contributions
\begin{align}
\mathcal Z_n^{>,\lambda}(s;G,x,y;\mu) &=\frac{\pi^{s/2}}{\Gamma(\tfrac{s}{2})}
\int_{\lambda^{-2}}^\infty t^{s/2-1}e^{-\pi\mu^2t} \Theta_n(t;G,x,y)~\mathrm dt,\label{eq:CBupper}\\ 
\mathcal Z_n^{<,\lambda}(s;G,x,y;\mu)
&=\frac{\pi^{s/2}}{\Gamma(\tfrac{s}{2})} \int_0^{\lambda^{-2}} t^{s/2-1}e^{-\pi\mu^2t} \Theta_n(t;G,x,y)~\mathrm dt\label{eq:CBlower}
\end{align}
with $\Theta_n$ defined in Eq.~\eqref{eq:theta}. Here, we restrict ourselves to $\mu>0$, as the case $\mu=0$ has been treated extensively by Buchheit et al.\cite{Buchheit2026a,Buchheit2026c}
This generalized Riemann splitting, combined with the application of the Poisson summation formula to the lower contribution, constitutes an Ewald decomposition into two exponentially convergent sums over the direct and reciprocal lattices, respectively.\cite{Ewald1921,Johnson2007,Osychenko2012}

The upper contribution is evaluated in direct-lattice space, whereas Poisson summation transform the lower contribution into a reciprocal-lattice representation. For large $t$, the direct-space terms are exponentially suppressed with increasing lattice-vector length. For small $t$, the reciprocal-space terms contain factors of the form $e^{-\tfrac{\pi}{t}Q_{k}^{*}(y)}$ that suppress the contributions from large reciprocal-lattice vectors. The splitting parameter $\lambda$ may therefore be chosen to balance the convergence rates of the two sums.

We first consider the upper contribution. Let $\rho_{m,\mu}=\sqrt{Q_{m}(x)+\mu^{2}}$ and $u=\lambda^{2}t$. Substituting into Eq.~\eqref{eq:CBupper} gives
\begin{equation}\label{eq:CBupper-sum} \mathcal Z_n^{>,\lambda}(s;G,x,y;\mu)
=\frac{\pi^{s/2}}{\lambda^s\Gamma(\tfrac{s}{2})} \sum_{m\in\mathbb Z^n}e^{2\pi i m\cdot y}
C_{s/2}^{>}\!\left(\frac{\rho_{m,\mu}}{\lambda}\right),
\end{equation}
where the upper Crandall function is
\begin{equation}\label{eq:CB-Cupper}
C_p^{>}(r)=\int_1^\infty u^{p-1}e^{-\pi r^2u}~\mathrm du =\frac{\Gamma(p,\pi r^2)}{(\pi r^2)^p}.
\end{equation}
and $\Gamma(p,z)$ is the upper incomplete gamma function, Equation \eqref{eq:Gamma_UpperIncomplete}. Likwise, the corresponding lower Crandall function can be defined as
\begin{equation}\label{eq:CB-Clower}
C_p^{<}(r)=\int_0^1u^{p-1}e^{-\pi r^2u}~\mathrm du =\frac{\gamma(p,\pi r^2)}{(\pi r^2)^p},
\qquad \operatorname{Re}(p)>0,
\end{equation}
where $\gamma(p,z)$ is the lower incomplete gamma function and the integral representation is initially valid for $\Re(p)>0$ and the right-hand side providing its meromorphic continuation in $p$.

For the lower contribution, we can use the theta-transformation formula in Equation \eqref{eq:JacobiInversion} such that
\begin{align}\label{eq:CBlower-integral}
\mathcal Z_n^{<,\lambda}(s;G,x,y;\mu) =&\frac{\pi^{s/2}\lambda^{n-s}e^{-2\pi i x\cdot y}}
{\Gamma(\tfrac{s}{2})\sqrt{\det G}} \sum_{k\in\mathbb Z^n}e^{2\pi ik\cdot x}\int_0^1u^{(s-n)/2-1} e^{-\pi u\left(\tfrac{\mu}{\lambda}\right)^2 -\tfrac{\pi}{u}\lambda^{2} Q^*_k(y)}\mathrm du
\end{align}
Here we recognize the incomplete Bessel function,
\begin{align}\label{eq:CB-Kdef}
\mathcal K_p(\alpha,\beta) =\int_0^1u^{p-1}e^{-\pi\beta^2u-\pi\alpha^2/u}~\mathrm du
=\int_1^\infty v^{-p-1}e^{-\pi\alpha^2v-\pi\beta^2/v}~\mathrm dv,
\end{align}
where the second representation follows from $v=1/u$. For $\alpha>0$ and $\beta=0$ we obtain
\begin{equation}\label{eq:CB-Kupper}
\mathcal K_p(\alpha,0)=C_{-p}^{>}(\alpha),
\end{equation}
whereas for $\alpha=0$
\begin{equation}\label{eq:CB-Klower}
\mathcal K_p(0,\beta)=C_p^{<}(\beta).
\end{equation}
For $\alpha>0$, $\mathcal{K}_{p}(\alpha,\beta)$ is entire in $p$. These and further identities are also discussed by Buchheit et al.\cite{Buchheit2026c} The lower contribution now can be written as
\begin{equation}\label{eq:CBlower-K}
\mathcal Z_n^{<,\lambda}(s;G,x,y;\mu) =\frac{\pi^{s/2}\lambda^{n-s}e^{-2\pi i x\cdot y}}
{\Gamma(\tfrac{s}{2})\sqrt{\det G}} \sum_{k\in\mathbb Z^n}e^{2\pi ik\cdot x}
\mathcal K_{\tfrac{s-n}{2}}\!\left(\lambda \sqrt{Q^*_k(y)},\frac{\mu}{\lambda}\right).
\end{equation}
The full parametrized inhomogeneous Epstein zeta function then becomes
\begin{align}\label{eq:CB-final}
\mathcal Z_n(s;G,x,y;\mu) &= \frac{\pi^{s/2}}{\lambda^s\Gamma(\tfrac{s}{2})}
\Bigg[\sum_{m\in\mathbb Z^n}e^{2\pi i m\cdot y} \mathcal K_{-\tfrac{s}{2}}\!\left(\frac{\rho_{m,\mu}}{\lambda},0\right)
\nonumber\\
&\quad+\frac{\lambda^n e^{-2\pi i x\cdot y}}{\sqrt{\det G}} \sum_{k\in\mathbb Z^n}e^{2\pi ik\cdot x}
\mathcal K_{\tfrac{s-n}{2}}\!\left(\lambda \sqrt{Q^*_k(y)},\frac{\mu}{\lambda}\right) \Bigg]
\end{align}
The direct- and reciprocal-lattice contributions exhibit Gaussian decay governed by $e^{-\pi\rho_{m,\mu}^{2}/\lambda^{2}}$ and $e^{-\pi\lambda^{2}Q_{k}^{*}(y)}$, respectively. Although this representation is independent of $\lambda$, this parameter may be chosen to balance the convergence rates of the two sums. As the Bessel-function expansions, this derivation is initially valid for $\Re(s)>n$, but Eq. \eqref{eq:CB-final} provides a meromorphic continuation to the entire complex $s$-plane once the exceptional contribution is continued as shown below.

When $y\in\mathbb Z^n$, the reciprocal-space series may include the exceptional term $k=y$, thus $Q_{k}^{*}(y)=0$ and
\begin{equation}\label{eq:CB-zero-mode}
\mathcal K_{\tfrac{s-n}{2}}\!\left(0,\frac{\mu}{\lambda}\right) =\int_0^1u^{\tfrac{s-n}{2}-1}e^{-\pi(\mu/\lambda)^2u}\,\mathrm du.
\end{equation}
The integral converges initially for $\Re(s)>n$, while expanding the exponential here yield its meromorphic continuation,
\begin{equation}\label{eq:CB-zero-series}
\mathcal K_{\tfrac{s-n}{2}}\!\left(0,\frac{\mu}{\lambda}\right) =\sum_{j=0}^\infty \frac{(-\pi\mu^2/\lambda^2)^j}{j!\,\left(\tfrac{s-n}{2}+j\right)}.
\end{equation}
The resulting simple poles at $s=n-2j$, $j\in\mathbb{N}_{0}$, are cancelled whenever $s$ is a nonpositive even integer by the zeros of $1/\Gamma(\frac{s}{2})$. All remaining lattice contributions are entire in $s$.

Here we also note an alternative representation of the incomplete Bessel function as
\begin{align}\label{eq:CB-Kseries}
\mathcal K_p(\alpha,\beta) &=\sum_{j=0}^\infty\frac{(-\pi\beta^2)^j}{j!} \int_0^1u^{p+j-1}e^{-\pi\alpha^2/u}~\mathrm du
=\sum_{j=0}^\infty\frac{(-\pi\beta^2)^j}{j!} C_{-p-j}^{>}(\alpha).
\end{align}
for $\alpha>0$. This expansion is particularly useful when $\beta=\mu/\lambda$ is small. The case $\alpha=0$ must be treated separately, using Eq.~\eqref{eq:CB-zero-series}.

\section{Computational Aspects}
\subsection{Taylor expansion for small $\mu$ values}\label{sec:Smallmu_Taylor}
The homogeneous limit used in deriving Eq. \eqref{eq:ShiftedZeta_MuLimitToZero} can be justified by a Taylor expansion of the punctured inhomogeneous Epstein zeta function in powers of $\mu^{2}$. This expansion also provides a computational alternative when Bessel-function arguments become small as $\mu\to 0$, making individual terms difficult to evaluate accurately. It expresses the punctured zeta function in terms of homogeneous Epstein zeta functions evaluated at successively higher values of $s$.

For fixed $G$ and $x$, define
\begin{equation}
    q_{\min} = \min_{\substack{m\in\mathbb{Z}^{n} \\ m\neq-x}} Q_{m}(x) > 0
\end{equation}
For $Q_{m}(x)>0$ and $\mu^{2}<q_{\min}$, the binomial expansion gives
\begin{equation}
\left[Q_m(x)+\mu^2\right]^{-s/2} = \sum_{k=0}^{\infty} \frac{(-1)^k}{k!}
\frac{\Gamma(\frac{s}{2}+k)}{\Gamma(\frac{s}{2})} \frac{\mu^{2k}}{[Q_m(x)]^{\tfrac{s+2k}{2}}},
\end{equation}
Summing over the nonzero shifted lattice vectors yields
\begin{equation}\label{Taylor}
\mathcal Z_n(s;G,x,y;\mu) = \sum_{k=0}^{\infty}
\frac{(-1)^k}{k!} \frac{\Gamma(\frac{s}{2}+k)}{\Gamma(\frac{s}{2})} \mu^{2k} \mathcal Z_n(s+2k;G,x,y,0).
\end{equation}
The full inhomogeneous Epstein zeta function is therefore
\begin{equation}\label{eq:Taylor_FullZeta}
    \mathcal{Z}_{n}(s;G,x,y;\mu) = \delta_{x\in\mathbb{Z}^{n}}e^{-2\pi\mathrm{i} x\cdot y}\mu^{-s} + \sum_{k=0}^{\infty} \frac{(-1)^{k}}{k!}\frac{\Gamma(\frac{s}{2}+k)}{\Gamma(\frac{s}{2})}\mu^{2k}\mathcal{Z}_{n}(s+2k;G,x,y)
\end{equation}
When $x\notin\mathbb{Z}^{n}$, the full and punctured zeta functions coincide. The expansion is initially derived for $\Re(s)>n$, where absolute convergence justifies interchanging the lattice sum and the Taylor series. For sufficiently large $k$, the shifted homogeneous zeta functions admit bounds proportional to $q_{\min}^{-k}$, uniformly for $s$ in compact sets. Together with the at-most-polynomial growth of $(s/2)_{k}/k!$ (where $(x)_j=\Gamma(x+j)/\Gamma(x)$ denotes the Pochhammer symbol), these bounds ensure absolute and locally uniform convergence for $\mu^{2}<q_{\min}$, away from the poles in $s$. Equation \eqref{Taylor} consequently extends to the complex $s$-plane as a meromorphic identity. At removable singularities, each product $(s/2)_{k}~\mathcal{Z}_{n}(s+2k;G,x,y)$ is evaluated by continuation in $s$, including cases where a zero of the gamma-function ratio cancels a pole of the homogeneous zeta function.

In particular, for fixed $s$ away from the poles of the inhomogeneous function,
\begin{equation}
    \widetilde{\mathcal{Z}}_{n}(s;G,x,y;\mu) = \mathcal{Z}_{n}(s;G,x,y)+\mathcal{O}(\mu^{2})
\end{equation}
for $\mu\to 0$. This establishes the homogeneous limit of the punctured function. For $\Re(s)<0$, the additional contribution $\delta_{x\in\mathbb{Z}^{n}}e^{-2\pi\mathrm{i} x\cdot y}\mu^{-s}$ also vanishes, so the full zeta function has the same limit, as used in deriving Eq. \eqref{eq:ShiftedZeta_MuLimitToZero}.

The guaranteed convergence domain is controlled by the shortest nonzero shifted lattice vector in the metric defined by $G$. For fixed $G$, $q_{\min}$ tends to zero as $x$ approaches an integer vector without coinciding with it. The relevant small parameter for numerical evaluation is therefore $\mu^{2}/q_{\min}$.

\subsection{Optimization of the Terras decomposition}
The numerical efficiency of the Terras decomposition depends on both the dimensional partition $n=r+d$ and the geometry of the corresponding blocks of $G$. For a fixed ordering of the lattice coordinates, there are $n-1$ dimensional splits, with $r=1,\cdots, n-1$. The ordered partitions $(r,d)$ and $(d,r)$ may have different computational costs in general because Poisson summation acts on the $d$-dimensional block. The resulting Bessel-function orders, algebraic prefactors, and additional contributions therefore depend on the orientation of the partition.

Let us consider $\mu>0$ and the representation in Eq. \eqref{eq:InhomogZeta_PartialPoisson}. In its double sum, the modified Bessel function has argument
\begin{equation}
 z_{a,k}=2\pi\sqrt{\bigl(T_D[a+\alpha]+\mu^2\bigr)D^{-1}[k-\phi]}
\end{equation}
for $a\in\mathbb{Z}^{r}$, $k\in\mathbb{Z}^{d}$, and $k-\phi\neq 0$. At fixed order $\nu=(s-d)/2$ and large positive $z$,
\begin{equation}
 K_{(s-d)/2}(z)\sim\sqrt{\frac{\pi}{2z}}e^{-z} \left[1+\frac{(s-d)^2-1}{8z}+\mathcal{O}(z^{-2})\right]
\end{equation}
The exponential decay is thus governed by $T_{D}$ and $D^{-1}$ in the double sum. When $\phi\in\mathbb{Z}^{d}$, an additional single Bessel-function sum is present, with arguments governed by $T_{D}^{-1}$ and $\mu$.

A preliminary diagnostic is provided by the smallest argument in each sum:
\begin{equation}\label{eq:zmin_double}
    z_{\min}^{\mathrm{double}} = 2\pi \sqrt{\left(\mu^{2}+\min_{a\in\mathbb{Z}^{r}}T_{D}[a+\alpha]\right) \min_{\substack{k\in\mathbb{Z}^{d} \\ k\neq\phi}}D^{-1}[k-\phi]}
\end{equation}
and, when $\phi\in\mathbb{Z}^{d}$,
\begin{equation}\label{eq:zmin_single}
    z_{\min}^{\mathrm{single}} = 2\pi\mu \min_{\substack{k\in\mathbb{Z}^{r} \\ k\neq \theta}}\sqrt{T_{D}^{-1}[k-\theta]}
\end{equation}
Larger minimum arguments can improve convergence, but they do not account for the multiplicity of short vectors, the algebraic prefactors, or the cost of evaluating individual terms.

To assess the number of terms retained under an argument cutoff, define
\begin{equation}\label{eq:terras_count}
    N_{r,d}(Z) = \#\left\{(a,k)\in\mathbb{Z}^{r}\times\mathbb{Z}^{d}: k\neq\phi,\, z_{a,k}\leq Z\right\}
\end{equation}
This counting function has an asymptotic dependence on the dimensional partition that can be obtained from ellipsoidal lattice-point counts. Let $\rho_{a}=\sqrt{T_{D}[a+\alpha]+\mu^{2}}$, $\eta_{k}=\sqrt{D^{-1}[k-\phi]}$, and $R=Z/2\pi$, where $k\neq\phi$, and let $V_{j}$ be the volume of the $j$-dimensional ball of unit radius. At $t\to \infty$,
\begin{equation}
    \#\{a\in\mathbb{Z}^{r}: \rho\leq t\} \sim \frac{V_{r}t^{r}}{\sqrt{\det{T_{D}}}}
\end{equation}
and
\begin{equation}
    \#\{k\in\mathbb{Z}^{d}: k\neq\phi, \eta_{k}\leq t\} \sim V_{d}t^{d}\sqrt{\det{D}}
\end{equation}
Consequently, as $R\to\infty$,
\begin{equation}\label{eq:terras_count_asymptotic}
    N_{r,d}(2\pi R) \sim 
    \begin{cases}
        \displaystyle
        V_{d}\sqrt{\det{D}}\,\mathcal{Z}_{r}(d;T_{D},\alpha,0;\mu)\,R^{d} & r<d \\
        \displaystyle
        rV_{r}^{2}\sqrt{\frac{\det{D}}{\det{T_{D}}}}R^{r}\log{R} & r=d \\
        \displaystyle
        \frac{V_{r}}{\sqrt{\det{T_{D}}}}\,\mathcal{Z}_{d}(r;D^{-1},-\phi,0)\,R^{r} & r>d
    \end{cases}
\end{equation}
For $r<d$, the first expression follows by summing the reciprocal counting estimate over $a$, since $\sum_{a}\rho_{a}^{-d}$ converges. For $r>d$, the roles of the two counting functions are interchanged, so we can expect the asymptotic growth for $r\neq d$ to be $\sim Z^{\max(r,d)}$. When $r=d$, the corresponding borderline sum produces the logarithmic factor. Since
\begin{equation}
    \max(r,d) = \frac{n+|r-d|}{2},
\end{equation}
balanced or nearly balanced partitions minimize the leading power of $Z$ in this counting function. In four dimensions, the partition $(2,2)$ gives growth proportional to $Z^{2}\log Z$, whereas $(1,3)$ and $(3,1)$ give growth proportional to $Z^{3}$. In five dimensions, $(2,3)$ and $(3,2)$ give growth proportional to $Z^{3}$, compared with $Z^{4}$ for $(1,4)$ and $(4,1)$.

These asymptotic statements, however, concern only the number of terms below a common argument cutoff. Their coefficients depend on the lattice geometry and the shifts, and the cutoff required for a prescribed accuracy also depends on the alggebraic prefactors and the Bessel order. In particular, changing $d$ changes the order $(s-d)/2$ of the Bessel function, so a common cutoff does not generally give the same truncation error for every partition. For fixed parameters, exponential decay suggests a cutoff of order $\log(1/\epsilon)$ for a small absolute tolerance $\epsilon$, but an accuracy estimate must include the weighted tails of all contributions.

When $\phi\in\mathbb Z^d$, the additional single sum has counting function
\begin{equation}\label{eq:terras_single_count}
    M_r(Z) = \#\left\{k\in\mathbb Z^r: k\ne\theta,\, 2\pi\mu\sqrt{T_D^{-1}[k-\theta]}\le Z\right\}
\end{equation}
with
\begin{equation}\label{eq:terras_single_count_asymptotic}
    M_r(Z) \sim V_{r}\sqrt{\det{T_{D}}} \left(\frac{Z}{2\pi\mu}\right)^r
\end{equation}
as $Z\to\infty$ with $\mu>0$ fixed. This contribution does not change the leading growth rates in Eq.~\eqref{eq:terras_count_asymptotic}, but its coefficient can be important at practical tolerances.

The comparison is not uniform as $\mu\to 0$. The coefficient in Eq. \eqref{eq:terras_single_count_asymptotic} grows as $\mu^{-r}$. Moreover, if $\alpha\in\mathbb{Z}^{r}$, the contribution at $a=-\alpha$ in the double sum has $\rho_{a}=\mu$, and its retained-term count grows as $V_{d}\sqrt{\det{D}}\left(Z/(2\pi\mu)\right)^{d}$ as $\mu\to 0$ at fixed $Z>0$. The Taylor expansion in Section \ref{sec:Smallmu_Taylor} should therefore also be considered when selecting an evaluation method for small $\mu$. For $\mu=0$, the counting argument applies to the nonexceptional double sum, that is, after restricting to $a\neq -\alpha$ and $k\neq \phi$. The corresponding radii then have strictly positive minima. The additional lower-dimensional homogeneous zeta functions in Eq. \eqref{genEpstein2mu0} must be included separately in the computational cost.

An illustrative numerical comparison is given in Table \ref{tab:Terras_PartitionCounts}. We consider $n=4$, $x=y=0$, $\mu=1$, and $s=6$, and retain the coordinate ordering shown for each Gram matrix. For each partition, the argument cutoff was selected so that the observed relative error against the full Poisson-summed representation, Eq. \eqref{eq:FullPoissonZ}, was below $10^{-12}$. The counts include both Bessel-function sums and all lattice-vector multiplicities.
\begin{table}[ht!]
    \centering
    \caption{Retained Bessel summands for two four-dimensional Gram matrices with determinant one. The counts correspond to an observed relative error below $10^{-12}$ for $x=y=0$, $\mu=1$, and $s=6$.}
    \begin{tabular}{c|c|c} \hline
    $(r,d)$ & $G=I_{4}$ & $G=\operatorname{diag}(9,1,1,1/9)$ \\ \hline
    $(1,3)$ & $1484$ & $282$ \\
    $(2,2)$ & $1024$ & $368$ \\ 
    $(3,1)$ & $2132$ & $2130$ \\ \hline
    \end{tabular}
    \label{tab:Terras_PartitionCounts}
\end{table}

The balanced partition retains fewer terms for the cubic example, whereas the anisotropic $G$ favors $(1,3)$. For $G=I_{5}$, $s=7$ and same shifts and inhomogeneity, the ordered partitions $(1,4)$, $(2,3)$, $(3,2)$, and $(4,1)$ retained $9922$, $4266$, $5698$, and $16258$ terms, respectively. These comparisons illustrate both the preference for balanced dimensions and the distinction between the two orientations of a partition.

The fractional and phase shifts influence the comparison through both the arguments and the phases. The vector $\alpha$ enters $\rho_{a}$, while $\phi$ determines the reciprocal displacement $k-\phi$ and the presence of the additional single sum. The double-sum phase is
$\exp\left[2\pi\mathrm{i}\left[a\cdot \theta+(k-\phi)\cdot t_{a}\right]\right]$ with $t_{a} = \beta + D^{-1}C^{\top}(a+\alpha)$. These phases have unit modulus and hence do not change the absolute magnitudes of the individual double-sum terms. They can nevertheless produce substantial cancellation. The vector $\theta$ also affects the arguments of the additional single sum through $k-\theta$.

For a finite approximation assembled from contributions $c_{j}$, the ratio
\begin{equation}
    \kappa_{\mathrm{sum}} = \frac{\sum_{j}|c_{j}|}{\left|\sum_{j}c_{j}\right|}
\end{equation}
measures its sensitivity to cancellation when the denominator is nonzero. This assessment should include the exceptional contributions and any lower-dimensional zeta terms, as well as the Bessel-function sums. Pairwise or compensated summation, and possible higher precision, may be required when $\kappa_{\mathrm{sum}}$ is large.

The choice of lattice basis provides an additional degree of freedom. Let $B$ be a basis matrix with $G=B^{\top}B$. A unimodular transformation $B'=BU$ with $U\in GL(n,\mathbb{Z})$ and $|\det{U}|=1$ gives $G'=U^{\top}GU$, $x'=U^{-1}x$, and $y'=U^{\top}y$, leaving the zeta function invariant, $\mathcal{Z}_{n}(s;G,x,y;\mu) = \mathcal{Z}_{n}(s;G',x',y';\mu)$. Although the full function is unchanged, the geometry of the blocks and the convergence of the resulting representation can change.

Lattice-basis reduction can facilitate enumeration and provide useful candidate bases. The Lenstra-Lenstra-Lov\'asz algorithm\cite{lenstra1982,Schnorr19871} offers a relatively inexpensive preprocessing step, while Korkine-Zolotarev reduction\cite{korkine1873} provides a stronger reduction at greater computational cost. Their effectiveness must be assessed using the present cost model, since neither method guarantees the best Terras partition.

For a fixed coordinate basis, choosing a $d$-dimensional Poisson-summed block gives $\binom{n}{d}$ coordinate subsets. Thus there are $2^{n-2}$ nontrivial oriented block choices across all dimensions, before considering more general unimodular transformations. Permutations internal to either block leave the mathematical counting problem unchanged. An exhaustive search over all block choices can therefore become expensive in higher dimensions.

A practical optimization strategy consists of the following steps:
\begin{itemize}
    \item \textit{Basis reduction:} Generate candidate bases, optionally using lattice reduction, and examine balanced or nearly balanced partitions first. Include alternative block choices suggested by the lattice geometry and the shifts.
    
    \item \textit{Partition generation:} Compute the block quantities using matrix factorizations and linear solves. Estimate the argument distribution and the numbers of retained terms in all contributions. Exact evaluation of the minima in Eqs. \eqref{eq:zmin_double} and \eqref{eq:zmin_single} can require closest- or shortest-vector searches. Bounds or limited enumeration may be preferable for preliminary screening.

    \item \textit{Selection:} Compare the promising candidates at the prescribed accuracy, including preprocessing, enumeration, special-function evaluation, and summation costs. Select the candidate with the lowest estimated total cost and verify its accuracy against an independent representation or an appropriate truncation bound.
\end{itemize}
Balanced partitions consequently provide a principled starting point for the search. The final selection depends on the geometry-dependent coefficients, shifts, $\mu$, $s$, the required accuracy, and the implementation used to evaluate the retained terms. For applications in two or three dimensions, this whole process can be reduced to selecting an appropriate basis, since the partitions $(1,2)$ and $(2,1)$ may behave similarly for $n=3$, while for $n=2$ there is only one possible partition.

\subsection{Direct summation for large exponents $s$}\label{sec:DirectSum}
In the region of absolute convergence, direct summation of the inhomogeneous Epstein zeta function with efficient tail corrections can become computationally attractive for sufficiently large real exponents $s>n$.\cite{burrows-2020} Its efficiency relative to the Terras or Crandall-Buchheit representations depends on the quadratic form, the remaining parameters, the required accuracy, and the implementation. For large $s$, the largest contributions come from lattice points with the smallest denominators. In three dimensions, for example, it has been found that direct summation becomes competitive for $s\geq 10$, however, a detailed computational study needs to be done to settle a more precise rule.

Consider the direct sum restricted to a sphere of radius $R$,
\begin{equation}\label{eq:TruncationError1}
    \mathcal{Z}_{n}^{(R)}(s;G,x,y;\mu) = {\sum_{\substack{m\in\mathbb{Z}^{n} \\ |m|\leq R}}}' \frac{e^{2\pi\mathrm{i} m\cdot y}}{\left[Q_{m}(x)+\mu^{2}\right]^{s/2}}
\end{equation}
The absolute truncation error satisfies
\begin{equation}
    \begin{aligned}
        \epsilon_{R} &= \left|\mathcal{Z}_{n}(s;G,x,y;\mu) - \mathcal{Z}_{n}^{(R)}(s;G,x,y;\mu)\right| \leq {\sum_{\substack{m\in\mathbb{Z}^{n} \\ |m|>R}}}'\left[Q_{m}(x)+\mu^{2}\right]^{-s/2} \equiv \mathcal{T}_{R}
    \end{aligned}
\end{equation}
The smallest-eigenvalue bound and comparison with a radial integral give the asymptotic estimate
\begin{equation}\label{eq:SphericalCutoff_Bound}
    \mathcal{T}_{R} \leq \frac{2\pi^{n/2}}{\Gamma(\frac{n}{2})(s-n)}\lambda_{\min}(G)^{-s/2}R^{n-s}
\end{equation}
with $R\to \infty$. Thus the absolute tail is $\mathcal{O}(R^{n-s})$, while cancellation from the phase factors may make the actual truncation error smaller. The displayed leading term alone is not a rigorous upper bound at finite $R$. An explicit finite-$R$ estimate accounting for lattice discreteness and the fractional shift $x$ is derived in Appendix \ref{app:errorest}

For a prescribed absolute truncation tolerance $\epsilon$, the leading estimate suggests choosing
\begin{equation}
    R \gtrsim \left[ \frac{2\pi^{n/2}} {\Gamma(\frac{n}{2})(s-n)\epsilon} \lambda_{\min}(G)^{-s/2} \right]^{1/(s-n)}.
\end{equation}
A safety factor greater than unity may be applied to this estimated radius, but a certified truncation tolerance should be based on the finite-$R$ bound. A value such as $\epsilon=10^{-15}$ may be appropriate for some double-precision calculations, depending on the scale of the result. However, controlling truncation alone does not guarantee the accuracy of the computed sum, which also depends on rounding errors and cancellation.

The efficiency of direct summation depends on how the truncation region is adapted to the quadratic form. An alternative to the integer-coordinate sphere $|m|\leq R$ is
\begin{equation}
    Q_{m}(x) \leq R_{Q}^{2}
\end{equation}
where $R_{Q}>0$ is a cutoff radius measured in the metric induced by $G$ and therefore correspond to a spherical cutoff in the lattice space. In integer-coordinate space, however, the region is an ellipsoid centred at $-x$. Its principal directions are the eigenvectors of $G$ and its semiaxis lengths are $a_{i}=R_{Q}/\sqrt{\lambda_{i}(G)}$ for $i=1,\ldots,n$ the eigenvalues of $G$. The ratio of its largest and smallest semiaxes is $\sqrt{\kappa(G)}$, where
\begin{equation}
    \kappa(G) = \frac{\lambda_{\max}(G)}{\lambda_{\min}(G)}
\end{equation}
is the condition number. A large value of $\kappa(G)$ may indicate a substantial anisotropy in the chosen basis and make the spherical truncation in integer coordinates inefficient. The ellipsoid cutoff retains terms according to their magnitudes and can avoid including many small contributions along directions in which the quadratic form grows rapidly. The corresponding absolute tail satisfies
\begin{equation}\label{eq:EllipsoidalCutoff_Bound}
    \mathcal{T}_{R_{Q}} = {\sum_{\substack{m\in\mathbb{Z}^{n} \\ Q_{m}(x) > R_{Q}^{2}}}}\!\!\!' ~\left[Q_{m}(x)+\mu^{2}\right]^{-s/2} \sim \frac{2\pi^{n/2}}{\Gamma(\frac{n}{2})(s-n)\sqrt{\det{G}}}R_{Q}^{n-s}
\end{equation}
with $R_{Q}\to\infty$. 

The computational advantage of ellipsoidal truncation depends on the enumeration algorithm. Recursive enumeration can avoid many candidates that would otherwise be generated and rejected by filtering a bounding box. Lattice-basis reduction may further improve enumeration efficiency, while preserving the set of retained physical lattice points, provided the fractional and phase shifts are transformed consistently.

Numerical accuracy also depends on the accumulation algorithm. For positive terms, summation in increasing order of magnitude can reduce rounding errors, while compensated or pairwise summation provides alternatives that do not require global sorting.\cite{Higham1993accuracy} When magnitude ordering is used, it should follow the summand magnitudes $[Q_{m}(x)+\mu^{2}]^{-s/2}$, rather than the integer-coordinate norm $|m|$ alone. For nontrivial phase factors, cancellation may amplify relative errors and can require higher-precision arithmetic. Truncation and rounding errors must therefore be controlled separately.

The practical efficiency of direct summation depends on the number of terms required to achieve the prescribed accuracy. Symmetries compatible with $G$, $x$, and $y$ may further reduce the computational effort. Direct summation is particularly attractive when sufficiently large exponents allow a modest truncation region. When many terms are required, as can occur near the absolute-convergence threshold or in higher dimensions, the Terras or Crandall-Buchheit representations may provide more efficient evaluation. A quantitative crossover between the different methods would require systematic CPU-time benchmarks at identical numerical accuracy.

\section{Applications}\label{sec:Appl}
We begin by introducing the fundamental concepts and definitions of lattice theory, followed by a discussion of lattice sums for potentials used in condensed matter systems and their relation to the inhomogeneous Epstein zeta function. More details can be found in books by Conway and Sloane\cite{conway2013sphere}, Martinet\cite{martinet2013}
or Gr{\"a}tzer.\cite{gratzer2014}

\subsection{Lattice Theory}\label{sec:LT}

A lattice $\Lambda$ is a discrete additive subgroup of $\mathbb{R}^n$. A full-rank lattice is isomorphic to
$\mathbb{Z}^n$ and is generated by a set of linearly independent basis vectors $b_i\in\mathbb{R}^n$,
$i=1,\ldots,n$. We collect these vectors as rows of the generator matrix $B$ (common row-basis convention),\cite{Bremner2012,Cayron2022} so that $B^\top=(b_1,\ldots,b_n)$ and $\Lambda=\{B^\top i:i\in\mathbb Z^n\}$ with $\det B\ne0$. This convention is related to the column-basis matrix in Eq. \eqref{Epstein} by $A=B^{\top}$. In three dimensions, such a lattice is commonly called a Bravais lattice. The basis vectors define a primitive unit cell containing exactly one lattice point. A supercell consists of an integer number of primitive cells and can be reduced to a primitive cell without changing the underlying lattice.

The corresponding Gram matrix is the symmetric positive-definite matrix $G=BB^\top$, with elements $G_{ij}=b_i\cdot b_j$. It contains the lattice geometry up to an overall orthogonal transformation. The volume of the primitive unit cell is
$V=|\det B|=\sqrt{\det G}$. In applications to the Epstein zeta function, it is often convenient to use a dimensionless Gram matrix, since both the inhomogeneous and homogeneous Epstein zeta functions have the scaling property Eq. \eqref{eq:scaling}. Choosing a reference length $a$, for example $a=|b_1|$, we write $B=a\widehat B$ and $G=a^2\widehat G$. For the inverse-power lattice sum this gives $\mathcal Z_n(s;G,x,y,0)=a^{-s}\mathcal Z_n(s;\widehat G,x,y,0)$. We return to reduced units in the discussion of Madelung constants.

The dual lattice is defined as $\Lambda^{*}=\{w\in\mathbb{R}^{n}: w\cdot u\in\mathbb{Z}\,\text{for all }u\in\Lambda\}$.\cite{Brock2016international} With the row-vector convention, its generator matrix is $B^{*}=(B^{-1})^{\top}$, and its Gram matrix is $G^{*}=(B^{*})(B^{*})^{\top}=G^{-1}$. The reciprocal lattice in the convention frequently used in solid-state physics instead is $2\pi\Lambda^{*}$.\cite{Ashcroft1976solid} For example, the dual of the face-centred cubic (fcc) lattice is a body-centred cubic (bcc) lattice, and vice versa, up to the corresponding length scale. Direct and dual lattices enter the functional equation and meromorphic continuation of the homogeneous Epstein zeta function, as can be seen in Eq. \eqref{Epsteinanalytcont}.

Crystallographic conventions in three dimensions often place $b_1$ along the positive $x$-axis, $b_2$ in the $xy$-plane, and $b_3$ with a positive $z$-component, i.e. we have $A=B^\top$ from the original matrix definition in \eqref{Epstein}. Because the basis vectors form the rows of $B$, this produces a lower triangular generator matrix. More generally, an orthogonal transformation of Cartesian coordinates, $L=BO$ with $OO^\top=I$, leaves the Gram matrix unchanged, $LL^\top=G$. Thus, for a specified basis, its geometry is encoded in the $n(n+1)/2$ independent elements of $G$, rather than the $n^2$ entries of $B$. Conversely, the Cholesky decomposition $G=LL^\top$ gives the unique lower triangular generator $L$ with positive diagonal elements. Different unimodular choices of lattice basis generally lead to different Gram matrices for the same underlying lattice.

A multilattice $\mathcal L$, or $N$-lattice, is a union of $N$ distinct translates of an underlying Bravais lattice,
\begin{equation}\label{multilattice}
 \mathcal L=\bigcup_{k=1}^N\bigl(B^\top\mathbb Z^n+v_k\bigr)
\end{equation}
with $v_{k}-v_{\ell}\notin B^{\top}\mathbb{Z}^{n}$ for $k\neq \ell$. Here $v_k$ are basis-position vectors that can be chosen in the primitive and hence written in fractional coordinates $x_k\in[0,1)^n$ satisfying $v_k=B^\top x_k$. Unlike a Bravais lattice, a general multilattice need not itself be an additive subgroup. A familiar example is the hexagonal close-packed (hcp) structure, which has two basis sites in a primitive hexagonal cell. With basal primitive vectors separated by $120^\circ$, one common convention is $x_1=(0,0,0)^\top$ and $x_2=\tfrac{1}{6}(4,2,3)^\top$ where equivalent fractional coordinates arise from other basis conventions.

The connection to the Epstein zeta function follows by considering an inverse-power pair potential
\begin{equation}\label{potential1}
 \phi(r)=\epsilon r^{-s},
\end{equation}
where $\epsilon$ is the interaction strength and $s$ is a real inverse-power exponent, ensuring absolute convergence of the corresponding lattice sum by choosing $s>n$. With $N$ identical particles per unit cell, the pair-interaction energy per particle in the thermodynamic limit is
\begin{equation}\label{cohEnergy}
    E=\lim_{M\to\infty}\frac{1}{N|\Lambda_M|}  \sum_{1\le p<q\le N|\Lambda_M|}\phi(r_{pq})
\end{equation}
where $|\Lambda_M|=(2M+1)^{n}$ is the number of unit cells in the finite sample and $\Lambda_{M}=[-M,M]^{n}\cap\mathbb{Z}^{n}$. This expression is the pair-interaction contribution to the lattice energy. For $\epsilon>0$ the inverse-power potential is purely repulsive, so its energy should not automatically be identified with a binding energy. For a more general treatment of lattice sums, defined as discrete sums of functions evaluated over the points of a lattice $\Lambda$, we refer to the work of Borwein et al.\cite{borwein-2013}.

The position of a particle at basis site $k$ in the unit cell indexed by $i\in\mathbb Z^n$ is
\begin{equation}
 R_{i,k}=B^\top i+v_k=B^\top(i+x_k)
\end{equation}
The separation between particles at $(i_1,k_1)$ and $(i_2,k_2)$ is $r_{i_{1},i_{2},k_{1},k_{2}}=|B^{\top}(i_{1}-i_{2}+x_{k_{1}}-x_{k_{2}})|$, or, as a quadratic form,
\begin{equation}
Q_m(x_{k_1}-x_{k_2}) = \bigl|B^\top(m+x_{k_1}-x_{k_2})\bigr|^2 =(m+x_{k_1}-x_{k_2})^\top G(m+x_{k_1}-x_{k_2}),
\end{equation}
The translational invariance and absolute convergence at $s>n$ of the lattice sum yield
\begin{align}\label{eq:multilattice_energy}
E =\frac{\epsilon}{2N}\sum_{k_1,k_2=1}^N {\sum_{m\in\mathbb Z^n}}^{\prime}Q_m(x_{k_1}-x_{k_2})^{-s/2} 
=\frac{\epsilon}{2N}\sum_{k_1,k_2=1}^N
 \mathcal Z_n\bigl(s;G,x_{k_1}-x_{k_2},0\bigr).
\end{align}
The prime excludes $m=0$ when $k_1=k_2$, avoiding self-interactions. For $k_1\ne k_2$, all terms are included because the basis sites are distinct modulo lattice translations. Here the zeta function is just the homogeneous shifted Epstein zeta function in Eq. \eqref{Epstein2} for $y=0$.

Separating diagonal and off-diagonal basis-site contributions and using the symmetry $\mathcal Z_n(s;G,x,0)=\mathcal Z_n(s;G,-x,0)$ gives
\begin{equation}\label{Ecoh}
    \begin{aligned}
        E &=\frac{\epsilon}{2}\left[ {\sum_{m\in\mathbb Z^n}}^{\prime}(m^\top Gm)^{-s/2} +\frac{2}{N}\sum_{k_1<k_2}\sum_{m\in\mathbb Z^n}Q_m(x_{k_1}-x_{k_2})^{-s/2} \right] \\ 
        &=\frac{\epsilon}{2}\left[ \mathcal Z_n(s;G,0,0) +\frac{2}{N}\sum_{k_1<k_2} \mathcal Z_n\bigl(s;G,x_{k_1}-x_{k_2},0\bigr)\right]
    \end{aligned}
\end{equation}
The first term represents interactions within each translated Bravais sublattice, whereas the second accounts for interactions between distinct basis sites. For a one-point basis, only the first term remains. Choosing $x_1=0$ fixes the origin without loss of generality. We generalize this expression to Lennard-Jones potentials and mixed atomic systems in Section~\ref{Lennard-Jones}.

The Epstein zeta functions in Eq.~\eqref{Ecoh} may be evaluated using the rapidly convergent Bessel-function expansions obtained from the Terras decomposition or, alternatively, the approaches developed by Buchheit et al.~\cite{Buchheit2026a} and Crandall~\cite{crandall1998fast}. In addition to the common unshifted Bravais-lattice contribution, an $N$-lattice generally requires $N(N-1)/2$ distinct shifted Epstein zeta functions, although symmetry can reduce the number of distinct evaluations.

Certain charge patterns can also be encoded by a nonzero phase vector $y$. The alternating charge arrangement found in the rocksalt NaCl structure is such an example which can be represented on an underlying simple-cubic lattice, using $y=\tfrac{1}{2}(1,1,1)^{\top}$. The corresponding Madelung constants and the summation prescription required for the Coulomb case, which lies outside the region of absolute convergence, are discussed in Section \ref{MadelungConstants}.

\subsection{Lattice sums over radial potentials}\label{sec:RadialPotentials}
The Mellin transform in Eq. \eqref{eq:Gamma_MellinTransformation} can be seen as a special case of the Gaussian representation
\begin{equation}\label{eq:Potential_GaussianRep}
    f(r) = \int_{0}^{\infty} w(t)e^{-\pi t r^{2}}\mathrm{d}t
\end{equation}
where $r=\sqrt{Q_{m}(x)}$. The corresponding lattice sum is
\begin{equation}\label{eq:LatticeSum_Theta}
    \mathcal{S}_{n}[f;G,x,y] = {\sum_{m\in\mathbb{Z}^{n}}}'e^{2\pi\mathrm{i} m\cdot y}f(r) = \int_{0}^{\infty} w(t)\left[\Theta_{n}(t;G,x,y)-\delta_{x\in\mathbb{Z}^{n}}e^{-2\pi\mathrm{i} x\cdot y}\right]\mathrm{d}t
\end{equation}
whenever the sum and integral can be interchanged, with the full theta function, defined in Eq. \eqref{eq:theta}, being used here. For a potential that is finite at the origin, the subtraction can be taken outside the integral whenever
\begin{equation}\label{eq:Kernel_Condition}
    \int_{0}^{\infty}w(t)\mathrm{d}t = f(0) < \infty
\end{equation}
exists. For potentials with a singularity, the difference must be retained inside the integral unless an appropriate regularization is specified.

Setting $q=r^{2}$ and $u=\pi t$, Eq. \eqref{eq:Potential_GaussianRep} becomes an ordinary Laplace transform
\begin{equation}\label{eq:LaplaceTransform}
    g(q) = \int_{0}^{\infty}w(t)e^{-\pi tq}\mathrm{d}t = \int_{0}^{\infty} h(u)e^{-qu}\mathrm{d}u
\end{equation}
where $h(u)=w\left(\tfrac{u}{\pi}\right)/\pi$, so that $g=\mathcal{L}\{h\}$. Under standard inversion hypotheses, we can use the Bromwich formula
\begin{equation}
    h(u) = \frac{1}{2\pi\mathrm{i}}\int_{c-\mathrm{i}\infty}^{c+\mathrm{i}\infty}e^{zu}g(z)\mathrm{d}z
\end{equation}
For a general exponential-inverse-power potential $g_{s}(q;\kappa)=e^{-\kappa\sqrt{q}}q^{-s/2}$ with $\kappa>0$, we have (see Appendix \ref{app:LaplaceTransform})
\begin{equation}
    h_{s}(u;\kappa) = \sum_{j=0}^{\infty}\frac{(-\kappa)^{j}}{j!\Gamma\left(\tfrac{s-j}{2}\right)}u^{\tfrac{s-j}{2}-1}
\end{equation}
Separating the even and odd terms in the series, we can write $h_{s}(u;\kappa)$ in terms of confluent hypergeometric functions of the first kind as
\begin{equation}\label{eq:LT_expIP}
    h_{s}(u;\kappa) = \frac{u^{\tfrac{s}{2}-1}}{\Gamma\left(\tfrac{s}{2}\right)}{}_{1}F_{1}\left(1-\frac{s}{2};\frac{1}{2};-\frac{\kappa^{2}}{4u}\right) - \frac{\kappa u^{\tfrac{s-3}{2}}}{\Gamma\left(\tfrac{s-1}{2}\right)}{}_{1}F_{1}\left(\frac{3-s}{2};\frac{3}{2};-\frac{\kappa^{2}}{4u}\right)
\end{equation}
For some common special cases, this result can be written in particularly simple form. For the inverse-power potential $g_{s}(q;0)=q^{-s/2}$, we have
\begin{equation}\label{eq:IPKernel}
    h_{s}(u;0) = \frac{u^{\tfrac{s}{2}-1}}{\Gamma\left(\tfrac{s}{2}\right)}, \qquad w_{s}(t;0)=\frac{\pi^{\tfrac{s}{2}}}{\Gamma\left(\tfrac{s}{2}\right)}t^{\tfrac{s}{2}-1}
\end{equation}
thus recovering Eq. \eqref{eq:Gamma_MellinTransformation} for $r^{-s}$. For the exponential potential $g_{0}(q;\kappa)=e^{-\kappa\sqrt{q}}$, we obtain
\begin{equation}\label{eq:BuckinghamKernel}
    h_{0}(u;\kappa) = \frac{\kappa u^{-3/2}e^{-\kappa^{2}/4u}}{2\sqrt{\pi}}, \qquad w_{0}(t;\kappa) = \frac{\kappa t^{-3/2}}{2\pi}e^{-\kappa^{2}/(4\pi t)}
\end{equation}
and for the Yukawa potential,\cite{Yukawa1935}
\begin{equation}\label{eq:YukawaKernel}
    h_{1}(u;\kappa) = \frac{e^{-\kappa^{2}/(4u)}}{\sqrt{\pi u}},\qquad w_{1}(t;\kappa) = t^{-1/2}e^{-\kappa^{2}/(4\pi t)}
\end{equation}
in agreement with the Gaussian representations obtained by Grzybowski et al. and Mazars.\cite{Grzybowski2000ewald,Mazars2007yukawa}

These three common examples of potentials used in condensed matter physics allow a zeta function representation either in direct space or reciprocal space as shown below.

\paragraph{Inverse-power potential.} Direct substitution of the kernel \eqref{eq:IPKernel} in the theta-function representation of the lattice sum, Eq. \eqref{eq:LatticeSum_Theta}, leads to the homogeneous Epstein zeta function in the form of Eq. \eqref{Jacobi} where the identity initially holds for $\Re(s)>n$, but with meromorphic continuation given by either Terras or Crandall-Buchheit representations.

\paragraph{Exponential potential.} The exponential kernel \eqref{eq:BuckinghamKernel} satisfies
\begin{equation}
    \int_{0}^{\infty}w_{0}(t;\kappa)\mathrm{d}t = 1
\end{equation}
The integral in the theta-function representation of the lattice sum over the exponential potential can be solved by applying the Jacobi inversion formula \eqref{eq:JacobiInversion}, where termwise integration of the reciprocal theta series is justified by absolute convergence, such that
\begin{equation}\label{eq:ExponentialLatticeSum_Zeta}
    \begin{aligned}
        \mathcal{S}_{n}\left[e^{-\kappa r}; G,x,0\right] &= \frac{\kappa}{2\pi^{(n+3)/2}\,\sqrt{\det{G}}}\sum_{\ell\in\mathbb{Z}^{n}}e^{2\pi\mathrm{i}\ell\cdot x}\int_{0}^{\infty}t^{-(n+3)/2}e^{-\tfrac{\pi}{t}\left(Q_{\ell}^{*}(0)+\tfrac{\kappa^{2}}{4\pi^{2}}\right)}\mathrm{d}t - \delta_{x\in\mathbb{Z}^{n}} \\
        &= \frac{\kappa\Gamma\left(\tfrac{n+1}{2}\right)}{2\pi^{(n+3)/2}\,\sqrt{\det{G}}}\mathcal{Z}_{n}\left(n+1;G^{-1},0,x;\frac{\kappa}{2\pi}\right) - \delta_{x\in\mathbb{Z}^{n}}
    \end{aligned}
\end{equation}
This establishes the connection between the Morse potential\cite{Morse1929} and the inhomogeneous Epstein zeta function. More generally, extending the generalized Morse potentials discussed by Xantheas and Werhahn\cite{Xantheas2014} and Qadeer et al\cite{Qadeer2022}, we consider a finite linear combination of exponential functions with independent decay parameters,
\begin{equation}
    \phi_{\text{GM}}(r) = \sum_{j=1}^{J}c_{j}e^{-\kappa_{j}r}
\end{equation}
where $c_{j}\in\mathbb{R}$ and every $\kappa_{j}>0$. Due to linearity, the corresponding lattice sum in $n$ dimensions is
\begin{equation}
    \mathcal{S}_{n}\left[\phi_{\text{GM}};G,x,0\right] = \frac{\Gamma\left(\tfrac{n+1}{2}\right)}{2\pi^{(n+3)/2}\,\sqrt{\det{G}}}\sum_{j=1}^{J}c_{j}\kappa_{j}\mathcal{Z}_{n}\left(n+1;G^{-1},0,x,\frac{\kappa_{j}}{2\pi}\right) - \delta_{x\in\mathbb{Z}^{n}}\sum_{j=1}^{J}c_{j}
\end{equation}
Hence, lattice sums for generalized Morse potentials can be expressed exactly as finite linear combinations of inhomogeneous Epstein zeta functions evaluated on the reciprocal lattice. Note that the exponent in the zeta function is always in the region of absolute convergence $s=n+1>n$.

\paragraph{Yukawa potential.} This potential has a singularity at the origin, however, the kernel $w_{1}(t;\kappa)$ does not satisfy Eq. \eqref{eq:Kernel_Condition} and thus the self-interaction term cannot be taken outside the integral as a finite value $f(0)$, even though the self-interaction excluded lattice sum converges in the direct sum or integral representation.

To separate the two contributions, we introduce a common upper integration limit $T>0$ and take the limit only after subtraction
\begin{equation}
    \mathcal{S}_{n}\left[\frac{e^{-\kappa r}}{r};G,x,0\right] = \lim_{T\to\infty}\left[\int_{0}^{T}w_{1}(t;\kappa)\Theta_{n}(t;G,x,y)\mathrm{d}t - \delta_{x\in\mathbb{Z}^{n}}\int_{0}^{T}w_{1}(t;\kappa)\mathrm{d}t\right]
\end{equation}
This limit reproduces the convergent self-interaction excluded integral. The coincident contribution then satisfies
\begin{equation}\label{eq:YukawaLatticeSum_Zeta}
    \int_{0}^{T}w_{1}(t;\kappa)\mathrm{d}t= 2\sqrt{T}e^{-\kappa^{2}/(4\pi T)}-\kappa \operatorname{erfc}\left(\frac{\kappa}{2\sqrt{\pi T}}\right) \sim 2\sqrt{T} - \kappa + \mathcal{O}(T^{-1/2})
\end{equation}
Thus, removing only the divergent term $2\sqrt{T}$ leaves the finite part $-\kappa$. Therefore, the finite part of the theta-function representation of the Yukawa potential is just the difference $\mathcal{S}_{n}\left[\tfrac{e^{-\kappa r}}{r};G,x,0\right]-\kappa\delta_{x\in\mathbb{Z}^{n}}$. Now, after Poisson summation, the finite part of the theta-function integral identifies with the meromorphically continued inhomogeneous Epstein zeta function at $s=n-1$ in reciprocal space
\begin{equation}
    \mathcal{S}_{n}\left[\frac{e^{-\kappa r}}{r};G,x,0\right] = \frac{\Gamma\left(\tfrac{n+1}{2}\right)}{\pi^{(n-1)/2}\,\sqrt{\det{G}}} \mathcal{Z}_{n}\left(n-1;G^{-1},0,x;\frac{\kappa}{2\pi}\right) + \kappa\delta_{x\in\mathbb{Z}^{n}}
\end{equation}
For $x\notin\mathbb{Z}^{n}$, the Gaussian integral requires no finite-part subtraction.

\paragraph{Power-exponential potentials} A further class of potentials for which the lattice sums can be expressed as a finite linear combinations of inhomogeneous Epstein zeta functions is obtained by setting $s=-p$, with $p\in\mathbb{N}_{0}$. For these potentials, we make use of the identity
\begin{equation}
    \phi_{\text{PE}}(r) = r^{p}e^{-\kappa r} = (-1)^{p}\frac{\partial^{p}}{\partial\kappa^{p}}e^{-\kappa r}
\end{equation}
with $\kappa>0$. Owing to the exponential decay, the lattice sum and its derivatives with respect to $\kappa$ converge absolutely and locally uniformly for $\kappa>0$. Hence, differentiation and summation can be interchanged. For phase shift vectors $y=0$, we obtain
\begin{equation}
    \begin{aligned}
        \mathcal{S}_{n}[\phi_{\text{PE}};G,x,0] &= {\sum_{m\in\mathbb{Z}^{n}}}^{'}Q_{m}(x)^{p/2}e^{-\kappa\sqrt{Q_{m}(x)}} = (-1)^{p}\frac{\partial^{p}}{\partial\kappa^{p}}\mathcal{S}_{n}\left[e^{-\kappa r};G,x,0\right] \\
        &= \frac{(-1)^{p}\Gamma\left(\tfrac{n+1}{2}\right)}{2\pi^{(n+3)/2}\,\sqrt{\det{G}}}\frac{\partial^{p}}{\partial\kappa^{p}}\left[\kappa \mathcal{Z}\left(n+1;G^{-1},0,x;\frac{\kappa}{2\pi}\right)\right] - \delta_{p=0}\delta_{x\in\mathbb{Z}^{n}}
    \end{aligned}
\end{equation}
Here, the prime indicates that the term $m=-x$ is excluded whenever $x\in\mathbb{Z}^{n}$. The corresponding
self-interaction correction is $-\delta_{p=0}\delta_{x\in\mathbb{Z}^{n}}$ with the additional $\delta_{p=0}$ following from
\begin{equation}
\lim_{r\to0}r^pe^{-\kappa r} =
\begin{cases}
1,&p=0,\\
0,&p\geq1.
\end{cases}
\end{equation}
For $p\geq 1$, the potential vanishes at the origin, so including or excluding the self-interaction term does not affect the lattice sum. Differentiation under the sum is justified by local uniform absolute convergence for $\kappa>0$. The derivatives can be evaluated recursively using
\begin{equation}
    \frac{\partial}{\partial\kappa}\mathcal{Z}_{n}\left(s;G^{-1},0,x,\frac{\kappa}{2\pi}\right) = -\frac{s\kappa}{4\pi^{2}}\mathcal{Z}_{n}\left(s+2;G^{-1},0,x;\frac{\kappa}{2\pi}\right)
\end{equation}
This allows for a further generalization of the multi-exponential Morse potential to polynomial-exponential potentials of the form
\begin{equation}
    \phi_{\text{PolExp}}(r) = \sum_{j=1}^{J}\sum_{p=0}^{P_{j}}c_{jp}r^{p}e^{-\kappa_{j}r}
\end{equation}
with $c_{jp}\in\mathbb{R}$ and each $\kappa_{j}>0$, for which the corresponding lattice sums can likewise be expressed exactly as finite linear combinations of inhomogeneous Epstein zeta functions. Well known examples of such potentials are the Rydberg potential\cite{Rydberg1932}, Murrell–Sorbie potential\cite{Murrell1974} or the Hulburt–Hirschfelder potential.\cite{Hulburt1941}

For general exponentially screened inverse-power potentials of the form $r^{-s}e^{-\kappa r}$, the corresponding lattice sums cannot, in general, be expressed as finite linear combinations of $\mathcal{Z}_{n}(s;G,x,y;\mu)$. Instead, one obtains either a reciprocal-lattice sum involving confluent hypergeometric functions or an integral representation involving Epstein zeta functions. However, there is a whole class of lattice sums to be explored for which Epstein zeta function expressions exist. Some of them are part of ongoing projects and are listed in Appendix \ref{OtherPotentials}.

\subsection{Madelung Constants}\label{MadelungConstants}
The classical Coulomb interaction between a pair of point charges is given by
\begin{equation}\label{potential2}
\phi(r_{12})=\frac{e^2q_1q_2}{4\pi\epsilon_0}~r_{12}^{-1},
\end{equation}
which we recognise as a special case of Eq.~\eqref{potential1}, with $\epsilon=e^2q_1q_2/(4\pi\epsilon_0)$. Here, $r_{12}$ denotes the distance between the charges, $q_1$ and $q_2$ being the corresponding dimensionless ionic charge numbers at lattice basis positions 1 and 2 (with $q_1=+q$ and $q_2=-q$ for an ideal monovalent or multivalent ionic compound), while $e$ and $\epsilon_0$ denote the elementary charge and the vacuum permittivity, respectively.

The lattice energy $E_{\rm lat}$ of an ionic crystal of the form $\text{M}^{q+}\text{X}^{q-}$ can then be obtained by summing the pairwise Coulomb interactions over the entire crystal lattice. The resulting electrostatic contribution is conventionally expressed in terms of the Madelung constant,\cite{madelung1918} 
\begin{equation}\label{eq:Madelung_Alternating}
    M = {\sum_{i,j,k\in\mathbb{Z}}}'\frac{(-1)^{i+j+k}}{\sqrt{i^{2}+j^{2}+k^{2}}}
\end{equation}
with the origin $i=j=k=0$ omitted, which characterises the geometry and charge arrangement of the particular crystal structure in three dimensions. The Madelung constant plays an important role not only in traditional fields such as crystallography and solid-state physics,\cite{Glasser2012solid} but also in nuclear physics and astrophysics, particularly in describing the Coulomb energies of ionic crystals in dense plasmas and the interiors of white dwarfs.\cite{Potekhin2000,Baiko2001}

\begin{figure}[tb!]
\centering
(a) \includegraphics[width=.2\columnwidth]{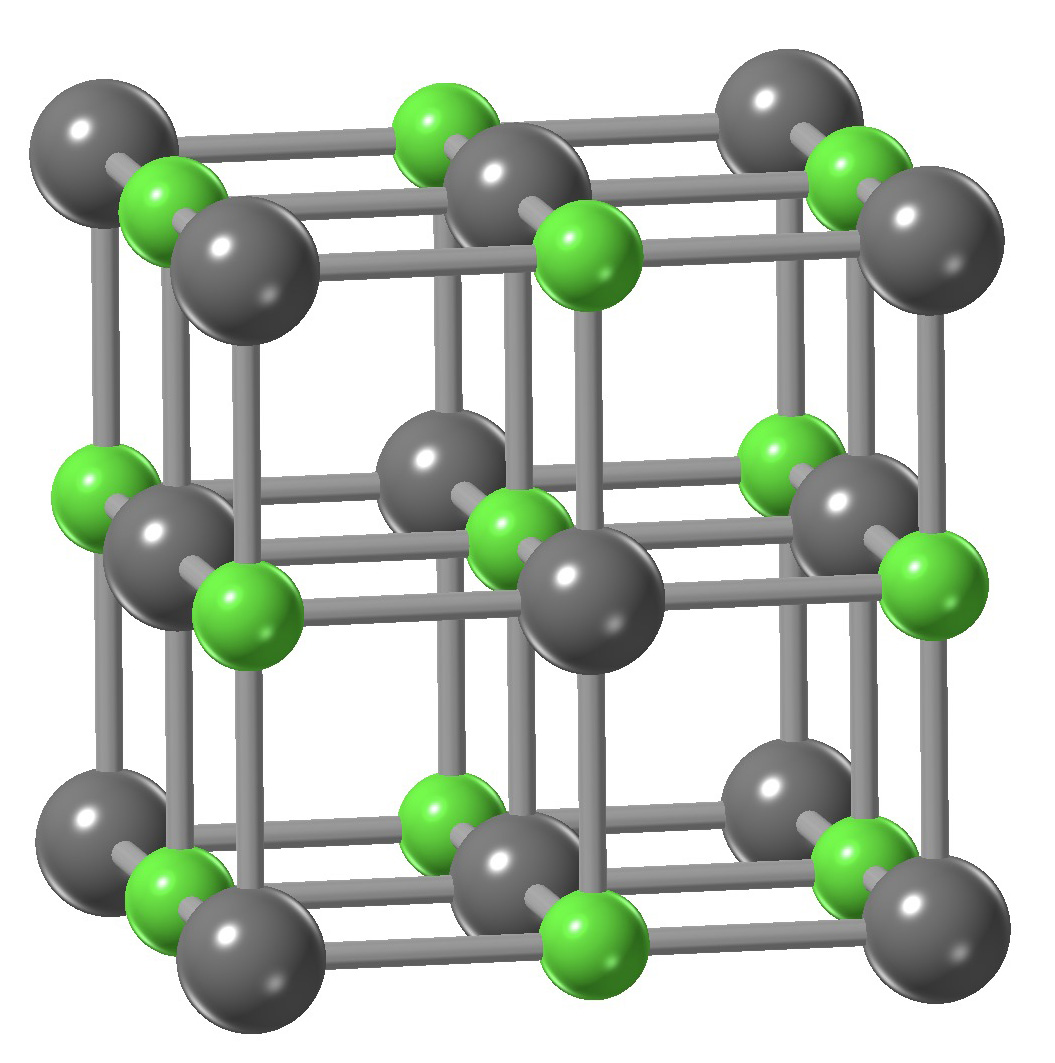}
(b) \includegraphics[width=.2\columnwidth]{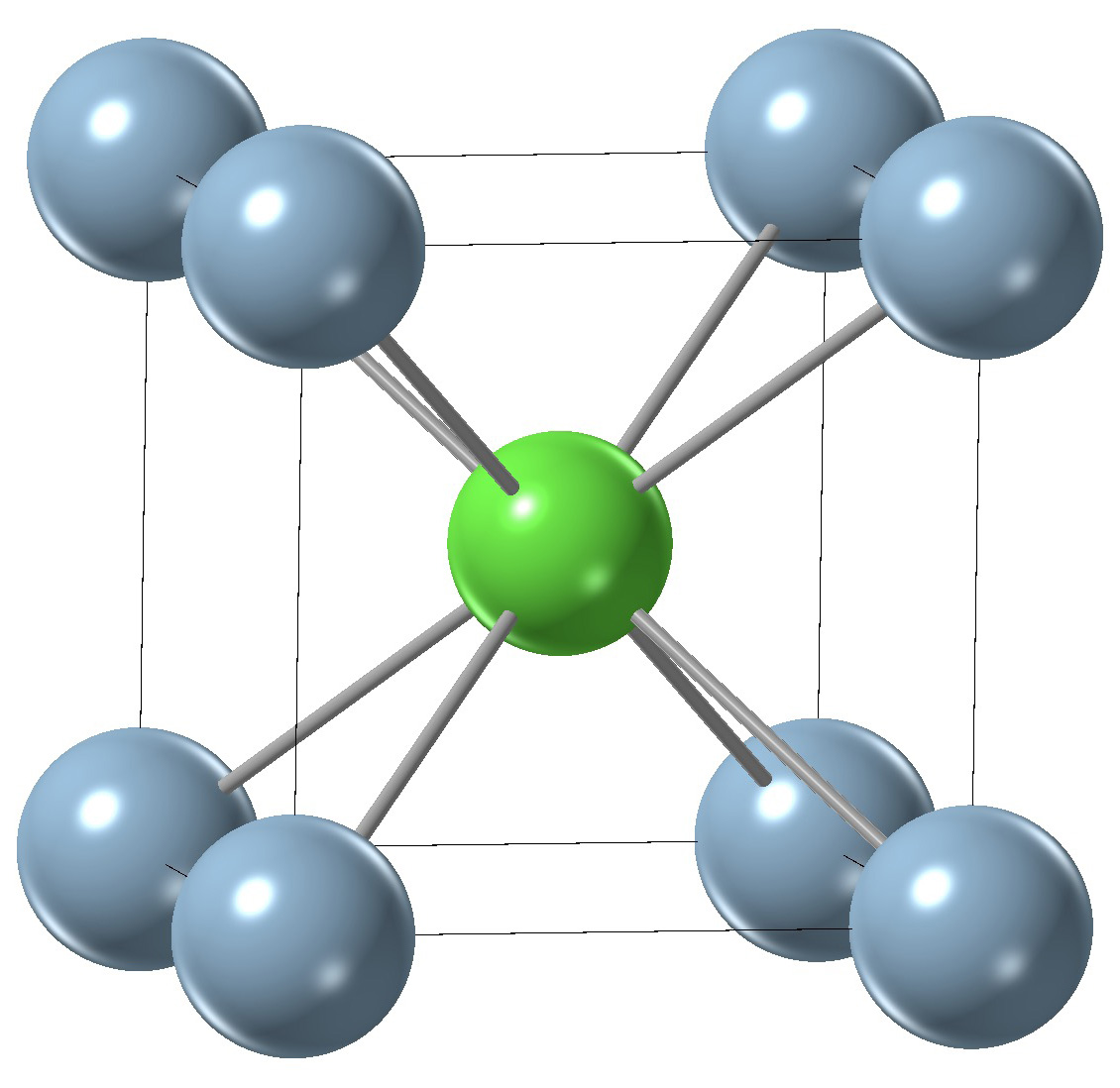}
(c) \includegraphics[width=.2\columnwidth]{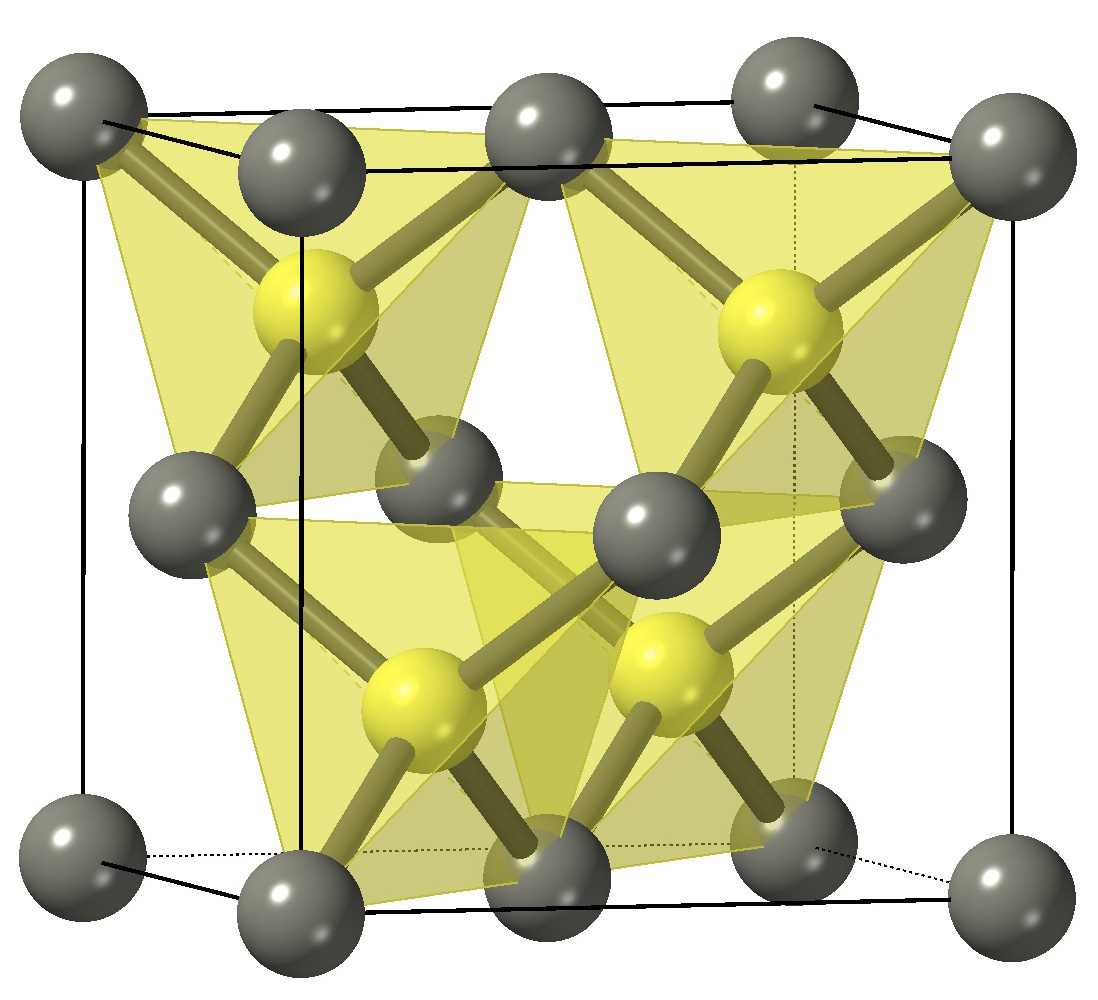}\\
(d) \includegraphics[width=.2\columnwidth]{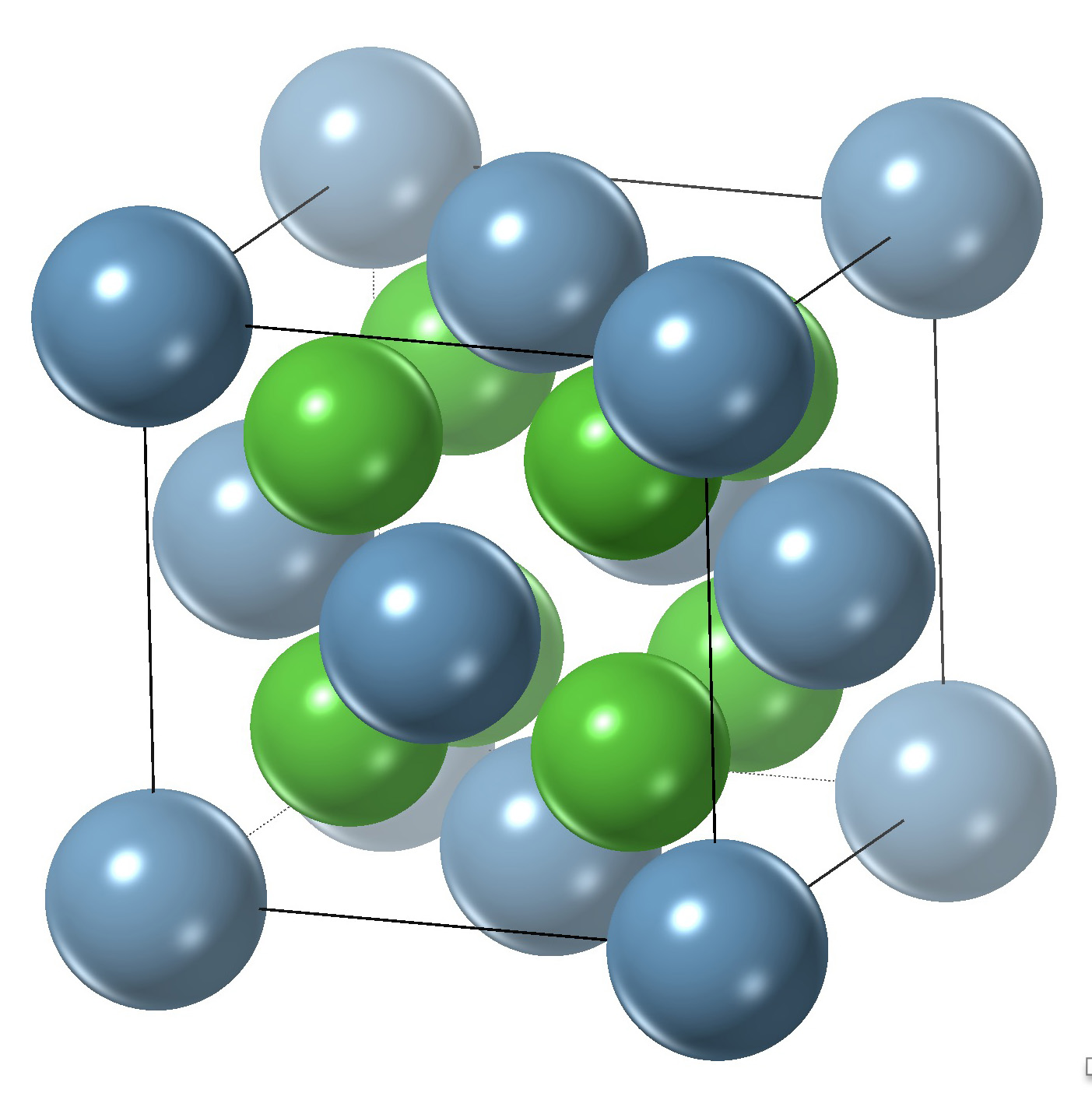}
(e) \includegraphics[width=.2\columnwidth]{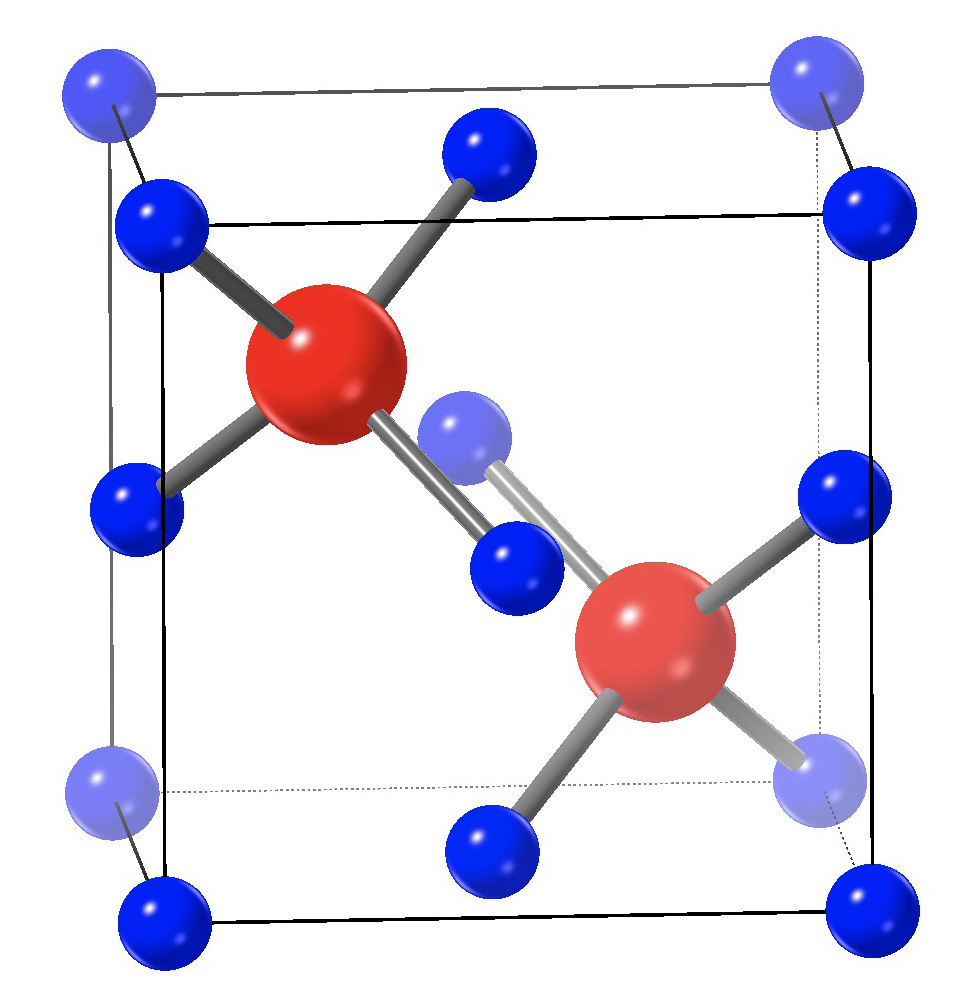}
(f) \includegraphics[width=.2\columnwidth]{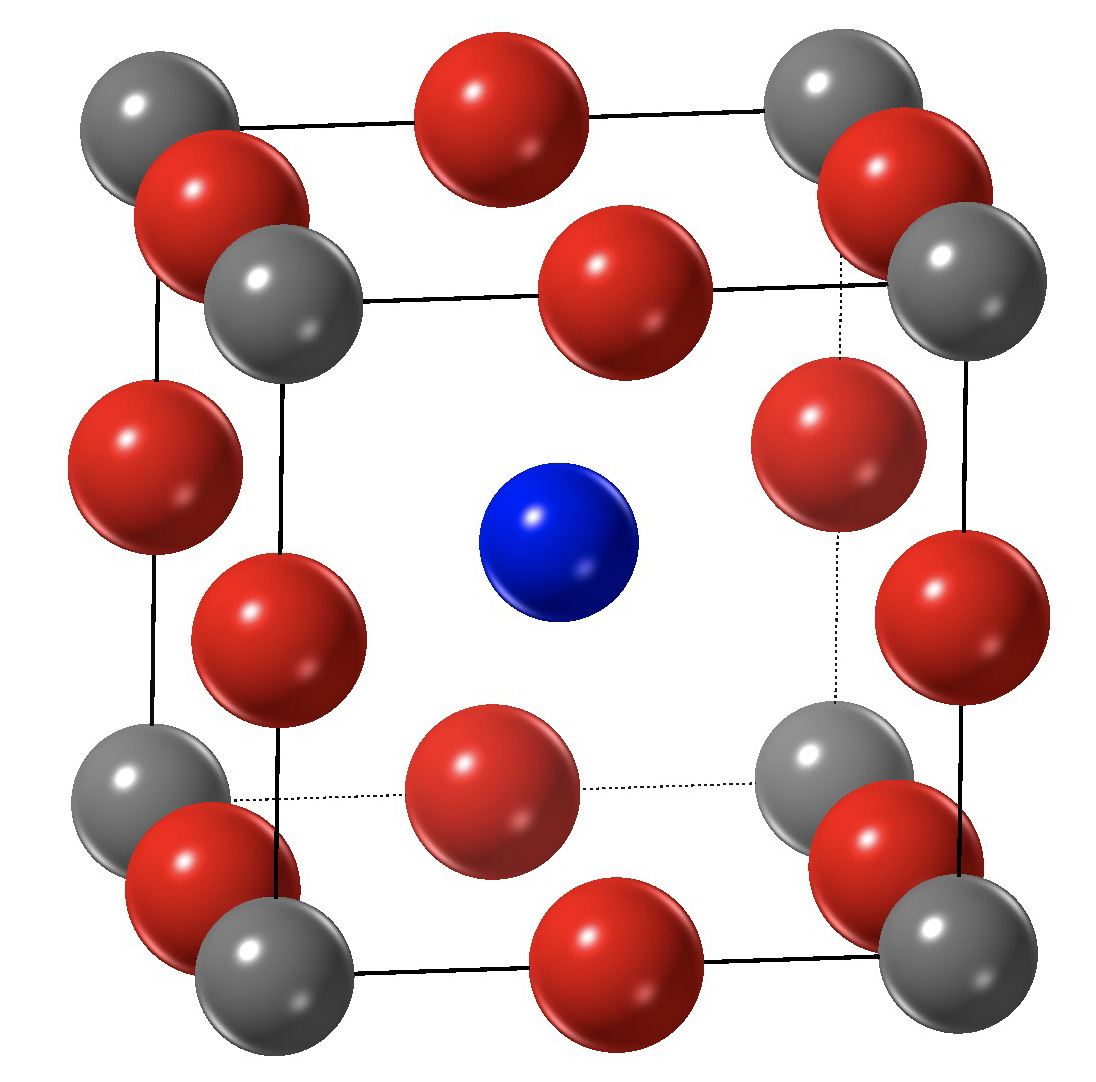}
\caption{(a) The rocksalt NaCl, (b) body centered cubic CsCl, (c) zincblende ZnS  crystal structures, (d) fluorite CaF$_2$, (e) cuprite Cu$_2$O, and (f) perovskite BaBiO$_3$.}
\label{fig:NaCl}
\end{figure}

The alternating lattice sum representation in Eq. \eqref{eq:Madelung_Alternating} can be written in terms of a phase-shifted Epstein zeta function\cite{Burrows2022}
\begin{equation}
    M = \mathcal{Z}_{3}(1;G,0,\tfrac{1}{2}\mathbf{1}_{3}) = {\sum_{m\in\mathbb{Z}^{3}}}'\frac{(-1)^{\mathbf{1}_{3}^{\top}m}}{\sqrt{Q_{m}(0)}}
\end{equation}
due to the identity $e^{\pi\mathrm{i} k}=(-1)^{k}$ for $k\in\mathbb{Z}$. This is the case of simple binary ionic crystals such as NaCl as shown in Figure \ref{fig:NaCl}. For more complicated ionic lattices, however, we need to use a multi-lattice approach accounting for the different charges of the ionic species. For a primitive cell containing $N$ ions with dimensionless charges $q_{i}$, we define the charge-weighted Madelung constant as
\begin{equation}\label{eq:MadelungConstant}
    \mathcal{M} = \frac{R_{0}}{aN}\left[\sum_{i=1}^{N}q_{i}^{2}\mathcal{Z}_{3}(1;G,0,0) + 2\sum_{i<j}^{N}q_{i}q_{j}\mathcal{Z}_{3}(1;G,x_{j}-x_{i},0)\right]
\end{equation}
where $q_{i}$ is the signed ionic charge number, $a$ is a reference length to make the $G$-matrix dimensionless, and $R_{0}$ is the shortest cation-anion distance. For an electrostatically bound structure obeying charge neutrality, $\mathcal{M}<0$. Each term in Eq. \eqref{eq:MadelungConstant} can be interpreted as on-site constants associated with the ionic pairs, similar to the definitions given by Glasser\cite{Glasser2012solid} and Maskaly et al\cite{Maskaly2006ionic}. Note that the ionic charges are included here since the usual definition of the Madelung constant as only the geometric factor cannot simply accommodate ions of different charge, hence Equation \eqref{eq:MadelungConstant} is a generalized expression. Because of this, the values obtained here for ions with charge different from $\pm 1$ can be related by a scaling factor to the values reported in the literature, as shown below.

For $1:1$ ionic crystals with charges $\pm q$ and including a correction for the short-range repulsive interactions between neighbouring ions of the form $\lambda/r^{n_{B}}$, $\lambda>0$, described by a Mie-type inverse-power potential,\cite{Mie-1903} the Born-Land\'e expression for the molar lattice energy\cite{BornLande1918,BornLande1918a} is
\begin{equation}\label{Born-Lande}
    E_{\text{lat}} = \frac{N_{A}e^{2}\mathcal{M}}{(4\pi\epsilon_{0})R_{0}}\left(1-\frac{1}{n_{B}}\right)
\end{equation}
whose negative sign for attractive ionic lattices comes from $\mathcal{M}<0$ as mentioned before. Here $N_{A}$ is the Avogadro constant and $n_{B}$ is the exponent characterising the short-range repulsion, that typically takes values between $5$ and $12$. Values of $Z^2M$ and $1/n_B$ have been tabulated for a wide range of ionic crystals \cite{quane1970,Zucker-1975,Zucker-1976c}. Care must be taken when comparing Madelung constants from different sources, since alternative definitions of the lattice sum can differ by a factor of two owing to the treatment of pair counting. For neutral $1:1$ crystals, $\mathcal{M}$ coincides with the conventional positive Madelung constant $M$. For other stoichiometries, its normalization differs from some tabulated conventions. 

This charge-weighted representation of the Madelung constant is useful to show that the pole at $s=3$ has residue
\begin{equation}
    \Res_{s=3}\mathcal{M} = \frac{4\pi}{\sqrt{\det{G}}}\sum_{i,j}q_{i}q_{j}
\end{equation}
Therefore, it can be removed only if the sum over the charges is equal to zero, that is, the crystal is electrically neutral. Note that $\mathcal{Z}_{3}(1;G,x,0)$ in the charge-weighted Madelung constant is still in the region left to its pole ($s=1<3$), and therefore analytical continuation is required.

Concerning permutation symmetry for the Epstein zeta function in dimension three and phase vector $y=0$, useful for the following examples, a permutation represented by a permutation matrix $P$ is a symmetry if $P^\top GP=G$, with the shift transformed consistently, $x\mapsto P^\top x$. For the cubic Gram matrix $G=I_3$, all coordinate permutations are symmetries. For other cells, the full matrix condition must be checked rather than only comparing diagonal entries.

The definition of the Madelung constant used here can be illustrated for describing the NaCl lattice as an fcc lattice in the sodium ions with chloride ions embedded at specific positions as can be seen in Figure \ref{fig:NaCl}a. The generator and Gram matrices, as well as the fractional coordinates of the ions are
\begin{equation}
    B_{\text{fcc}} = \frac{1}{2}\begin{pmatrix} 1 & 1 & 0 \\ 0 & 1 & 1 \\ 1 & 0 & 1 \end{pmatrix};\quad 
    G_{\text{fcc}} = \frac{1}{4}\begin{pmatrix} 2 & 1 & 1 \\ 1 & 2 & 1 \\ 1 & 1 & 2 \end{pmatrix}; \quad x_{\text{Na}} = \begin{pmatrix} 0 \\ 0 \\ 0 \end{pmatrix}; \quad x_{\text{Cl}} = \frac{1}{2}\begin{pmatrix} 1 \\ 1 \\ 1 \end{pmatrix} 
\end{equation}
The nearest cation--anion distance is $R_0=a/2$ and $N=2$. For this matrix, $\det G_{\rm fcc}=1/16$ and $\sqrt{\det G_{\rm fcc}}=1/4$. The Madelung constant from Equation \eqref{eq:MadelungConstant} is
\begin{equation}
    \mathcal{M}_{\text{NaCl}} = \frac{1}{2}\left[\mathcal{Z}_{3}(1;G_{\text{fcc}},0,0) - \mathcal{Z}_{3}(1;G_{\text{fcc}},x_{\text{Cl}}-x_{\text{Na}},0)\right] = -1.7475645946331848
\end{equation}
The lattice energy of NaCl is $787.3$ kJ /mol. From the Madelung constant we get $-862.5$ kJ/mol using $R_0=2.814 \text{\AA}$. Using the conventional per-formula-unit Born--Land\'e normalization, this corresponds to $n_B\simeq 11.47$ in \eqref{Born-Lande}, which is close to the repulsive exponent $12$ of the standard Lennard--Jones potential. This fitted exponent is illustrative: the Born--Land\'e model and experimental lattice energy include different physical approximations.

For zincblende (ZnS), we can use the same $G_{\text{fcc}}$, but the ions with fractional coordinates
\begin{equation}
    x_{\text{S}} = \begin{pmatrix} 0 \\ 0 \\ 0 \end{pmatrix}; \qquad x_{\text{Zn}} = \frac{1}{4}\begin{pmatrix} 1 \\ 1 \\ 1 \end{pmatrix}
\end{equation}
with $R_{0}=\sqrt{3}a/4$ and $N=2$, such that
\begin{equation}
    \mathcal{M}_{\text{ZnS}} = \sqrt{3}\Big[\mathcal{Z}_{3}(1;G_{\text{fcc}},0,0) - \mathcal{Z}_{3}(1;G_{\text{fcc}},x_{\text{Zn}}-x_{\text{S}},0)\Big] = -6.552220213555147
\end{equation}
This value can be related to the one usually reported after division by $4$, due to the ionic charges, then $|\mathcal{M}_{\text{ZnS}}|/4=1.6380550533887868$. The CsCl structure, on the other hand, is a simple-cubic lattice with a two-atom basis, so $G=I_{3}$ (the identity matrix in three dimensions), $x_{\text{Cs}}^{\top}=(0,0,0)$, $x_{\text{Cl}}^{\top}=\tfrac{1}{2}(1,1,1)$, and $R_{0}=\sqrt{3}a/2$. Then
\begin{equation}
    \mathcal{M}_{\text{CsCl}} = \frac{\sqrt{3}}{2}\Big[\mathcal{Z}_{3}(1;I_{3},0,0) - \mathcal{Z}_{3}(1;I_{3},x_{\text{Cl}}-x_{\text{Cs}},0)\Big] = -1.7626747730709917
\end{equation}
Other cases of a binary crystal include structures for MX$_{2}$ or M$_{2}$X. For example, CaF$_2$ has $G_{\text{fcc}}$ with a three-atom basis $x_{\text{Ca}}^{\top}=(0,0,0)$, $x_{\text{F}^{(1)}}^{\top}=\tfrac{1}{4}(1,1,1)$, and $x_{\text{F}^{(2)}}^{\top}=\tfrac{1}{4}(-1,-1,-1)$. The shortest cation-ion distance is $R_{0}=\sqrt{3}a/4$. Then,
\begin{equation}
    \mathcal{M}_{\text{CaF}_{2}} = \frac{\sqrt{3}}{12}\Big[6Z_{0} - 8Z_{\text{FCa}} + 2Z_{\text{FF}}\Big]= -3.3591899198990363
\end{equation}
where $Z_{0}=\mathcal{Z}_{3}(1;G_{\text{fcc}},0,0)$, $Z_{\text{FCa}}=\mathcal{Z}_{3}(1;G_{\text{fcc}},x_{\text{F}}-x_{\text{Ca}},0)$, and $Z_{\text{FF}}=\mathcal{Z}_{3}(1;G_{\text{fcc}},x_{\text{F}^{(2)}}-x_{\text{F}^{(1)}},0)$. The value obtained here, when multiplied by $-3/2$ gives the usually reported $5.0387848798$.\cite{Glasser2012solid} The other case can be shown for Cu$_2$O, in which $G=I_{3}$ with\cite{Cu2O_structure}
\begin{equation}
    \begin{aligned}
        &x_{\text{O}^{(1)}} = \begin{pmatrix} 0 \\ 0 \\ 0 \end{pmatrix} ;\quad
        x_{\text{O}^{(2)}} = \frac{1}{2}\begin{pmatrix} 1 \\ 1 \\ 1 \end{pmatrix} ;\quad
        x_{\text{Cu}^{(1)}} = \frac{1}{4}\begin{pmatrix} 1 \\ 1 \\ 1 \end{pmatrix} \\
        &x_{\text{Cu}^{(2)}} = \frac{1}{4}\begin{pmatrix} 1 \\ 3 \\ 3 \end{pmatrix} ;\quad
        x_{\text{Cu}^{(3)}} = \frac{1}{4}\begin{pmatrix} 3 \\ 1 \\ 3 \end{pmatrix} ;\quad
        x_{\text{Cu}^{(4)}} = \frac{1}{4}\begin{pmatrix} 3 \\ 3 \\ 1 \end{pmatrix} 
    \end{aligned}
\end{equation}
and $R_{0}=\sqrt{3}a/4$. The Madelung constant is
    \begin{align}
        \mathcal{M}_{\text{Cu}_{2}\text{O}} &= \frac{\sqrt{3}}{24} \Bigg[12Z_{0} + 2\Big(4Z_{\text{O}^{(1)}\text{O}^{(2)}} -2Z_{\text{O}^{(1)}\text{Cu}^{(1)}}-2Z_{\text{O}^{(1)}\text{Cu}^{(2)}}-2Z_{\text{O}^{(1)}\text{Cu}^{(3)}}\\ 
        \nonumber
        &\quad -2Z_{\text{O}^{(1)}\text{Cu}^{(4)}}-2Z_{\text{O}^{(2)}\text{Cu}^{(1)}} -2Z_{\text{O}^{(2)}\text{Cu}^{(2)}}-2Z_{\text{O}^{(2)}\text{Cu}^{(3)}}-2Z_{\text{O}^{(2)}\text{Cu}^{(4)}}\\
         \nonumber
        &\quad  + Z_{\text{Cu}^{(1)}\text{Cu}^{(2)}} + Z_{\text{Cu}^{(1)}\text{Cu}^{(3)}} + Z_{\text{Cu}^{(1)}\text{Cu}^{(4)}} + Z_{\text{Cu}^{(2)}\text{Cu}^{(3)}} 
        + Z_{\text{Cu}^{(2)}\text{Cu}^{(4)}} + Z_{\text{Cu}^{(3)}\text{Cu}^{(4)}} \Big)\Bigg] \\
         \nonumber
        &= \frac{\sqrt{3}}{24}\Big[ 12Z_{0} + 8Z_{\text{O}^{(1)}\text{O}^{(2)}} - 32Z_{\text{O}^{(1)}\text{Cu}^{(1)}} + 12Z_{\text{Cu}^{(1)}\text{Cu}^{(2)}}\Big] \\
        \nonumber \\
         \nonumber
        &= -2.9616501398926314
    \end{align}
After scaling this value by $-3/2$, we obtain the reported $4.4424752098$.\cite{Glasser2012solid}

As a final example of a more complex ionic crystal we can consider BaBiO$_3$. The unit cell is cubic with one Bi ion at each corner, the Ba ion at the body-center position and the oxygen ions in the edges between the bismuth ions.\cite{BaBiO3_structure} This material is a special case of charge disproportionation, where the bismuth ion alternate sites between charges $+3$ and $+5$, however, here, for illustrating purposes, we keep the bismuth formal ionic charge as $+4$.\cite{Cox1976crystal,Sarkar2021mystery,Sarkar2024competing} The Gram matrix is $G=I_{3}$ and the fractional coordinates for each ion are
\begin{equation}
    \begin{aligned}
        &x_{\text{Bi}} = \begin{pmatrix} 0 \\ 0 \\ 0 \end{pmatrix} ;\quad 
        x_{\text{Ba}} = \frac{1}{2}\begin{pmatrix} 1 \\ 1 \\ 1 \end{pmatrix} \\
        &x_{\text{O}^{(1)}} = \frac{1}{2}\begin{pmatrix} 0 \\ 1 \\ 0 \end{pmatrix} ;\quad x_{\text{O}^{(2)}} = \frac{1}{2}\begin{pmatrix} 0 \\ 0 \\ 1 \end{pmatrix} ; \quad
        x_{\text{O}^{(3)}} = \frac{1}{2}\begin{pmatrix} 1 \\ 0 \\ 0 \end{pmatrix}
    \end{aligned}
\end{equation}
with $R_{0}=a/2$ and $N=5$. The Madelung constant for this crystal is
\begin{equation}
    \begin{aligned}
        \mathcal{M}_{\text{BaBiO}_{3}} &= \frac{1}{10} \Bigg|(4+16+12)Z_{0} + 2\Bigg(8Z_\text{BaBi} - 4Z_{\text{BaO}^{(1)}} - 4Z_{\text{BaO}^{(2)}} - 4Z_{\text{BaO}^{(3)}} \\ 
        &\quad -8Z_{\text{BiO}^{(1)}} - 8Z_{\text{BiO}^{(2)}} - 8Z_{\text{BiO}^{(3)}} + 4Z_{\text{O}^{(1)}\text{O}^{(2)}} + 4Z_{\text{O}^{(1)}\text{O}^{(3)}} + 4Z_{\text{O}^{(2)}\text{O}^{(3)}} \Bigg)\Bigg| \\
        &= \frac{1}{10}\Bigg| 32Z_{0} + 16Z_\text{BaBi} - 48Z_{\text{BiO}^{(1)}}\Bigg| \\
        &= 9.90197442267176
    \end{aligned}
\end{equation}
After scaling this value by $-5/2$, we obtain the value $24.7549360566794$, in agreement with Glasser.\cite{Glasser2012solid}

As an example of a screened Coulomb interaction, we consider the Yukawa potential
\begin{equation}\label{eq:YukawaInteraction}
\phi_{\kappa}(r) =\frac{e^2q_iq_j}{4\pi\epsilon_0} \frac{e^{-\kappa r}}{r}
\end{equation}
where $\kappa>0$ is the inverse screening length. The screened Madelung constant can be defined similar to the Coulomb case, however, it needs to be written in terms of inhomogeneous Epstein zeta functions due to the screening term and the self-interaction contribution needs to be treated as specified in Section \ref{sec:RadialPotentials}. Hence,
\begin{equation}
    \begin{aligned}
        \mathcal{M}_{\kappa} &= \frac{R_{0}}{aN\pi\sqrt{\det{G}}}\left[\sum_{i=1}^{N}q_{i}^{2}\mathcal{Z}_{3}\left(2;G^{-1},0,0;\frac{a\kappa}{2\pi}\right)\right. \\
        &\quad \left. + 2\sum_{i<j}^{N}q_{i}q_{j}\mathcal{Z}_{3}\left(2;G^{-1},0,x_{j}-x_{i};\frac{a\kappa}{2\pi}\right)\right] + \frac{\kappa R_{0}}{N}\sum_{i=1}^{N}q_{i}^{2}
    \end{aligned}
\end{equation}
Note that the exponent $s=2$ is still at the left of the pole at $s=3$, therefore this is a meromorphic identity. In particular, for NaCl with ions interacting through a Yukawa potential with $a=1$ and Gram matrix and vectors given above, we have
\begin{equation}
    \mathcal{M}_{\kappa,\text{NaCl}} = \frac{2}{\pi}\left[\mathcal{Z}_{3}\left(2;G_{\text{fcc}}^{-1},0,0;\frac{a\kappa}{2\pi}\right) - \mathcal{Z}_{3}\left(2;G_{\text{fcc}}^{-1},0,x_{\text{Cl}}-x_{\text{Na}};\frac{a\kappa}{2\pi}\right)\right] + \frac{a\kappa}{2}
\end{equation}
For dimensionless screening parameter $a\kappa=1,2$ and $4$, the corresponding values are $-1.2951045602037587$, $-0.9346831277686221$, and $-0.45246253714840057$, respectively. For a neutral cell, the Coulomb case is recovered as $\kappa\to 0$.

The Madelung constant in its alternating representation can be further generalized to higher dimensions, however the exponent of the quadratic form needs to be adjusted to the different dimensionality of the Coulomb interaction in $n$-dimensions. Then, for alternating charges, the $n$-dimensional Madelung constant, $M(s)$ is\cite{Burrows2022}
\begin{equation}
    M(s) = \mathcal{Z}_{n}(s;G,0,\tfrac{1}{2}\mathbf{1}) = {\sum_{m\in\mathbb{Z}^{n}}}'\frac{(-1)^{\mathbf{1}_{n}^{\top}m}}{Q_{m}(0)^{s/2}}
\end{equation}
where $\mathbf{1}_{n}=(1,\dots,1)^{\top}$. The series is absolutely convergent for $\Re(s)>n$. Outside this domain, its value must be specified through an appropriate summation prescription or meromorphic continuation; one cannot assume ordinary convergence for every $s\le n$. In particular, rearrangement of a conditionally convergent Coulomb series can alter its value. This problem is usually solved by methods of analytical continuation, Ewald summations\cite{Ewald1921} or direct summations by applying additional boundary conditions such as a neutralising uniform background charge.\cite{Wolf1999,Pickard2018} For a general discussion see Crandall and DeLord.\cite{Crandall_1987} and Tan et al.\cite{tan2026} For $G=I_{n}$, analytical formulae are available for dimension $n=1, 2, 4, 6$ and $8$\cite{Zucker-1974}. For all other dimensions including dimension 3 one has to rely on fast convergent infinite series\cite{Crandall1999,borwein-2013}. A recursion formula for the Madelung constant in terms of the dimension $n$ involving fast converging Bessel function expressions has been published by our group very recently.\cite{Burrows2022}

\subsection{Inverse-power potential expansions and the Lennard--Jones potential}\label{Lennard-Jones}
One of the most widely used applications of lattice sums is the treatment of Lennard-Jones (LJ) and, more generally, Mie-Gr\"uneisen potential,\cite{Mie-1903,Gruneisen1912,Jones-1925,Wales2024}
\begin{equation}\label{eq:VLJ}
\phi_{\mathrm{LJ}}(r)=\frac{\epsilon nm}{n-m} \left[\frac{1}{n}\left(\frac{r_e}{r}\right)^n -\frac{1}{m}\left(\frac{r_e}{r}\right)^m\right],
 \qquad n>m>0,
\end{equation}
where $\epsilon>0$ is the well depth and $r_e$ the pair-equilibrium separation, so that $\phi_{\mathrm{LJ}}(r_e)=-\epsilon$. In the equation above, $n$ and $m$ denote the exponents and not the spatial dimensions. In three dimensions, the attractive lattice sum converges absolutely when $m>3$.\cite{Schwerdtfeger-2006} The zero-crossing distance is $\sigma=r_e(m/n)^{1/(n-m)}$. For fixed $m$ and $n\to\infty$, with $r_e$ fixed, the potential approaches the Sutherland form: an impenetrable core at $r<r_e$ and an attractive inverse-power tail $-\epsilon(r_e/r)^m$ for $r>r_e$.\cite{Sutherland1893viscosity} A hard-sphere limit can be obtained when both exponents tend to infinity under a suitable scaling that keeps the zero-crossing distance finite. Reduced units may be chosen using $\epsilon$ and either $r_e$ or $\sigma$ as reference scales for energy and distance.

A more flexible representation is provided by an extended Lennard-Jones (ELJ) inverse-power expansion,\cite{Schwerdtfeger-2006}
\begin{equation}\label{eq:ExtVLJ}
\phi_{\mathrm{ELJ}}(r)=\sum_{p=1}^{p_{\max}} C_p
\left(\frac{r_e}{r}\right)^{s_p}.
\end{equation}
If $r_e$ and $\epsilon$ denote the equilibrium separation and well depth, respectively, the coefficients satisfy
\begin{equation}
\sum_{p=1}^{p_{\max}}C_p=-\epsilon,
\qquad \sum_{p=1}^{p_{\max}}s_pC_p=0,
\end{equation}
together with the stability condition $\sum_p s_p(s_p+1)C_p>0$ for a nondegenerate local minimum. For absolute convergence of each individual lattice sum in three dimensions, $s_p>3$ is sufficient. For neutral atoms, the leading asymptotic dispersion attraction is ordinarily proportional to $-r^{-6}$,\cite{London-1930} although higher powers and additional short-range terms may be required.\cite{Jones-1931}

Let $G$ denote the dimensionless Gram matrix and $a$ a fixed reference length, so that physical distances are $r=a\sqrt{Q_m(x)}$. For a crystal with $N$ identical atoms per unit cell and fractional coordinates $x_k$, the static interaction energy per atom can be written in terms of the homogeneous shifted Epstein zeta functions as
\begin{align}\label{Ecoh2a}
E_{\mathrm{coh}}={}&\frac12\sum_{p=1}^{p_{\max}}C_p \left(\frac{r_e}{a}\right)^{s_p}
\left[\mathcal Z_n(s_p;G,0,0) +\frac2N\sum_{k_1<k_2}^{N} \mathcal Z_n(s_p;G,x_{k_1}-x_{k_2},0)\right].
\end{align}
Alternatively, the factors $(r_e/a)^{s_{p}}$ can be absorbed into the coefficients if the lattice units are chosen accordingly.

For a mixed atomic system, pair-dependent coefficients and exponents yield
\begin{align}\label{Ecohmixed}
E_{\mathrm{coh}}={}&\frac{1}{2N}\sum_{p=1}^{p_{\max}} \Bigg[\sum_{k=1}^{N}C_{p,kk} \left(\frac{r_{e,kk}}{a}\right)^{s_{p,kk}}
\mathcal Z_n(s_{p,kk};G,0,0)
\nonumber\\
&\hspace{1.3cm}+2\sum_{k_1<k_2}^{N}C_{p,k_1k_2} \left(\frac{r_{e,k_{1}k_{2}}}{a}\right)^{s_{p,k_1k_2}}
\mathcal Z_n(s_{p,k_1k_2};G,x_{k_1}-x_{k_2},0) \Bigg]
\end{align}
The coefficients $C_{p,k_{1}k_{2}}$, exponents $s_{p,k_{1}k_{2}}$ and equilibrium separations $r_{e,k_{1}k_{2}}$ depend on the interacting species. The fixed length $a$ defines the units of the dimensionless Gram matrix, so that $r_{e,k_{1}k_{2}}/a$ expresses each pair equilibrium separation in those units. The formula assumes a common number of expansion terms, with unused coefficients set to zero where necessary.

At fixed cell shape and fractional coordinates, an inverse-power contribution with exponent $s_{p}$ scales as $V^{-s_{p}/n}$, where $V=a^{n}\sqrt{\det{G}}$. This homogeneity under scaling facilitates the calculation of volume derivatives needed, for example, to obtain the static pressure and bulk modulus. More general strain derivatives yield the elastic constants as well. Approximate Einstein frequencies and anharmonic corrections can likewise be derived from local-atomic displacement derivatives of the interaction energy.\cite{Smits2021}

An important advantage of absolutely convergent inverse-power lattice sums is that no arbitrary real-space cutoffs are required. Rapidly convergent analytic representations, including Crandall- and Terras-type representations, permit accurate numerical evaluation and controlled truncation errors. Applications to molecular dynamics would additionally require efficient updates of the energies, forces, and stresses as the atomic positions and cell parameters evolve. These extensions are currently under investigation in our group.

The domain of absolute convergence is essential for the physical interpretation of lattice energies. For an $n$-dimensional lattice sum of a single inverse-power interaction, the defining series converges absolutely when $\Re(s)>n$. Although the Epstein zeta function admits meromorphic continuation beyond this domain, its analytically continued value does not, by itself, represent the thermodynamic energy of a system with a nonintegrable long-range interaction. Additional physical prescriptions, such as charge neutrality, boundary conditions, screening, or a neutralising background, may be necessary.

An important example is the Madelung energy of an electrically neutral ionic crystal. Its charge-weighted combination of Coulomb lattice sums can be assigned a physically meaningful value by a specified electrostatic summation convention, such as Ewald summation. Analytic continuation provides a consistent mathematical representation of this value when the conventions agree. However, this should not be interpreted as a general justification for using analytic continuation for arbitrary slowly decaying lattice potentials. The distinction is illustrated by the $(2,1)$-LJ, or Kratzer, potential,\cite{Kratzer-1920}
\begin{equation}
\phi_{\mathrm K}(r)=D_e\left[\left(\frac{r_e}{r}\right)^2
-2\frac{r_e}{r}\right].
\end{equation}
In a three-dimensional lattice, both inverse-power contributions fail to be absolutely summable and the attractive $r^{-1}$ tail produces a divergent cohesive energy for a system of particles interacting with the same sign of the attractive coefficient. An analytically continued Epstein zeta value is therefore not, without an additional physical prescription, the energy of the original infinite crystal.\cite{Cooper2023}

In contrast, the lattice sum over a screened Coulomb (Yukawa) potential, Eq. \eqref{eq:YukawaInteraction}, has an exponentially decaying tail, thus converges absolutely in any fixed spatial dimension for every $\kappa>0$ with its singularity omitted. Hence its lattice energy is well defined without a neutralising background or a summation-order prescription. The zeta-function representation, Eq. \eqref{eq:YukawaLatticeSum_Zeta}, yields the same finite value through meromorphic continuation, with the self-interaction correction specified in Section \ref{sec:RadialPotentials}. The limit $\kappa\to0$ is different: for a non-neutral system the unscreened Coulomb energy generally diverges, whereas a neutral charge-weighted combination can have a finite Coulomb limit under the appropriate electrostatic convention. This explains why Yukawa screening makes the lattice energy well defined while the unscreened Kratzer attraction does not.

Regarding structural optimisation, the Gram matrix provides $n(n+1)/2$ independent real parameters, corresponding to $n$ vector lengths and $n(n-1)/2$ interaxial angles. For $N$ basis atoms, their fractional coordinates add $nN$ parameters. Since a common translation of all basis atoms leaves the energy invariant, one set of fractional coordinates may be fixed, leaving $n(N-1)$ independent internal coordinates. Thus, before imposing crystal symmetries or other constraints, the structural optimisation involves $n(n+1)/2+n(N-1)$ independent variables.

For numerical optimisation, a convenient parametrisation uses the Cholesky decomposition $G=LL^{\top}$, with $L$ a lower triangular matrix with strictly positive diagonal elements. Positive-definiteness is guaranteed by this parametrisation and also
\begin{equation}
\det G=(\det L)^2=\prod_{i=1}^nL_{ii}^2.
\end{equation}
so the quadratic form can be evaluated as
\begin{align}
(m+x_k)^\top G(m+x_k) &=\left|L^\top(m+x_k)\right|^2
=\sum_{i=1}^{n} \left(\sum_{j=i}^{n}L_{ji}(m_j+x_{jk})\right)^2.
\end{align}
The summation range and the ordering of indices in the inner sum follow from the fact that $L$ is lower triangular. An equivalent expression with an inner sum over $j\le i$ would apply to the factorisation $G=L^\top L$, not to $G=LL^\top$. The Cholesky representation is particularly convenient when a triangular generator matrix is not already available, for example when comparing optimised structure with those along a prescribed Burgers-Bain deformation path for the hcp$\to$fcc transition.\cite{Robles-Navarro2026}

Gradient-based optimisation, including Newton-Raphson methods, requires first and sometimes second derivatives of the energy with respect to the independent Cholesky elements and fractional coordinates. These derivatives may be obtained analytically by differentiating a rapidly convergent representation of the Epstein zeta function wherever termwise differentiation is justified, see, for example, Ref. \onlinecite{RoblesNavarro2026barlow}. Differentiation with respect to $G$ and $x$ may also be carried out directly in the absolutely convergent domain, followed by a suitable accelerated evaluation. The appropriate numerical method should be chosen with regard to convergence and conditioning.

Finally, the dimensional dependence of convergence deserves emphasis. For $y=0$, the homogeneous Epstein zeta function in dimension $n$ has its principal pole at $s=n$, and its defining lattice sum converges absolutely only for $\Re(s)>n$. Consequently, a fixed inverse-power tail such as $r^{-6}$ is absolutely summable only in dimensions $n<6$. In higher dimensions, either faster-decaying interactions or an independently justified physical regularisation is required. Meromorphic continuation alone does not ensure that the resulting value represents a physically meaningful cohesive energy.

\subsection{Modified Buckingham and Yukawa lattice potentials}
\label{sec:BuckinghamYukawa}
The basic zeta-function representation of exponential-inverse-power potentials was derived in Section \ref{sec:RadialPotentials}. Here we focus on extensions that are commonly applied in atomic simulations and show their agreement with previously established results obtained by different methods.

\paragraph{Modified Buckingham potential.} The modified Buckingham (MB) potential\cite{Buckingham1966} has been widely employed to describe rare gases\cite{Saija2005,giuffre2007} and metals\cite{Malescio2008} under extreme conditions of pressure and temperature. Its exponential repulsion and inverse-sixth-power attraction must be supplemented by a short-range hard core to prevent an unphysical collapse of the potential at small separations. In the convention of Ref.~\onlinecite{Prestipino2009zero},
\begin{equation}\label{eq:MBpotential}
\phi_{\mathrm{MB}}(r)=
\begin{cases}
+\infty, & r\leq r_c,\\[2pt]
\displaystyle\frac{\varepsilon}{\kappa-6} \left[6\exp\!\left(\kappa\left(1-\frac{r}{r_e}\right)\right)
-\kappa\left(\frac{r_e}{r}\right)^6\right], & r>r_c,
\end{cases}
\end{equation}
where $\varepsilon>0$ and $r_e$ are the well depth and the position of the potential minimum, respectively, $\kappa>7$ controls the steepness of the exponential repulsion, and $r_c<r_e$ is the position of the local maximum of the untruncated potential. The hard-core branch excludes the unphysical region of $\phi_{\mathrm B}(r)\to-\infty$ as $r\to0$ below this maximum. Alternatively, one might introduce short-range damping functions for the dispersion contributions, such as the Tang–Toennies damping function.\cite{Tang-Toennis-1984} However, these damped Buckingham potentials do not have simple representations for the lattice sums in terms of Epstein zeta functions, as shown below.

To illustrate the usefulness of the MB potential we consider an fcc crystal. Let the dimensionless nearest neighbour distance $r_{\mathrm{NN}}^*=r_{\mathrm{NN}}/r_e$ and $G_{\text{fcc}}$ a dimensionless Gram matrix normalized so that its shortest nonzero lattice vector has unit length, hence $V=\sqrt{\det G_{\mathrm{fcc}}}=1/\sqrt{2}$. Provided that $r_{\text{NN}}\geq r_{c}$, the energy per atom in units of $\varepsilon$ is 
\begin{align}\label{eq:MBfccEnergy}
E(r_{\mathrm{NN}}^*) =\frac{1}{2(\kappa-6)}\Bigg\{6e^{\kappa}\left[ \frac{\mu}{\pi^2 V}
\mathcal Z_3\!\left(4;G_{\mathrm{fcc}}^{-1},0,0,\mu\right)-1 \right] -\frac{\kappa}{(r_{\mathrm{NN}}^*)^6} \mathcal Z_3\left(6;G_{\mathrm{fcc}},0,0,0\right) \Bigg\}
\end{align}
where $\mu=\kappa r_{\mathrm{NN}}^*/(2\pi)$, following from the zeta-function representation in Eq. \eqref{eq:ExponentialLatticeSum_Zeta}, where the $-1$ removes its self-interaction term. This representation is valid without any real-space truncation when the hard-core constraint is satisfied.

With the normalization introduced above, the number density in reduced units is $\rho^{*}=\rho r_{e}^{3}=\sqrt{2}/(r_{\mathrm{NN}}^*)^3$. For $\kappa=11$, minimisation of the fcc energy at zero temperature and pressure gives $r_{\mathrm{NN}}^*\simeq0.9542854452133179$, $E\simeq-9.059629493788304$, and $\rho^*\simeq1.6273467383580846$, with second-nearest-neighbour distance $\sqrt{2}\,r_{\mathrm{NN}}^*\simeq1.349563418995921$. These values agree with the results of Prestipino \emph{et al.}\cite{Prestipino2009zero} The inverse-sixth-power lattice sum depends only on the fixed fcc shape and therefore needs to be evaluated once, while the exponential lattice sum depends on $\mu$ and changes during the optimization. Rapidly convergent Epstein-zeta representations permit controlled numerical truncation without introducing an arbitrary spatial cutoff into the potential.

\paragraph{Algebraically damped Buckingham potential.}
The short-range divergence of the generalized Buckingham potential can be removed by introducing the algebraic damping function 
\begin{equation}\label{damping}
 f_p(r;\mu_p)=\left(\frac{r^2}{r^2+\mu_p^2}\right)^{p/2}
\end{equation}
for $\mu_{p}>0$. Applying this to a Buckingham potential gives
\begin{equation}
 \phi_{\mathrm B}^{\mathrm{damp}}(r) = A e^{-\kappa r}-\sum_{p=6,8,10,\ldots}^{P} \frac{C_p}{(r^2+\mu_p^2)^{p/2}}
\end{equation}
with the finite value at the origin
\begin{equation}
 \phi_{\mathrm B}^{\mathrm{damp}}(0)=A-\sum_{p=6,8,10,\ldots}^{P}C_p\mu_p^{-p}.
\end{equation}
For fractional displacement vectors $x\in(0,1)^n$ and $y=0$, the corresponding lattice sum can be expressed exactly as a finite linear combination of inhomogeneous Epstein zeta functions evaluated on the direct and reciprocal lattices,
\begin{equation}\label{eq:DampedBuckingham}
    \begin{aligned}
        \mathcal S_n[\phi_{\mathrm B}^{\mathrm{damp}};G,x,0] &= \frac{A\kappa\Gamma((n+1)/2)}{2\pi^{(n+3)/2}\sqrt{\det G}}\mathcal Z_n\left(n+1;G^{-1},0,x,\frac{\kappa}{2\pi}\right) \\
        &\quad-\sum_{p=6,8,10,\ldots}^{P}C_p\mathcal Z_n(p;G,x,0,\mu_p).
    \end{aligned}
\end{equation}
All sums are absolutely convergent provided $p>n$ for each dispersion contribution and no self-interaction correction is required for $x\in(0,1)^n$. In three dimensions, the prefactor of the exponential part reduces to $A\kappa/(2\pi^{3}V)$, with $V=\sqrt{\det{G}}$ the volume of the unit cell.

Unlike Tang-Toennies damping, algebraic damping modifies the higher-order inverse-power coefficients in the asymptotic expansion,
\begin{equation}
 (r^2+\mu_p^2)^{-p/2}=r^{-p}-\frac{p\mu_p^2}{2}r^{-p-2}+\mathcal{O}(r^{-p-4}).
\end{equation}
This modification must be taken into account when fitting the dispersion coefficients. The advantage of algebraic damping is that the lattice sums retain a simple representation in terms of inhomogeneous Epstein zeta functions without requiring additional integration or regularization.

The damping function \eqref{damping} is similar to the Becke-Johnson damping function\cite{Becke-Johnson2005} widely used in dispersion-corrected density functional theory,\cite{Grimme2011}
\begin{equation}
 f_p^{\mathrm{BJ}}(r)=\frac{r^p}{r^p+\mu_p^p}.
\end{equation}
Even for this damping function, the lattice sum associated with the damped Buckingham potential can be expressed as a finite linear combination of inhomogeneous Epstein zeta functions, provided that the inhomogeneity parameter is extended to complex values. For even integer powers $p=2k$, with $k\in\mathbb N$, this follows from the partial-fraction decomposition
\begin{equation}
 \frac{f_{2k}^{\mathrm{BJ}}(r)}{r^{2k}} =\frac{1}{r^{2k}+\mu_{2k}^{2k}} =\frac1k\sum_{j=0}^{k-1}\frac{z_j^{1-k}}{r^2-z_j},
\end{equation}
where
\begin{equation}
 z_j=\mu_{2k}^2\exp\left(\frac{(2j+1)\pi i}{k}\right), \qquad j=0,\ldots,k-1,
\end{equation}
are the roots of the polynomial $z^k+\mu_{2k}^{2k}$. For $x\in(0,1)^n$ and $2k>n$, the corresponding lattice sum becomes
\begin{equation}
 \sum_{m\in\mathbb Z^n} \frac{1}{Q_m(x)^k+\mu_{2k}^{2k}} =\frac1k\sum_{j=0}^{k-1}z_j^{1-k} \mathcal Z_n\left(2;G,x,0,\sqrt{-z_j}\right).
\end{equation}
Although the individual Epstein zeta functions involve complex inhomogeneity parameters $\mu\in\mathbb C$, with $\Re(\mu)>0$, the resulting lattice sum is real owing to the occurrence of complex-conjugate pairs. Hence one only needs to extend the domain of the inhomogeneity parameter $\mu$ from real values to complex values. The modified Bessel function expansion of the inhomogeneous Epstein zeta function remains valid for complex $\mu$, provided that $\Re(\mu)>0$. This is precisely the domain required for the Becke–Johnson damping function. The individual Epstein zeta functions generally require meromorphic continuation, with any pole contributions cancelling in the resulting linear combination.

\paragraph{Yukawa potential.}
Another example is the study of Yukawa systems, which describe the screened Coulomb interactions between charged particles immersed in a plasma. Under certain conditions, these particles can form crystalline structures, which have been extensively studied using molecular dynamics simulations.\cite{Farouki1994thermodynamics,Hamaguchi1997triple} The Madelung energy per particle of such a crystal, including the contributions from the uniform neutralizing
background and the screening-induced self-energy, can be written in terms of inhomogeneous Epstein zeta functions in reciprocal space as\cite{Hamaguchi1997triple}
\begin{equation}\label{background}
    \begin{aligned}
        E(\kappa) &= \frac{1}{2}{\sum_{m\in\mathbb Z^3}}' \frac{\exp(-\kappa\sqrt{Q_{m}(0)})}{\sqrt{Q_{m}(0)}} - \frac{3}{2\kappa^2} - \frac{\kappa}{2} \\
        &= \frac{1}{2\pi\sqrt{\det G}} \left[\mathcal Z_3\left( 2;G^{-1},0,0,\frac{\kappa}{2\pi} \right)-\frac{4\pi^{2}}{\kappa^2}\right]
    \end{aligned}
\end{equation}
where $\kappa$ is the dimensionless screening parameter and the energy is expressed in units of
$e^2/(4\pi\epsilon_0 a)$, with $a$ being the Wigner-Seitz radius. Note that $s=2<3$ in this case, so this is understood as a meromorphic identity. The contribution from the reciprocal exceptional term is exactly cancelled by the contribution from the neutralizing background and the self-interaction correction is also exactly cancelled by the screening-induced self-energy.

Choosing the Wigner-Seitz radius $a=(3/4\pi\rho)^{1/3}$ as the unit of length, where $\rho$ is the particle number density, allows us to compare the bcc and fcc lattices at the same density. The corresponding dimensionless Gram matrices are
\begin{equation}
 G_{\mathrm{fcc}}=
 \left(\frac{2\pi}{3}\right)^{2/3}
 \begin{pmatrix}
 2 & 1 & 1\\
 1 & 2 & 1\\
 1 & 1 & 2
 \end{pmatrix}
 \qquad\text{and}\qquad G_{\mathrm{bcc}}= \left(\frac{\pi}{3}\right)^{2/3}
 \begin{pmatrix}
 3 & -1 & -1\\
 -1 & 3 & -1\\
 -1 & -1 & 3
 \end{pmatrix},
\end{equation}
such that the dimensionless primitive-cell volumes are identical,
$\sqrt{\det G_{\mathrm{fcc}}} =\sqrt{\det G_{\mathrm{bcc}}}=4\pi/3$.

The Madelung energies calculated for the bcc and fcc lattices are listed in Table \ref{tab:YukawaMadelungEnergies} and are in excellent agreement with previously reported results.\cite{Farouki1994thermodynamics,Hamaguchi1997triple} The crossing point between the bcc and fcc Madelung energies is obtained at $\kappa=1.06571367$, in agreement with the results of Hamaguchi et al.\ and Kozhberov. \cite{Hamaguchi1997triple,Kozhberov2018electrostatic}
\begin{table}[htb!]
    \centering
    \caption{Madelung energies per particle for Yukawa bcc and fcc lattices as a function of the dimensionless screening parameter $\kappa$. For $\kappa=0$, the background and pair interaction contributions diverge individually, but their sum remains finite. The unscreened Coulomb energies are evaluated using the homogeneous Epstein zeta function at $s=1$. All energies are given in units of $e^2/(4\pi\epsilon_0 a)$.}
    \label{tab:YukawaMadelungEnergies}
    \begin{tabular}{c|c|c} \hline
        $\kappa$ & $E_{\mathrm{bcc}}$ & $E_{\mathrm{fcc}}$ \\ \hline
        $0.0$ & $-0.8959292556817653$ & $-0.8958736151951086$ \\
        $0.2$ & $-0.9000736120429931$ & $-0.9000204822489237$ \\
        $0.5$ & $-0.9216713384555402$ & $-0.9216306464473777$ \\
        $1.0$ & $-0.9967064677927939$ & $-0.9967013086720962$ \\
        $1.5$ & $-1.1151414041376726$ & $-1.1151725847746330$ \\
        $2.0$ & $-1.2690259411495066$ & $-1.2690791414925653$ \\
        $3.0$ & $-1.6511436762114862$ & $-1.6511936572660650$ \\
        $4.0$ & $-2.0912833890454280$ & $-2.0913086610416080$ \\
        $5.0$ & $-2.5595964375938200$ & $-2.5596056767493370$ \\
    \hline
    \end{tabular}
\end{table}

\subsection{Other applications}

We should mention recent developments by Buchheit and co-workers have considerably extended the computational applicability of Epstein zeta functions to long-range interacting classical and quantum systems \cite{Buchheit2026}. As already mentioned in section \ref{CrandallBuchheit}, their work provides a superexponentially convergent numerical algorithm with rigorous error bounds, together with a systematic treatment of meromorphic continuation, functional equations, and singularity regularization. These methods have been implemented in the high-performance software library EpsteinLib and applied to quantum dispersion relations in long-range interacting spin systems, Casimir energies, and periodic lattice interactions. In subsequent work, Buchheit and Busse demonstrated that high-dimensional many-body lattice sums can be represented as integrals involving products of Epstein zeta functions, allowing efficient evaluation of three-body Axilrod-Teller-Muto interactions\cite{AxilrodTeller1943,Muto1943} and more general many-body contributions to crystalline cohesive energies \cite{burrows2025a,Buchheit2026}.

The potentials discussed in Section \ref{sec:BuckinghamYukawa} are just few examples of applications in condensed matter physics, however there is a broader class of potentials that allows a zeta-function representation as listed in Appendix \ref{OtherPotentials}. Additional extensions to atomic simulations, as well as interactions in confined geometries, are possible, however, some cases need to be treated carefully since may involve, for example, complex inhomogeneity parameters in the zeta functions. Work in this direction is already underway by our group.

\newpage
\section{Conclusions}

The Epstein zeta function provides a unified mathematical framework for evaluating interactions in periodic systems described by inverse-power potentials, thereby connecting number theory, lattice geometry, crystallography, condensed-matter physics, and quantum many-body theory. Its importance lies not only in providing an analytic continuation of multidimensional lattice sums, which is particularly relevant to Coulomb crystals and their associated Madelung constants, but also in enabling the evaluation of these sums to near machine precision without introducing arbitrary spatial cutoffs. Several rapidly convergent representations have been developed for this purpose, including Ewald summation, the methods of Crandall and Buchheit and co-workers, and expansions in terms of modified Bessel functions obtained, for example, through the Terras decomposition of the Gram matrix.

In the present work, we have extended Terras' original decomposition method to the inhomogeneous Epstein zeta function and systematically investigated its mathematical properties, including its pole structure, residues, Laurent coefficients, symmetry relations, and limiting behaviour. Particular attention has been paid to the numerical stability and convergence of the resulting Bessel function expansions. For small values of the inhomogeneity parameter, numerical difficulties can be circumvented by employing a Taylor expansion in terms of the corresponding homogeneous Epstein zeta functions. Furthermore, the computational efficiency of the Terras decomposition can be improved through an appropriate partitioning of the Gram matrix.

We have demonstrated that lattice sums involving more general interaction potentials containing exponential terms, such as the Yukawa, Morse, and Buckingham potentials, can also be expressed in terms of inhomogeneous Epstein zeta functions. Moreover, the admissible domain of the inhomogeneity parameter can be extended by analytic continuation to the complex right half-plane while preserving the exponential convergence of the Bessel function expansions. This extension enables the treatment of rationally damped dispersion potentials, including those employing Becke-Johnson damping. More general inverse-power-exponential potentials can be treated through integral representations involving Epstein zeta functions, further extending the applicability of the mathematical framework developed here.

The accuracy of the approach is demonstrated through the calculation of Madelung energies for Coulomb and Yukawa crystals. In particular, the high numerical precision achieved allows us to resolve the very small energy differences between the bcc and fcc structures and accurately determine their energetic crossing point as a function of the screening parameter.

These developments open up new possibilities for highly accurate and computationally efficient large-scale molecular dynamics and Monte Carlo simulations of crystalline, liquid, and gaseous phases, as well as phase transitions between them, without resorting to conventional spatial truncation of long-range interactions.\\

{\it Acknowledgment.} We gratefully acknowledge financial support from the Sir Neil Waters Trust at Massey University. The authors acknowledge the use of OpenAI's ChatGPT (GPT-6) for assistance with proofreading, and improvements to the clarity and presentation of the manuscript. PS enjoyed many fruitful discussions with Andreas Buchheit (T\"ubingen) and Shaun Cooper (Auckland). We welcome critical comments and suggestions for further improving our manuscript.

\newpage
\section*{Appendices}
\appendix

\section{Simple poles and corresponding Laurent series}\label{app:PolesLaurent}
The special case $\mu=0$ has already been discussed by Epstein.\cite{Epstein-1903} We therefore focus on the case $\mu>0$. Let $G$ be a real, symmetric, positive-definite matrix, $x,y\in\mathbb R^n$, and $\mu>0$. The inhomogeneous Epstein zeta function $\mathcal{Z}_{n}(s;G,x,y;\mu)$ can be written in the form given by Eq. \eqref{eq:FullPoissonZ}, which gives its meromorphic continuation to the entire complex $s$-plane. For $y\notin\mathbb{Z}^{n}$, only the second term containing the Bessel series and the reciprocal gamma function (both entire in $s$), remain, then $\mathcal{Z}_{n}(s;G,x,y;\mu)$ is entire in $s$. For $y\in\mathbb{Z}^{n}$, the pole analysis reduces entirely to the ratio between gamma functions, $\Gamma\left(\tfrac{s-n}{2}\right)/\Gamma\left(\tfrac{s}{2}\right)$. The gamma function, $\Gamma(z)$, has simple poles at $z=0,-1,-2,\dots,-j$ with $j\in\mathbb{N}_{0}$, while its reciprocal is entire and has zeros at those same points. Therefore in the numerator the poles are at $s_{j}=n-2l$ for $l\in\mathbb{N}_{0}$, while in the denominator, the poles of $\Gamma(s/2)$ are at $s_{j}=-2j$ for $j\in\mathbb{N}_{0}$. Both poles coincide exactly when $n-2j = -2l$, that is $n=2(j-l)$. Since the right-hand side is even, there is no possible coincidence at odd dimension, and thus all poles are genuine for odd $n$. For even $n=2d$, the candidate poles are at $s_{j}=2d-2j$. When $0\leq j < d$, these are the positive even integers $2d, 2d-2, \dots, 2$, and $\Gamma(s_{j}/2)=\Gamma(d-j)$ is finite and nonzero. When $j\geq d$, the possible poles lie at $0,-2,-4,\dots$, where the reciprocal gamma $1/\Gamma(s/2)$ has a zero, then the zeros cancel the simple poles from the numerator. Therefore, for even $n$ and $y\in\mathbb{Z}^{n}$, the poles are at $s=n,n-2,\dots,2$.

At a genuine pole, $s_{j}=n-2j$, since the residue of the numerator in the gamma function ratio is
\begin{equation}
    \Res_{s=s_{j}}\Gamma\left(\tfrac{s-n}{2}\right) = \frac{2(-1)^{j}}{j!},
\end{equation}
the residue of the inhomogeneous Epstein zeta function, for $y\in\mathbb{Z}^{n}$, is
\begin{equation}\label{app:residue}
    c_{-1}(j)\equiv \Res_{s=s_{j}}\mathcal{Z}_{n}(s;G,x,y;\mu) = \frac{2\pi^{n/2}(-1)^{j}\mu^{2j}}{j!\Gamma\left(\tfrac{n}{2}-j\right)\sqrt{\det{G}}}
\end{equation}
where $j\geq 0$ for odd $n$, and $0\leq j < n/2$ for even $n$. This is the result shown in Eq. \eqref{residue}.

The constant coefficient, $c_{0}(j)$, in the Laurent expansion \eqref{Laurent} about a genuine pole $s_{j}$ is defined as
\begin{equation}
    c_{0}(j) = \lim_{s\to s_{j}}\left[\mathcal{Z}_{n}(s;G,x,y;\mu)-\frac{c_{-1}(j)}{s-s_{j}}\right]
\end{equation}
where $c_{-1}(j)$ is given in Eq. \eqref{app:residue}. From the Bessel function expansion \eqref{eq:FullPoissonZ}, only the factor $\Gamma\left(\tfrac{s-n}{2}\right)$ is singular, which happens when $y\in\mathbb{Z}^{n}$. Then, let us rewrite Eq. \eqref{eq:FullPoissonZ} as $\mathcal{Z}_{n}(s;G,x,y;\mu)=A(s)\Gamma\left(\tfrac{s-n}{2}\right)+B(s)$, where both 
\begin{equation}
    A(s) = \frac{\pi^{n/2}\mu^{n-s}}{\Gamma\left(\tfrac{s}{2}\right)\sqrt{\det{G}}}
\end{equation}
and $B(s)$ are analytic at a genuine pole $s_{j}=n-2j$. We can expand the first two factors as
\begin{equation}\label{eq:app_Gamma_Expansion}
    \begin{aligned}
        \Gamma\left(\tfrac{s-n}{2}\right) &= \frac{a_{-1}}{s-s_{j}}+a_{0}+\mathcal{O}(s-s_{j}) \\
        A(s) &= A(s_{j}) + A'(s_{j})(s-s_{j}) + \mathcal{O}((s-s_{j})^{2})
    \end{aligned}
\end{equation}
where 
\begin{equation}
    a_{-1}=\frac{2(-1)^{j}}{j!}, \qquad\text{and}\qquad a_{0}=\frac{a_{-1}}{2}\psi(j+1)
\end{equation}
where $\psi=\Gamma'/\Gamma$ is the digamma function. The product between the two expanded functions is then
\begin{equation}
    A(s)\Gamma\left(\tfrac{s-n}{2}\right) = \frac{a_{-1}A(s_{j})}{s-s_{j}} + a_{-1}A'(s_{j}) + a_{0}A(s_{j}) + \mathcal{O}(s-s_{j})
\end{equation}
From Eq. \eqref{app:residue}, we know that $a_{-1}A(s_{j})=c_{-1}(j)$, then
\begin{equation}\label{eq:constant}
    \begin{aligned}
        c_{0}(j) &= a_{-1}A'(s_{j}) + a_{0}A(s_{j}) + B(s_{j}) \\
        &= \frac{c_{-1}(j)}{2}\left[\psi(j+1)-\psi\left(\tfrac{n}{2}-j\right)-2\ln\mu\right]+B(s_{j})
    \end{aligned}
\end{equation}
where
\begin{equation}
    A'(s_{j}) = -A(s_{j})\left[\ln\mu + \frac{\psi\left(\tfrac{s_{j}}{2}\right)}{2}\right]
\end{equation}
Since $B(s)$ is analytic at a genuine pole, its contribution to the constant Laurent coefficient in Eq. \eqref{eq:constant} is simply obtained by setting $s=s_{j}$ in the Bessel-function series.

For the limit $\mu\to 0$, let us consider the Crandall-Buchheit approach for the inhomogeneous Epstein zeta function derived in Section \ref{CrandallBuchheit}. This representation, shown in Eq. \eqref{eq:CB-final}, is entire when $y\notin\mathbb{Z}^{n}$, however, when $y\in\mathbb{Z}^{n}$ there is one exceptional term in the reciprocal lattice sum that makes $Q_{k}^{*}(y)=0$ and that makes the first argument of the incomplete Bessel function vanish. The limit $\mu\to 0$ of this term means that the second argument of $\mathcal{K}$ also vanishes, then it produces 
\begin{equation}\label{eq:Crandall_LowerPole}
    \mathcal{K}_{\tfrac{s-n}{2}}(0,0) = \frac{2}{s-n}
\end{equation}
which is where a pole appears in this representation. In the upper partition, the exceptional term $m=-x$ in the lattice sum appears only when $x\in\mathbb{Z}^{n}$ and $\mu=0$. In this case, we also need to subtract the exceptional contribution before taking the homogeneous limit, as discussed in sections \ref{sec:FullPoisson} and \ref{sec:Smallmu_Taylor}. The corresponding upper contribution satisfies
\begin{equation}
    \frac{\pi^{s/2}}{\Gamma\left(\tfrac{s}{2}\right)}C_{s/2}^{>}(\mu)-\mu^{-s} = -\frac{\pi^{s/2}}{\Gamma\left(\tfrac{s}{2}\right)}C_{s/2}^{<}(\mu)
\end{equation}
The lower Crandall function with zero argument is simply
\begin{equation}
    C_{s/2}^{<}(0) = \frac{2}{s}
\end{equation}
Combining all these terms, we can write the homogeneous limit as
\begin{equation}\label{eq:Crandall_ap_withPoles}
    \mathcal{Z}_{n}(s;G,x,y) = \frac{\pi^{s/2}}{\Gamma\left(\tfrac{s}{2}\right)}\left[\delta_{y\in\mathbb{Z}^{n}}\frac{2}{(s-n)\sqrt{\det{G}}}-\delta_{x\in\mathbb{Z}^{n}}\frac{2e^{-2\pi\mathrm{i} x\cdot y}}{s}+\mathcal{R}(s)\right]
\end{equation}
where $\lambda=1$ was set without loss of generality, and
\begin{equation}
    \mathcal{R}(s) = \sum_{\substack{m\in\mathbb{Z}^{n} \\ m\neq -x}}e^{2\pi\mathrm{i}m\cdot y}C_{s/2}^{>}\left(\pi \sqrt{Q_{m}(x)}\right) + \frac{1}{\sqrt{\det{G}}}\sum_{\substack{k\in\mathbb{Z}^{n} \\ k\neq y}}e^{2\pi\mathrm{i}(k-y)\cdot x}C_{\tfrac{n-s}{2}}^{>}\left(\pi \sqrt{Q_{k}^{*}(y)}\right)
\end{equation}
is an entire function in $s$. The apparent singularity at $s=0$ is cancelled by the zero of $1/\Gamma(s/2)$ and the other terms in brackets are regular at zero. Hence, we also recover Eq. \eqref{eq:Epsteins=0}. 

If $y\notin\mathbb{Z}^{n}$, the homogeneous Epstein zeta function is therefore entire. If $y\in\mathbb{Z}^{n}$, its only pole is the simple pole at $s=n$, with residue
\begin{equation}\label{eq:app_Epsteins=0}
    c_{-1} = \Res_{s=n}\mathcal{Z}_{n}(s;G,x,y) = \frac{2\pi^{n/2}}{\Gamma\left(\tfrac{n}{2}\right)\sqrt{\det{G}}}
\end{equation}
This pole structure is independent of the parity of $n$. The constant Laurent coefficient follows by expanding the prefactor around $s-n=0$, then
\begin{equation}
    \frac{\pi^{s/2}}{\Gamma\left(\tfrac{s}{2}\right)} = \frac{\pi^{n/2}}{\Gamma\left(\tfrac{n}{2}\right)}\left[1+\frac{(s-n)}{2}\left(\ln \pi - \psi\left(\frac{n}{2}\right)\right)+\mathcal{O}((s-n)^{2})\right]
\end{equation}
Since $\mathcal{R}(s)$ and the second term of Eq. \eqref{eq:Crandall_ap_withPoles} are analytic at $s=n$, substitution gives
\begin{equation}
    c_{0} = \frac{c_{-1}}{2}\left[\ln \pi - \psi\left(\frac{n}{2}\right)\right] + \frac{\pi^{n/2}}{\Gamma\left(\tfrac{n}{2}\right)}\left[\mathcal{R}(n)-\delta_{x\in\mathbb{Z}^{n}}\frac{2e^{-2\pi\mathrm{i}x\cdot y}}{n}\right]
\end{equation}

\begin{figure}[tb!]
\centering
(a) \includegraphics[width=.45\columnwidth]{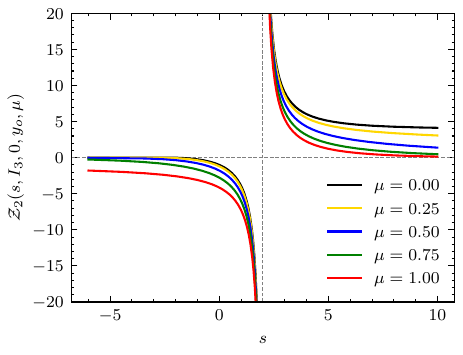}
(b) \includegraphics[width=.45\columnwidth]{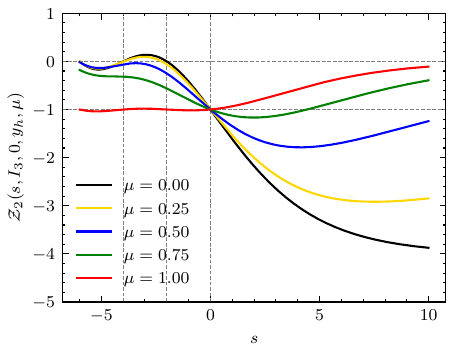}\\
(c) \includegraphics[width=.45\columnwidth]{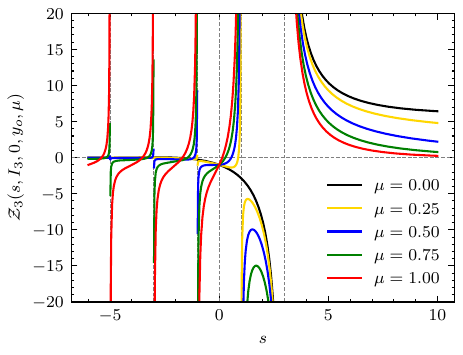}
(d) \includegraphics[width=.45\columnwidth]{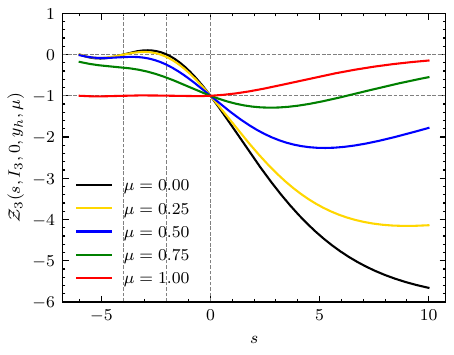}
\caption{Epstein zeta function $\mathcal Z_n(s;I,x=0,y,\mu)$ for five different $\mu$ values and for (a) $n=2$, $y=y_{o}=(0,0)^\top$ with a pole at $s=2$, (b) $n=2$, $y=y_{h}=(1/2,1/2)^\top$, where the zeta function is entire in $s$, (c) $n=3$, $y=y_{o}=(0,0,0)$, with poles at $s=\{-5,-3,-1,1,3\}$, and (d) $n=3$, $y=y_{h}=(1/2,1/2,1/2)^\top$.}
\label{fig:Epstein}
\end{figure}

Finally, the change in the pole structure as $\mu$ approaches zero can be better understood through the Taylor expansion in Eq. \eqref{eq:Taylor_FullZeta}, which is valid for $0<\mu^{2}<q_{\min}$, with $q_{\min}$ defined in Section \ref{sec:Smallmu_Taylor}. If $y\in\mathbb{Z}^{n}$, the factor $\mathcal{Z}_{n}(s+2k;G,x,y)$ has a simple pole when $s+2k=n$. Consequently, at a candidate pole $s_{j}=n-2j$, only the term $k=j$ can contribute a singularity. Using $c_{-1}$ from Eq. \eqref{eq:app_Epsteins=0}, the residue at $s_{j}$ is
\begin{equation}
    \Res_{s=s_{j}}\mathcal{Z}_{n}(s;G,x,y;\mu) = c_{-1}(j)\frac{(-1)^{j}\mu^{2j}}{j!}\frac{\Gamma\left(\tfrac{n}{2}\right)}{\Gamma(\tfrac{n}{2}-j)} = \frac{2\pi^{n/2}(-1)^{j}\mu^{2j}}{j!\Gamma\left(\tfrac{n}{2}-j\right)\sqrt{\det{G}}}
\end{equation}
This agrees exactly with the residue from the Bessel function expansion, Eq. \eqref{residue}. For odd $n$, $\Gamma\left(\tfrac{n}{2}-j\right)$ is finite and nonzero for every $j\in\mathbb{N}_{0}$. Hence, every candidate pole following the sequence $s=n,n-2,n-4,\dots$ is genuine. For even $n$, the reciprocal gamma function vanishes when $j\geq n/2$. The corresponding poles are therefore removable, leaving only the positive even integers $s=n,n-2,\dots,2$ as genuine poles. For every genuine pole with $j\geq 1$, the residue is proportional to $\mu^{2j}$ and therefore vanishes as $\mu\to 0$. After subtraction of the contribution from exceptional term when $x\in\mathbb{Z}^{n}$, the zeroth-order Taylor term recovers the homogeneous zeta function, whose only pole is at $s=n$. As an example, in Figure \ref{fig:Epstein}, we plot the Epstein zeta function
\begin{equation}
    \mathcal{Z}_{n}(s;I_{n},x=0,y;\mu) = {\sum_{m\in\mathbb{Z}^{n}}}'\frac{e^{2\pi\mathrm{i} m\cdot y}}{\left(|m|^{2}+\mu^{2}\right)^{s/2}}
\end{equation}
for dimensions $n=2,3$ and different values of $\mu\in[0,1]$.

\section{Vanishing of the homogeneous Epstein zeta function for all exponents $s$}\label{Epsteinzero}

Consider the homogeneous Epstein zeta function in Eq.\eqref{Epstein2} with the quadratic form $Q_m(x)$ defined in \eqref{eq:quadform}. A special case in which the function vanishes for every $s$ is if we restrict the components of $x$ and $y$ to be either $0$ or $\tfrac{1}{2}$, that is, $x_{i},y_{i}\in\{0,\tfrac{1}{2}\}$ for all $i=1,\dots,n$. Then, the exponential in the numerator satisfies
\begin{equation}
    e^{2\pi\mathrm{i}m\cdot y} = (-1)^{2m\cdot y} = e^{-2\pi\mathrm{i}m\cdot y}
\end{equation}
where the last equality comes from the fact that $2m\cdot y\in\mathbb{Z}^{n}$. We now want to find a $m'$ such that $Q_{m'}(x)=Q_{m}(x)$. The trivial case is $m'=m$. The other possibility is due to $v^{\top}Gv=(-v)^{\top}G(-v)$, then we find $m'=-m-2x$. The transformation $m\mapsto m'$ preserves the primed summation in Eq. \eqref{Epstein2}, since the exceptional term $m=-x$, if present, is mapped onto itself. The phase factor transforms according to
\begin{equation}
    e^{2\pi i m'\cdot y} = e^{-2\pi i(m+2x)\cdot y} = e^{-2\pi i m\cdot y} e^{-4\pi i x\cdot y} = e^{2\pi i m\cdot y} (-1)^{4x\cdot y}
\end{equation}
Therefore, if $4x\cdot y \equiv 1\,(\text{mod }2)$, the contributions associated with $m$ and $m'$ have identical denominators but opposite signs. The terms thus cancel pairwise, giving $\mathcal{Z}_{n}(s;G,x,y)=0$ for all $s\in\mathbb{C}$. The cancellation is valid in the region of absolute convergence, $\Re(s)>n$, and extends to the entire complex plane by analytic continuation. 

Since $x_{i},y_{i}\in\{0,\tfrac{1}{2}\}$, the condition $4x\cdot y\equiv 1\,(\text{mod }2)$ means that the number of coordinates for which both $x_{i}$ and $y_{i}$ equal $\tfrac{1}{2}$ must be odd. More generally, the same argument applies whenever $2x,2y\in\mathbb{Z}^{n}$ and
\begin{equation}
    e^{4\pi\mathrm{i}x\cdot y} = -1
\end{equation}
The result is independent of the particular positive-definite matrix $G$.

\section{Trivial zeros}\label{app:zeros}
The trivial zeros follow from the zeros of the reciprocal gamma function. For $\mu=0$, the expression inside the brackets in Eq. \eqref{eq:Crandall_ap_withPoles} is analytic at every $s=-2k$ with $k\in\mathbb{N}$, since $\mathcal{R}(s)$ is entire and the explicit denominators $s$ and $s-n$ are nonzero there. Since $1/\Gamma\left(\tfrac{s}{2}\right)$,
\begin{equation}
    \frac{1}{\Gamma\left(\tfrac{s}{2}\right)} = \frac{(-1)^{k}k!}{2}(s+2k)+\mathcal{O}((s+2k)^{2})
\end{equation}
we obtain
\begin{equation}
    \mathcal{Z}_{n}(-2k;G,x,y) = 0
\end{equation}
in every dimension and for arbitrary $x,y$. The $s=0$ case must be treated separately because of the exceptional term subtraction, thus yielding Eq. \eqref{eq:Epsteins=0} from Eq. \eqref{eq:Crandall_ap_withPoles}.

For $\mu>0$, the term with the Bessel-function series in Eq. \eqref{eq:FullPoissonZ} vanishes at every nonpositive even integer due to the reciprocal gamma factor. Thus, when $y\notin\mathbb{Z}^{n}$, these points are zeros of the inhomogeneous Epstein zeta function. When $y\in\mathbb{Z}^{n}$, the exceptional reciprocal contribution, containing the ratio of gamma functions, determines whether the zeta function vanishes. Since the arguments of the two gamma functions differ by $n/2$, it is not possible that the poles of the numerator and denominator gamma function coincide at odd dimension, which means that $\mathcal{Z}_{n}(-2k;G,x,y;\mu)=0$ for odd $n$ and $y\in\mathbb{Z}^{n}$. If $n=2d$ is even, the argument of the gamma function in the numerator is $-k-\tfrac{n}{2}=-(k+d)$, which is a negative integer. In this case, both gamma functions can have simple poles at the same value of $s$. From the expansion of the numerator given in Eq. \eqref{eq:app_Gamma_Expansion} and the expansion of $1/\Gamma\left(\tfrac{s}{2}\right)$, we have
\begin{equation}
    \frac{\Gamma\left(\tfrac{s-n}{2}\right)}{\Gamma\left(\tfrac{s}{2}\right)} = (-1)^{d}\frac{k!}{(k+d)!}+\mathcal{O}(s+2k)
\end{equation}
Thus the pole of the numerator cancels the zero of the denominator gamma function, leaving a finite, nonzero value. Substitution into the exceptional contribution then yields
\begin{equation}
    \mathcal{Z}_{2d}(-2k; G,x,y;\mu) = \frac{k!(-1)^{d}\pi^{d}}{(k+d)!\sqrt{\det{G}}}\mu^{2(k+d)}
\end{equation}
When $\mu\to 0$, this term tends to zero as well, then recovering the homogeneous zeros in the limit $\mu\to0$.

\section{Error estimation for direct summation}\label{app:errorest}
Here we derive the finite-radius versions of the integral estimates given in Section \ref{sec:DirectSum}. In the region of absolute convergence, $\Re(s)>n$, the Epstein zeta function can be evaluated by direct summation over a finite subset of lattice points. The truncation error can be bounded using a multidimensional integral-test argument based on the geometric comparison of lattice points with unit cubes, following standard methods in the geometry of numbers.\cite{Cassels1959} Related rigorous error estimates for the numerical evaluation of Epstein zeta functions have recently been developed by Buchheit, Busse, and Gutendorf.\cite{Buchheit2026}

Let $\sigma=\Re(s)>n$ and $\mu\geq 0$. For the most general ellipsoidal cutoff $Q_{m}(x)\leq R_{Q}^{2}$, the absolute truncation error satisfies
\begin{equation}
    \varepsilon_{R_{Q}} \leq \mathcal{T}_{R_{Q}} \equiv {\sum_{\substack{m\in\mathbb{Z}^{n} \\ Q_{m}(x)>R_{Q}^{2}}}}'\left[Q_{m}(x)+\mu^{2}\right]^{-\sigma/2}
\end{equation}
Thus it suffices to bound the tail $\mathcal{T}_{R_{Q}}$. We can associate each lattice point with the unit cube $\mathcal{C}_{m}=m+[-\tfrac{1}{2},\tfrac{1}{2})^{n}$. Using $G=BB^{\top}$, the transformation $v=B^{\top}(u+x)$ maps this cube to a cell $\mathcal{D}_{m}=B^{\top}(\mathcal{C}_{m}+x)$ centred at $B^{\top}(m+x)$ and volume $\sqrt{\det{G}}$. For every $u\in\mathcal{C}_{m}$,
\begin{equation}
    |B^{\top}(u-m)| \leq \sqrt{\lambda_{\max}(G)}|u-m| \leq d_{n}
\end{equation}
where
\begin{equation}
    d_{n} = \tfrac{1}{2}\sqrt{n\lambda_{\max}(G)}
\end{equation}
is an upper bound on half the body-diagonal of the cell defined by the metric $G$. Thus, $d_{n}$ bounds the distance of any point in a transformed cell from its centre.

For an omitted centre, $\sqrt{Q_{m}(x)}>R_{Q}$. For every $v\in\mathcal{D}_{m}$, the triangle inequality therefore gives $\sqrt{Q_{m}(x)}\geq |v|-d_{n}$, with $|v|>R_{Q}-d_{n}$. Whenever $R_{Q}>2d_{n}$, then $|v|-d_{n}$ remains positive throughout the omitted cells. Since $\mu^{2}\geq 0$, we obtain
\begin{equation}
    \left[Q_{m}(x)+\mu^{2}\right]^{-\sigma/2} \leq \frac{1}{\sqrt{\det{G}}}\int_{\mathcal{D}_{m}}\left(|v|-d_{n}\right)^{-\sigma}\mathrm{d}v
\end{equation}
The transformed cells are disjoint, and those associated with omitted centres lie outside the sphere of radius $\rho_{Q}=R_{Q}-d_{n}$. Summing their integrals and enlarging the integration region to that entire exterior gives
\begin{equation}
    \mathcal{T}_{R_{Q}} \leq \frac{2\pi^{n/2}}{\Gamma\left(\tfrac{n}{2}\right)\sqrt{\det{G}}}\int_{\rho_{Q}}^{\infty}r^{n-1}(r-d_{n})^{-\sigma}\mathrm{d}r
\end{equation}
For $r\geq \rho_{Q}>d_{n}$, we have
\begin{equation}
    r-d_{n} = r\left(1-\frac{d_{n}}{r}\right) \geq r\left(1-\frac{d_{n}}{\rho_{G}}\right)
\end{equation}
The remaining radial integral is elementary, yielding
\begin{equation}\label{eq:app_EllipsoidCutoff_RigorousBound}
    \epsilon_{R_{Q}} \leq \mathcal{T}_{R_{Q}} \leq \frac{2\pi^{n/2}}{\Gamma\left(\tfrac{n}{2}\right)(\sigma-n)\sqrt{\det{G}}}\left(1-\frac{d_{n}}{\rho_{Q}}\right)^{-\sigma}\rho_{Q}^{n-\sigma}
\end{equation}
The condition $R_{Q}>2d_{n}$ is sufficient for this comparison. It is not an additional convergence condition on the lattice sum. Concerning the asymptotic behaviour for large $R$, we have $\rho_{Q}\sim R_{Q}$ and then
\begin{equation}
    \mathcal{T}_{R_{Q}} \leq \frac{2\pi^{n/2}}{\Gamma\left(\tfrac{n}{2}\right)(\sigma-n)\sqrt{\det{G}}}R_{Q}^{n-\sigma}\left[1+\mathcal{O}(R_{Q}^{-1})\right]
\end{equation}

The spherical cutoff, $|m|\leq R$ is a special case when $G=I_{n}$. For $R>|x|$, we have $Q_{m}(x)\geq \lambda_{\min}(G)|m+x|^{2}$ and $|m+x|>R-|x|$. The same analysis leads to the bound
\begin{equation}
    \epsilon_{R} \leq \mathcal{T}_{R} \leq \frac{2\pi^{n/2}}{\Gamma\left(\tfrac{n}{2}\right)(\sigma-n)}\lambda_{\min}(G)^{-\sigma/2}\left(1-\frac{d_{n}}{\rho}\right)^{-\sigma}\rho^{n-\sigma}
\end{equation}
provided $R>|x|+\sqrt{n}$ and $d_{n}=\sqrt{n}/2$. For $R\to\infty$, $\rho\sim R$ and we recover Eq. \eqref{eq:SphericalCutoff_Bound}.

\section{Laplace Transformation of the General Exponential-Inverse-Power Potential}\label{app:LaplaceTransform}
\begin{figure}[ht!]
    \centering
    \begin{tikzpicture}[scale=1.6, >=Stealth,
    contour arrow/.style={postaction={decorate},
        decoration={markings,mark=at position #1 with {\arrow{Stealth[length=10pt,width=8pt]}}}},
    contour arrow/.default=0.55
    ]

\draw[->, gray!60, thin] (-3.8, 0) -- (1.7, 0) node[right, black]{$\Re(z)$};
\draw[->, gray!60, thin] (0, -2.0) -- (0, 1.7) node[above, black]{$\Im(z)$};
\fill[color=gray!60] (0,0) circle (1pt);

\coordinate (C_top) at (1.2, 1.3);
\coordinate (C_bot) at (1.2, -1.3);
\coordinate (L_top) at (-3.2, 1.3);
\coordinate (L_bot) at (-3.2, -1.3);
\coordinate (K_top_left) at (-3.2, 0.25);
\coordinate (K_bot_left) at (-3.2, -0.25);
\coordinate (K_top_mid) at (-0.433, 0.25);    
\coordinate (K_bot_mid) at (-0.433, -0.25);

\draw[blue!85!black, ultra thick, contour arrow=0.75] (C_bot) -- (C_top) node[pos=0.75, right=4pt]{$I_{B}$};
\draw[cyan!95!black, ultra thick, contour arrow=0.50] (C_top) -- (L_top) node[midway, above=4pt]{$I_{T}$};
\draw[cyan!95!black, ultra thick, contour arrow=0.50] (L_top) -- (K_top_left) node[midway, left=3pt]{$I_{L^{+}}$};
\draw[cyan!95!black, ultra thick, contour arrow=0.50] (K_top_left) -- (K_top_mid) node[midway, above=2pt]{$I_{U}$};
\draw[cyan!95!black, ultra thick, contour arrow=0.55] (K_top_mid) arc[start angle=150, end angle=-150, radius=0.5] node[pos=0.50, below right=2pt]{$I_{C_{\rho^{-}}}$};
\draw[cyan!95!black, ultra thick, contour arrow=0.50] (K_bot_mid) -- (K_bot_left) node[midway, below=2pt]{$I_{V}$};
\draw[cyan!95!black, ultra thick, contour arrow=0.50] (K_bot_left) -- (L_bot) node[midway, left=3pt]{$I_{L^{-}}$};
\draw[cyan!95!black, ultra thick, contour arrow=0.50] (L_bot) -- (C_bot) node[midway, above=4pt]{$I_{P}$};

\draw[red!75!black, thick, decorate, decoration={zigzag, amplitude=1.8pt, segment length=6pt}] (-3.6,0) -- (0,0);

\draw[<->, >=stealth, darkgray, thin] (0,0) -- (0.4333,0.25) node[midway, above left=-2pt]{$\rho$};

\node[] at (1.2, 1.5){$c+\mathrm{i}R$};
\node[] at (1.2, -1.5){$c-\mathrm{i}R$};
\node[] at (-3.2, 1.5){$-R+\mathrm{i}R$};
\node[] at (-3.2, -1.5){$-R-\mathrm{i}R$};

\end{tikzpicture}
    \caption{Closed contour used to evaluate the Bromwich integral at $R\to\infty$ with the branch cut $z\in(-\infty,0]$.}
    \label{fig:Contour}
\end{figure}
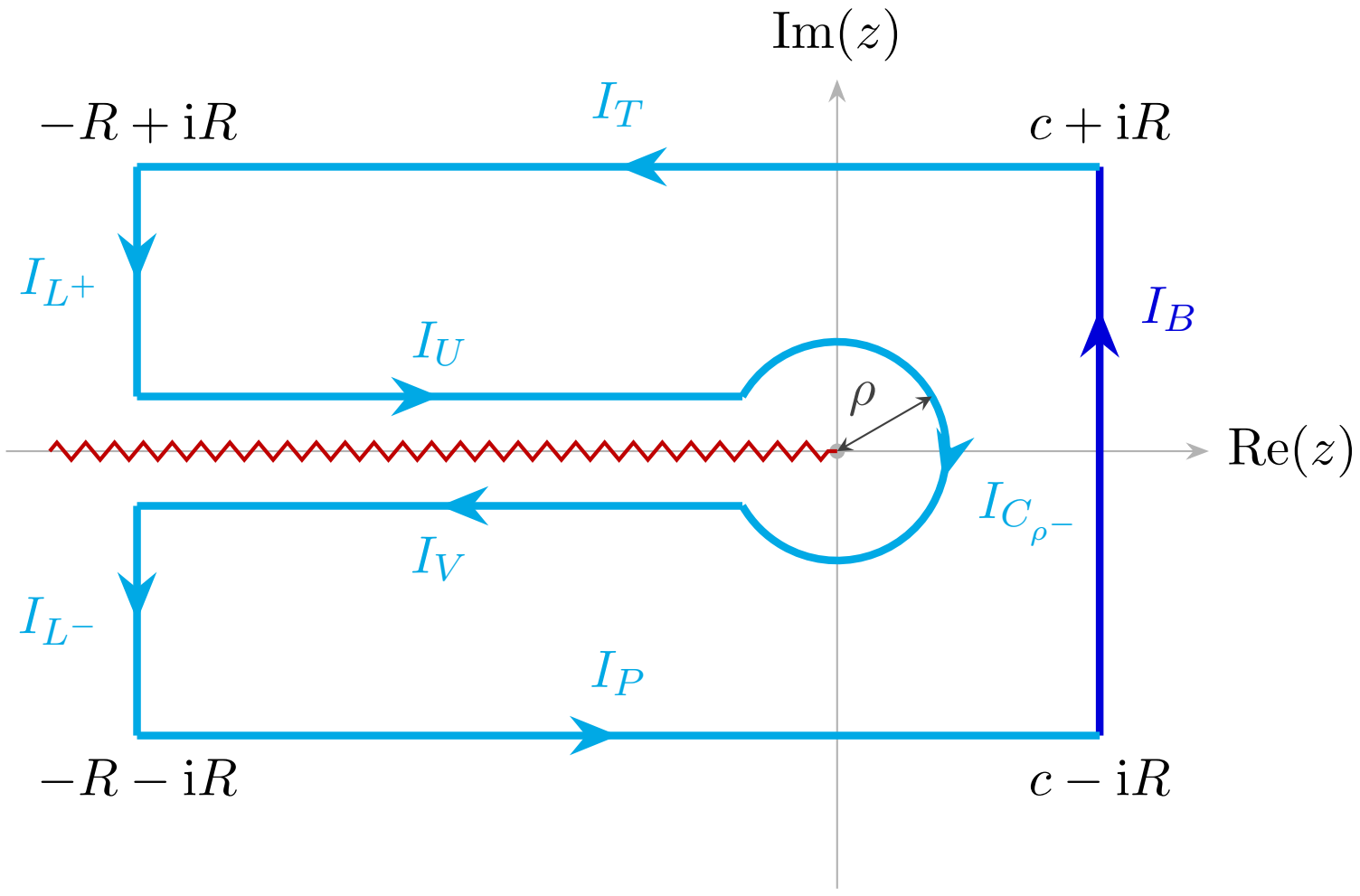

Here we prove the formula for the inverse Laplace transformation problem for the general exponential-inverse-power potential, Equation \eqref{eq:LT_expIP}. Let $u>0$, $\kappa>0$ and $s\in\mathbb{C}$. The Bromwich integral in the complex plane is
\begin{equation}
    h_{s}(u;\kappa) = \frac{1}{2\pi\mathrm{i}}\int_{c-\mathrm{i}\infty}^{c+\mathrm{i}\infty} e^{uz-\kappa\sqrt{z}}z^{-s/2}\mathrm{d}z
\end{equation}
This integral is solved using Cauchy's integral theorem on a closed contour. For this, we construct a rectangular contour $\mathcal{C}$, see Figure \ref{fig:Contour}, with $c>0$ and $R>0$, bounded by $\Re(z)=c,-R$, and $\Im(z)=\pm R$. As $R\to\infty$, for any point $z=x+\mathrm{i}R$ along the top edge $x\in[-R,c]$, the argument $\theta=\arg(z)$ lies in the interval $[\arctan(R/c),3\pi/4]$. In the limit $R\to\infty$, $\arctan(R/c)\to\pi/2$, so $\theta\in(\pi/2,3\pi/4]$.

Then, the Bromwich integral, $I_{B}$, can be evaluated as
\begin{equation}\label{eq:CauchyTheorem}
    I_{B} = -(I_{T} + I_{L^{+}} + I_{U} + I_{C_{\rho^{-}}} + I_{V} + I_{L^{-}} + I_{P})
\end{equation}
Here, we have to use the complex variable $z$ such that the real function $g(q)$ becomes a multivalued function $g(z)$, where we use the principal branches of $\sqrt{z}$ and $z^{-s/2}$, with $-\pi<\arg{z}<\pi$. Let $\sigma=\Re(s)$. The horizontal and left-edge contributions on the rectangle satisfy
\begin{equation}
    \begin{aligned}
        |I_{T}| + |I_{P}| &= \mathcal{O}\left(R^{-\sigma/2}e^{-\kappa\cos(3\pi/8)\sqrt{R}}\right) \\
        |I_{L^{+}}| + |I_{L^{-}}| &= \mathcal{O}\left(R^{1-\sigma/2}e^{-uR}\right) \\
    \end{aligned}
\end{equation}
Here $\Re(\sqrt{z})\geq \cos(3\pi/8)\sqrt{R}$ on the horizontal edges, while $|e^{uz}|=e^{-uR}$ on the left edge. Both estimates tend to zero for every fixed $s\in\mathbb{C}$. Therefore, the only portion that contributes is the Hankel contour, $I_{H_{\rho}}=-(I_{U}+I_{C_{\rho^{-}}}+I_{V})$, that runs from $-\infty$ along the lower bank, follows the circle $|z|=\rho$ counterclockwise, and returns to $-\infty$ along the upper bank, for $0<\rho<c$. Hence, Eq. \eqref{eq:CauchyTheorem} is just
\begin{equation}
    h_{s}(u;\kappa) = \frac{1}{2\pi\mathrm{i}}\int_{H_{\rho}}e^{uz-\kappa\sqrt{z}}z^{-s/2}\mathrm{d}z
\end{equation}
The exponential of $-\kappa\sqrt{z}$ can be expanded in power series such that
\begin{equation}\label{eq:Hypergeometric_app}
    \begin{aligned}
        h_{s}(u;\kappa) &= \frac{1}{2\pi\mathrm{i}}\int_{H_{\rho}}e^{uz}\left[\sum_{j=0}^{\infty}\frac{(-\kappa)^{j}}{j!}z^{j/2}\right]z^{-s/2}\mathrm{d}z \\
        &= \frac{1}{2\pi\mathrm{i}}\sum_{j=0}^{\infty}\frac{(-\kappa)^{j}}{j!}\int_{H_{\rho}}e^{uz}z^{(j-s)/2}\mathrm{d}z = \sum_{j=0}^{\infty}\frac{(-\kappa)^{j}}{j!}\frac{u^{\tfrac{s-j}{2}-1}}{\Gamma\left(\tfrac{s-j}{2}\right)}
    \end{aligned}
\end{equation}
where\cite{Whittaker-1996}
\begin{equation}
    \frac{u^{a-1}}{\Gamma(a)} = \frac{1}{2\pi\mathrm{i}}\int_{H_{\rho}}e^{uz}z^{-a}\mathrm{d}z
\end{equation}
was used in the last step. The interchange of the sum and contour integral is justified
by absolute integrability. Keeping $\rho>0$ fixed, parametrize
the two Hankel rays by $z=-r\pm\mathrm i0$, with $r\ge\rho$.
Then
\begin{equation}
    \sum_{j=0}^{\infty}\frac{\kappa^j}{j!}\int_{\mathrm{rays}}\left|e^{uz}z^{(j-s)/2}\right|\,|\mathrm{d}z|\leq 2e^{\pi|\Im(s)|/2} \int_\rho^\infty r^{-\sigma/2}e^{-ur+\kappa\sqrt r}\,\mathrm{d}r <\infty
\end{equation}
The integral is finite because its lower limit is positive and the factor $e^{-ur}$ dominates $e^{\kappa\sqrt r}$ as $r\to\infty$. On the circular part of $H_\rho$, the exponential series converges absolutely and uniformly. Hence the series may be integrated term by term over the entire Hankel contour. Separating its even and odd terms in Eq. \eqref{eq:Hypergeometric_app} proves Eq.~\eqref{eq:LT_expIP}.

\section{Further potential classes related to shifted Epstein zeta functions}\label{OtherPotentials}

An incomplete list of interaction potentials and their corresponding Epstein zeta function representations is given in Tables~\ref{tab:epstein_1}, \ref{tab:epstein_2} and \ref{tab:epstein_3}. Throughout, we adopt the definition of the Epstein zeta function in Eq.~\eqref{genEpstein} and the quadratic form $Q_m(x)$ defined in 
Eq.~\eqref{eq:quadform}. The Epstein zeta function is initially defined within its domain of absolute convergence and subsequently extended by analytic continuation. The underlying formalism can, in principle, be extended to spatially confined systems and even to quasiperiodic structures such as quasicrystals, although the latter require a 
generalization of the conventional Epstein zeta function to cut-and-project lattice sums in higher-dimensional embedding spaces. More details on these potentials will be provided in a subsequent paper.

\begin{table}[htbp]
\centering\small
\caption{Epstein representations of inverse-power and softened potentials.}
\label{tab:epstein_1}
\begin{tabular}{|l|l|l|}
\hline
Potential $\phi(r)$ & Epstein zeta representation
& Conditions / remarks \\
\hline
$r^{-s}$
& $\mathcal{Z}_n(s;G,x,0,0)$ & $\operatorname{Re}(s)>n$ \\
\hline
$Ar^{-12}-Br^{-6}$ & $A\mathcal{Z}_n(12;G,x,0,0) -B\mathcal{Z}_n(6;G,x,0,0)$
& Lennard--Jones; $n<6$ \\
\hline
$Ar^{-p}-Br^{-q}$ & $A\mathcal{Z}_n(p;G,x,0,0) -B\mathcal{Z}_n(q;G,x,0,0)$
& Mie--Gr\"uneisen; $p>q>n$ \\
\hline
$\displaystyle\sum_j C_jr^{-s_j}$ & $\displaystyle\sum_j C_j \mathcal{Z}_n(s_j;G,x,0,0)$
& Extended LJ; finite sum; $\operatorname{Re}(s_j)>n$ \\
\hline
$(r^2+\mu^2)^{-s/2}$ & $\mathcal{Z}_n(s;G,x,0,\mu)$ & $\operatorname{Re}(s)>n$ \\
\hline
$(r^2+\mu^2)^{-1/2}$ & $\mathcal{Z}_n(1;G,x,0,\mu)$ & Plummer; analytic continuation \\
\hline
$A(r^2+\mu^2)^{-6}-B(r^2+\mu^2)^{-3}$ & $A\mathcal{Z}_n(12;G,x,0,\mu) -B\mathcal{Z}_n(6;G,x,0,\mu)$
& Softened LJ; $n<6$ \\
\hline
$\dfrac{r^{2p}}{(r^2+\mu^2)^{s/2}}$ & $\displaystyle\sum_{j=0}^{p}\binom{p}{j} (-\mu^2)^{p-j}\mathcal{Z}_n(s-2j;G,x,0,\mu)$
& $p\in\mathbb N_0$; $\operatorname{Re}(s)>n+2p$ \\
\hline
\end{tabular}
\end{table}

\begin{table}[htbp]
\centering\small
\caption{Epstein representations of rational, logarithmic, and reciprocal-lattice potentials.}
\label{tab:epstein_2}
\begin{tabular}{|l|l|l|}
\hline
Potential $\phi(r)$ & Epstein zeta representation
& Conditions / remarks \\
\hline
$\displaystyle\sum_{j,p}\frac{c_{jp}}{(r^2+\mu_j^2)^p}$ & $\displaystyle\sum_{j,p}c_{jp} \mathcal{Z}_n(2p;G,x,0,\mu_j)$
& Rational; partial fractions \\
\hline
$\dfrac{\ln^p(r^2+\mu^2)}{(r^2+\mu^2)^{s/2}}$ & $(-2)^p\partial_s^p\mathcal{Z}_n(s;G,x,0,\mu)$ & Exponent derivatives \\
\hline
$r^\nu K_\nu(\kappa r)$ & $C_{n,\nu}\mathcal{Z}_n(n+2\nu;G^{-1},0,x,\eta)$ & Bessel; reciprocal sum \\
\hline
$e^{-\kappa r}$ & $D_n\mathcal{Z}_n(n+1;G^{-1},0,x,\eta)$ & Exponential; $\kappa>0$ \\
\hline
$e^{-\kappa r}/r$ & $Y_n\mathcal{Z}_n(n-1;G^{-1},0,x,\eta)$ & Yukawa; $n>1$; analytic continuation \\
\hline
$r^p e^{-\kappa r}$ & $(-\partial_\kappa)^p \left[D_n\mathcal{Z}_n(n+1;G^{-1},0,x,\eta)\right]$ & $p\in\mathbb N_0$; finite zeta combination \\
\hline
\end{tabular}
\end{table}

\begin{table}[htbp]
\centering\small
\caption{Epstein representations of oscillatory and additional model potentials.}
\label{tab:epstein_3}
\begin{tabular}{|l|l|l|}
\hline
Potential $\phi(r)$ & Epstein zeta representation
& Conditions / remarks \\
\hline
$e^{-\alpha r}\cos(\beta r)$ & $\operatorname{Re}\left[ D_n\mathcal{Z}_n(n+1;G^{-1},0,x,\eta)\right]$
& $\kappa=\alpha+i\beta$; $y=0$ \\
\hline
$r^{-1}e^{-\alpha r}\cos(\beta r)$ & $\operatorname{Re}\left[ Y_n\mathcal{Z}_n(n-1;G^{-1},0,x,\eta)\right]$
& $\kappa=\alpha+i\beta$; $y=0$, $n>1$ \\
\hline
$r^{-s}e^{-\kappa r}$ & Integral or infinite zeta expansion & General screened power \\
\hline
$Ae^{-\kappa r}-Br^{-6}$ &  \makecell{$AD_n\mathcal{Z}_n(n+1;G^{-1},0,x,\eta)$ \\ $ -B\mathcal{Z}_n(6;G,x,0,0)$}
& Buckingham; $n<6$ \\
\hline
$Ae^{-\kappa r}-B(r^2+\mu^2)^{-3}$ &  \makecell{$AD_n\mathcal{Z}_n(n+1;G^{-1},0,x,\eta)$ \\ $ -B\mathcal{Z}_n(6;G,x,0,\mu)$} & Algebraically damped Buckingham; $n<6$ \\
\hline
$Ae^{-\kappa r}-\displaystyle\sum_p C_p(r^2+\mu_p^2)^{-p/2}$ & \makecell{$AD_n\mathcal{Z}_n(n+1;G^{-1},0,x,\eta)$ \\
$-\displaystyle\sum_p C_p \mathcal{Z}_n(p;G,x,0,\mu_p)$}
& Generalized damped Buckingham; $p>n$ \\
\hline
$Ar^{-2}-Br^{-1}$ &  \makecell{$A\mathcal{Z}_n(2;G,x,0,0)$ \\ $ -B\mathcal{Z}_n(1;G,x,0,0)$} & Kratzer; analytic continuation \\
\hline
\end{tabular}
\end{table}

\bibliography{references}

\end{document}